\documentclass[lettersize,onecolumn]{IEEEtran}
\ifCLASSINFOpdf
\else
\fi

\usepackage{graphicx,graphics,epsfig,epstopdf,float}
\usepackage{amsmath}
\usepackage{amssymb}
\usepackage{mathrsfs}
\usepackage{enumerate}
\usepackage{subfigure}
\usepackage{booktabs}
\usepackage{colortbl}
\usepackage{color}
\usepackage{bm}
\usepackage{psfrag}
\usepackage{cite}
\usepackage{algorithm}
\usepackage{algorithmicx}
\usepackage{algpseudocode}
\usepackage{mdwlist}
\usepackage{longtable}
\usepackage{array}
\usepackage{acronym}
\usepackage{svg}
\usepackage{bm}
\usepackage{xurl}
\usepackage{xcolor}
\usepackage{stfloats}
\usepackage{cases}
\def\BibTeX{{\rm B\kern-.05em{\sc i\kern-.025em b}\kern-.08em
    T\kern-.1667em\lower.7ex\hbox{E}\kern-.125emX}}

\DeclareMathAlphabet{\mathsfbr}{OT1}{cmss}{m}{n}
\SetMathAlphabet{\mathsfbr}{bold}{OT1}{cmss}{bx}{n}
\DeclareRobustCommand{\msf}[1]{\ifcat\noexpand#1\relax\msfgreek{#1}\else\mathsfbr{#1}\fi}

\makeatletter
\newcommand{\msfgreek}[1]{\csname s\expandafter\@gobble\string#1\endcsname}
\makeatother

\DeclareFontEncoding{LGR}{}{}
\DeclareSymbolFont{sfgreek}{LGR}{cmss}{m}{n}
\SetSymbolFont{sfgreek}{bold}{LGR}{cmss}{bx}{n}
\DeclareMathSymbol{\salpha}{\mathord}{sfgreek}{`a}
\DeclareMathSymbol{\sbeta}{\mathord}{sfgreek}{`b}
\DeclareMathSymbol{\sgamma}{\mathord}{sfgreek}{`g}
\DeclareMathSymbol{\sdelta}{\mathord}{sfgreek}{`d}
\DeclareMathSymbol{\sepsilon}{\mathord}{sfgreek}{`e}
\DeclareMathSymbol{\szeta}{\mathord}{sfgreek}{`z}
\DeclareMathSymbol{\seta}{\mathord}{sfgreek}{`h}
\DeclareMathSymbol{\stheta}{\mathord}{sfgreek}{`j}
\DeclareMathSymbol{\siota}{\mathord}{sfgreek}{`i}
\DeclareMathSymbol{\skappa}{\mathord}{sfgreek}{`k}
\DeclareMathSymbol{\slambda}{\mathord}{sfgreek}{`l}
\DeclareMathSymbol{\smu}{\mathord}{sfgreek}{`m}
\DeclareMathSymbol{\snu}{\mathord}{sfgreek}{`n}
\DeclareMathSymbol{\sxi}{\mathord}{sfgreek}{`x}
\DeclareMathSymbol{\somicron}{\mathord}{sfgreek}{`o}
\DeclareMathSymbol{\spi}{\mathord}{sfgreek}{`p}
\DeclareMathSymbol{\srho}{\mathord}{sfgreek}{`r}
\DeclareMathSymbol{\ssigma}{\mathord}{sfgreek}{`s}
\DeclareMathSymbol{\stau}{\mathord}{sfgreek}{`t}
\DeclareMathSymbol{\supsilon}{\mathord}{sfgreek}{`u}
\DeclareMathSymbol{\sphi}{\mathord}{sfgreek}{`f}
\DeclareMathSymbol{\schi}{\mathord}{sfgreek}{`q}
\DeclareMathSymbol{\spsi}{\mathord}{sfgreek}{`y}
\DeclareMathSymbol{\somega}{\mathord}{sfgreek}{`w}

\DeclareMathSymbol{\svarsigma}{\mathord}{sfgreek}{`c}

\DeclareMathSymbol{\sGamma}{\mathalpha}{sfgreek}{`G}
\DeclareMathSymbol{\sDelta}{\mathalpha}{sfgreek}{`D}
\DeclareMathSymbol{\sTheta}{\mathalpha}{sfgreek}{`J}
\DeclareMathSymbol{\sLambda}{\mathalpha}{sfgreek}{`L}
\DeclareMathSymbol{\sXi}{\mathalpha}{sfgreek}{`X}
\DeclareMathSymbol{\sPi}{\mathalpha}{sfgreek}{`P}
\DeclareMathSymbol{\sSigma}{\mathalpha}{sfgreek}{`S}
\DeclareMathSymbol{\sUpsilon}{\mathalpha}{sfgreek}{`U}
\DeclareMathSymbol{\sPhi}{\mathalpha}{sfgreek}{`F}
\DeclareMathSymbol{\sPsi}{\mathalpha}{sfgreek}{`Y}
\DeclareMathSymbol{\sOmega}{\mathalpha}{sfgreek}{`W}

\DeclareRobustCommand{\mcal}[1]{\ifcat\noexpand#1\relax\mathnormal{#1}\else\cal{#1}\fi
}
\DeclareRobustCommand{\BM}[1]{\ifcat\noexpand#1\relax\bm{\boldUppercaseItalicGreek{#1}}\else\bm{#1}\fi
}
\makeatletter
\newcommand{\boldUppercaseItalicGreek}[1]{\csname var\expandafter\@gobble\string#1\endcsname}

\newcommand{\Rmnum}[1]{\expandafter\@slowromancap\romannumeral #1@}
\makeatother
\newcommand{\rv}[1]{\MakeLowercase{\msf{#1}}}
\newcommand{\RV}[1]{\bm{\MakeLowercase{\msf{#1}}}}
\newcommand{\RM}[1]{\bm{\MakeUppercase{\msf{#1}}}}

\newcommand{\V}[1]{\bm{#1}}
\newcommand{\M}[1]{\BM{#1}}
\newcommand{\Set}[1]{\mcal{#1}}
\newcommand{\zz}[1]{\mathrm{#1}}
\newcommand{\ermtrans}{^\text{H}}
\newcommand{\trans}{^\text{T}}

\definecolor{BLUE}{rgb}{0,0,1}
\newtheorem{lemma}{Lemma}
\newtheorem{theorem}{Theorem}
\newtheorem{proposition}{Proposition}
\newtheorem{corollary}{Corollary}
\newtheorem{definition}{Definition}
\newtheorem{remark}{Remark}

\newenvironment{proof}[1][Proof]{{\indent \it #1:\quad}}{\hfill \IEEEQED\par}

\renewcommand{\IEEEQED}{\IEEEQEDopen}
\acrodef{gnss}[GNSS]{global navigation satellite system}
\acrodef{rf}[RF]{radio frequency}
\acrodef{aoa}[AOA]{angle-of-arrival}
\acrodef{rss}[RSS]{received signal strength}
\acrodef{toa}[TOA]{time-of-arrival}
\acrodef{tdoa}[TDOA]{time-difference-of-arrival}
\acrodef{rtt}[RTT]{round-trip time}
\acrodef{fdd}[FDD]{frequency division duplex}
\acrodef{tdd}[TDD]{time division duplex}
\acrodef{fd}[FD]{full-duplex}
\acrodef{sdp}[SDP]{semidefinite programming}
\acrodef{crlb}[CRLB]{Cram\'{e}r-Rao lower bound}
\acrodef{nc}[NC]{narrow correlator}
\acrodef{sc}[SC]{strobe correlator}
\acrodef{pll}[PLL]{phase locked loop}
\acrodef{mp}[MP]{multipath}
\acrodef{sp}[SP]{single path}
\acrodef{ff}[FF]{flat fading}
\acrodef{mds}[MDS]{multidimensional scaling}
\acrodef{snr}[SNR]{signal-to-noise ratio}
\acrodef{los}[LOS]{line-of-sight}
\acrodef{nlos}[NLOS]{non-line-of-sight}
\acrodef{sic}[SIC]{serial interference cancelation}
\acrodef{pic}[PIC]{parallel interference cancelation}
\acrodef{adc}[ADC]{analog-to-digital converter}
\acrodef{bp}[BP]{basis pursuit}
\acrodef{lasso}[LASSO]{least absolute shrinkage and selection operator}
\acrodef{omp}[OMP]{orthogonal matching pursuit}
\acrodef{lls}[LLS]{linear least squares}
\acrodef{wlls}[WLLS]{weighted linear least squares}
\acrodef{nlls}[NLLS]{nonlinear least squares}
\acrodef{awgn}[AWGN]{additive white Gaussian noise}
\acrodef{cirf}[CIRF]{channel impulse response function}
\acrodef{irf}[IRF]{impulse response function}
\acrodef{llr}[LLR]{log-likelihood ratio}
\acrodef{llrs}[LLRs]{log-likelihood ratios}
\acrodef{fim}[FIM]{Fisher information matrix}
\acrodef{efim}[EFIM]{equivalent Fisher information matrix}
\acrodef{mse}[MSE]{mean squared error}
\acrodef{peb}[PEB]{position error bound}
\acrodef{rmse}[RMSE]{root mean squared error}
\acrodef{seb}[SEB]{synchronization error bound}
\acrodef{imu}[IMU]{inertial measurement unit}
\acrodef{gm}[GM]{Gaussian-mixture}
\acrodef{reb}[REB]{ranging error bound}
\acrodef{co}[CO]{clock offset}
\acrodef{pdf}[PDF]{probability density function}
\acrodef{iot}[IoT]{internet-of-things}
\acrodef{los}[LOS]{line-of-sight}
\acrodef{nlos}[NLOS]{non-line-of-sight}
\acrodef{phd}[PHD]{probability hypothesis density}
\acrodef{slam}[SLAM]{simultaneous localization and mapping}
\acrodef{mpc}[MPC]{multipath component}
\acrodef{toa}[ToA]{time-of-arrival}
\acrodef{aoa}[AoA]{angle-of-arrival}
\acrodef{vt}[VT]{virtual transmitter}
\acrodef{rbpf}[RBPF]{Rao-Blackwellised particle filter}
\acrodef{GM}{Gaussian-mixture}
\acrodef{uwb}[UWB]{ultra-wideband}
\acrodef{rfs}[RFS]{random finite set}
\acrodef{cir}[CIR]{channel impulse response}
\acrodef{ekf}[EKF]{extended Kalman filter}
\acrodef{fisst}[FISST]{finite-set statistics}
\acrodef{map}[MAP]{maximum-a-posteriori}
\acrodef{cdf}[CDF]{cumulative distribution function}
\acrodef{mmse}[MMSE]{minimum-mean-square-error}
\acrodef{xr}[XR]{extended reality}
\acrodef{gc}[GC]{Gaussian component}
\acrodef{ris}[RIS]{reconfigurable intelligent surface}
\acrodef{rhs}[RHS]{right-hand side}
\acrodef{fov}[FoV]{field of view}
\acrodef{da}[DA]{data association}
\acrodef{smc}[SMC]{sequential Monte Carlo}
\acrodef{eap}[EAP]{expected-a-posteriori}
\acrodef{ppp}[PPP]{Poisson point process}
\acrodef{isac}[ISAC]{integrated sensing and communication}
\acrodef{mimo}[MIMO]{multiple-input and multiple-output}
\acrodef{siso}[SISO]{single-input and single-output}
\acrodef{csi}[CSI]{channel state information}
\acrodef{iid}[i.i.d.]{independently and identically distributed}
\acrodef{mcmc}[MCMC]{Markov chain Monte Carlo}
\acrodef{itur}[ITU-R]{radio communication division of the international telecommunications union}
\acrodef{hrllc}[HRLLC]{hyper-reliable and low-latency communications}
\acrodef{v2x}[V2X]{vehicular-to-everything}
\acrodef{dmc}[DMC]{discrete memoryless channel}
\acrodef{crb}[CRB]{Cram\'{e}r-Rao bound}
\acrodef{sac}[S\&C]{sensing and communication}
\acrodef{miso}[MISO]{multiple-input and single-output}
\acrodef{bs}[BS]{base station}
\acrodef{ue}[UE]{user equipment}
\acrodef{bcrb}[BCRB]{Bayesian Cram\'{e}r-Rao bound}
\acrodef{ecrb}[ECRB]{expected Cram\'{e}r-Rao bound}
\acrodef{bfim}[BFIM]{Bayesian Fisher information matrix}
\acrodef{dmt}[DMT]{diversity-multiplexing tradeoff}
\acrodef{sdmt}[SDMT]{sensing-diversity-multiplexing tradeoff}
\acrodef{svd}[SVD]{singular value decomposition}
\acrodef{evd}[EVD]{eigenvalue decomposition}
\acrodef{dof}[DoF]{degree of freedom}
\acrodefplural{dof}[DoFs]{degrees of freedom}
\acrodef{pep}[PEP]{pairwise error probability}
\acrodef{spe}[SPE]{sensing performance exponent}
\acrodef{sodmt}[SoDMT]{sensing-optimal diversity-multiplexing tradeoff}
\acrodef{drt}[DRT]{deterministic-random tradeoff}
\acrodef{st}[ST]{subspace tradeoff}
\acrodef{smi}[SMI]{sensing mutual information}
\acrodef{tx}[Tx]{transmitter}
\acrodef{rx}[Rx]{receiver}
\acrodef{ustm}[USTM]{unitary space–time modulation}
\acrodef{ml}[ML]{maximum-likelihood}

\newcommand{\paperTitle}{
Diversity and Multiplexing in MIMO ISAC
}
\newcommand{\Complex}{\mathbb{C}}
\newcommand{\Real}{\mathbb{R}}
\newcommand{\PSD}{\mathbb{H}_{+}}
\newcommand{\PD}{\mathbb{H}_{++}}

\newcommand{\Prob}{P}
\newcommand{\Expect}{\mathbb{E}}

\newcommand{\hc}{\RM{H}_\zz{c}}
\newcommand{\hcnb}{\M{H}_\zz{c}}
\newcommand{\nc}{N_\zz{c}}
\newcommand{\snrc}{\eta}

\newcommand{\rank}[1]{\operatorname{rank}(\M{#1})}
\newcommand{\indep}{\perp \!\!\!\! \perp}

\newcommand{\two}{\bm{I\mkern-2mu I}}

\begin{document}
\title{\paperTitle}

\author{
    Yinuo Du,~\IEEEmembership{Graduate Student Member,~IEEE},
    Ziping Lu,~\IEEEmembership{Graduate Student Member,~IEEE},\\
    Xiao Shen,
    Hanying Zhao,
    Yuan Shen,~\IEEEmembership{Senior Member,~IEEE}

    \thanks{
        This paper was presented in part at the 2026 IEEE Global Communications Conference (GLOBECOM).

         Y. Du, Z. Lu, X. Shen, H. Zhao and Y. Shen are with the Department of Electronic Engineering, and Beijing National Research Center for Information Science and Technology, Tsinghua University, Beijing 100084, China. Y. Shen is also with the Shanghai AI Laboratory, Shanghai 201112, China. (e-mail: {\{duyn24, lzp23\}@mails.tsinghua.edu.cn; {shenxiao@mail.tsinghua.edu.cn}; {hanying@kth.se}; {shenyuan\_ee@tsinghua.edu.cn}}).
    }
}
\maketitle
\markboth{Submitted to IEEE Transactions on Information Theory}{}

\begin{abstract}
    In \ac{mimo} \ac{isac} systems, \ac{sac} compete over shared resources, bringing the \ac{sac} tradeoff to the forefront of research.
    However, a joint characterization of the three-way tradeoff among sensing performance, decoding reliability and communication rate remains a major open problem.
    The celebrated \ac{dmt} offers a promising route for studying the three-way \ac{sac} tradeoff, as it exactly characterizes the reliability-rate tradeoff in \ac{mimo} communications through high-\ac{snr} analysis.
    However, sensing requirements impose geometric constraints on codewords, rendering classical \ac{dmt} analysis in Euclidean space inapplicable.
    This paper extends \ac{dmt} analysis to manifold-constrained codebooks and characterizes how sensing reshapes diversity and multiplexing.
    Starting with the sensing-optimal setting, in which codewords are confined to a generalized Stiefel manifold, we derive converse and achievability bounds on the sensing-constrained \ac{dmt} via outage analysis and Haar random coding.
    For sufficiently large blocklengths, these bounds coincide, quantifying the exact losses in diversity and multiplexing gains incurred by optimal sensing.
    Extending our analysis, we relax the sensing constraint and establish the \ac{sdmt}, a three-way tradeoff that reveals how diversity and multiplexing change with varying sensing requirements.
    We derive converse and achievability bounds on the \ac{sdmt} that also coincide for sufficiently large blocklengths.
    Through the lens of diversity and multiplexing, we thus obtain a comprehensive high-\ac{snr} characterization of the three-way \ac{sac} tradeoff, whose practical implications are further illustrated through two case studies.
\end{abstract}

\acresetall
\begin{IEEEkeywords}
Integrated sensing and communication, MIMO communication, di\-ver\-sity-multi\-plex\-ing tradeoff, sensing-di\-ver\-sity-multi\-plex\-ing tradeoff, generalized Stiefel manifold.
\end{IEEEkeywords}

\acresetall
\section{Introduction}\label{sec:intro}
\IEEEPARstart{R}{ecent} years have witnessed the emergence of \ac{isac} as a pivotal technology for 6G~\cite{LiuHuaLi:J22,GonFurKal:J24,LiuLiuCui:J26,ZhaCuiCao:J26}, alongside rapid progress in standardization~\cite{ITU:R23,3GPP:TS22137:26} and a growing number of real-world prototypes~\cite{LiyRiiBar:J21,ZhaDuZha:J26}.
Compared with separate \ac{sac} designs, an \ac{isac} system integrates \ac{sac} capabilities on shared platforms, enabling the joint design of hardware, waveform, resource allocation and \ac{sac}  algorithms. As a result, \ac{isac} improves the performance of both \ac{sac}\cite{GonFurKal:J24,LiuLiuCui:J26}.
A cornerstone for realizing the \ac{isac} vision is \ac{mimo} technology.
\ac{mimo} enables precise target angle estimations \cite{LiSto:J07,HaiBluCim:J08} for sensing, and provides both reliability and rate gains\cite{LarEdfTufMar:J14,TseVis:B05} for communication.
Beyond individual gains for \ac{sac}, \ac{mimo} \ac{isac} further enables joint spatial resource allocation to flexibly balance \ac{sac} performance\cite{LiuLiuCui:J26,GonFurKal:J24}.
These capabilities make \ac{mimo} \ac{isac} a key enabler of emerging applications such as \ac{xr}, massive digital twins, and embodied AI\cite{LiuCuiMas:J22,ZhaCuiCao:J26}.

Since \ac{sac} compete over limited resources, the fundamental information-theoretic problem in \ac{isac} is to characterize the Pareto-optimal frontier of \ac{sac} performance under certain \ac{sac} metrics, i.e. the \ac{sac} tradeoff~\cite{LiuHuaLi:J22,GonFurKal:J24,LiuLiuCui:J26}.
Recent years have witnessed substantial progress in this direction \cite{KobCaiKra:C18,AhmKobWig:J22,ZabPaXu:C22,XioLiuCui:J23,HuaHanXu:J24,WanWanCai:J26,JiaWanWei:J25,ZhaChaShe:J25,NikWigSha:C24,SheLuZha:J25,DuLuShe:C26,SonYuXu:J26}.
The pioneering studies \cite{KobCaiKra:C18} and \cite{AhmKobWig:J22} build on the classical channel-with-state framework\cite{ElKim:B11} and abstract the \ac{isac} problem as a \ac{dmc} with memoryless sensing feedback.
In this formulation, the \ac{sac} tradeoff manifests as the capacity-distortion tradeoff, albeit at a high level of abstraction.
For more realistic \ac{mimo} \ac{isac} systems, the seminal work \cite{XioLiuCui:J23} considers a Gaussian channel model with a generally parameterized sensing channel. Using \ac{crb} and ergodic rate as the respective \ac{sac} metrics, it formulates the \ac{sac} tradeoff as the \ac{crb}--rate tradeoff. In particular, \cite{XioLiuCui:J23} finds that the \ac{sac} performance depends on the transmit sample covariance matrix, and explores the sensing-optimal rate and the communication-optimal \ac{crb}.
Further developments in \ac{mimo} \ac{isac} include \ac{crb}--rate analysis for point and extended target sensing models\cite{HuaHanXu:J24}, as well as waveform design and \ac{sac} tradeoff analysis under \ac{mmse}\cite{WanWanCai:J26} and \ac{smi}\cite{XieLiuLuo:J25} sensing metrics.
For symbol-unaware configurations where decoding and sensing need to be considered jointly\footnote{Sensing is symbol-aware\cite{XioLiuCui:J23,AhmKobWig:J22} or symbol-unaware\cite{SheLuZha:J25,DuLuShe:C26} depending on whether the transmitted codewords are known to the sensing \ac{rx}. Unless otherwise stated, we consider symbol-aware sensing for its superior sensing performance and practical relevance\cite{GonFurKal:J24,LuoLinZha:J25}.}, \cite{JiaWanWei:J25} extends the capacity-distortion framework, while \cite{SonYuXu:J26} extends upon the \ac{crb}-rate framework.

Most existing studies of the \ac{sac} tradeoff adopt channel capacity as the communication metric\cite{KobCaiKra:C18,AhmKobWig:J22,XioLiuCui:J23,HuaHanXu:J24,WanWanCai:J26,JiaWanWei:J25}, assuming infinite blocklength and vanishing decoding error probability.
A recent trend is to incorporate decoding errors into \ac{sac} tradeoff analysis \cite{SinNavSri:J25,NikWigSha:C24,ZabPaXu:C22,SheLuZha:J25,DuLuShe:C26,ZhaMasWon:J26}, building on the finite-blocklength information theory\cite{PolPooVer:J10,YanDurKoc:J14}.
These studies seek to characterize the three-way \ac{sac} tradeoff among sensing performance, decoding reliability and communication rate. However, obtaining an analytically tractable characterization of the three-way tradeoff in the nonasymptotic regime remains challenging.
In particular, \cite{NikWigSha:C24} extends the capacity–distortion framework to a rate–distortion–error tradeoff for \ac{dmc}s, while \cite{ZabPaXu:C22} studies single-user \ac{miso} \ac{isac} over quasi-static fading channels using the normal approximation.
Our previous work~\cite{SheLuZha:J25,DuLuShe:C26} investigates symbol-unaware Gaussian fading channels under sensing \ac{mse} and decoding error constraints, but the nontrivial converse lacks an analytical expression.
Research in this direction remains at an early stage, as incorporating sensing adds further complexity to an already intractable finite-blocklength analysis, leaving the three-way \ac{sac} tradeoff unresolved.

The high \ac{snr} regime offers a promising avenue for a tractable characterization of this three-way \ac{sac} tradeoff.
In \ac{mimo} communications, exploiting the spatial structure of the channel, diversity and multiplexing are two fundamental gains that characterize the high-\ac{snr} scaling of decoding reliability and communication rate, respectively\cite{PauGorNab:J04,TseVis:B05}.
These two gains cannot generally be maximized simultaneously, as captured by the celebrated \ac{dmt} introduced by Zheng and Tse~\cite{ZheTse:J03}. For Rayleigh fading \ac{mimo} channels, their high-\ac{snr} asymptotic analysis yields a piecewise-linear curve that exactly characterizes the continuous tradeoff between diversity and multiplexing\cite{EliKumPawKumLu:J06}.
Subsequent work has extended the \ac{dmt} framework to multiple-access and broadcast channels~\cite{TseVisZhe:J04,SenAnaPra:J11}, as well as Rician and other fading models~\cite{NarSri:J06,ShiChuLee:J08,ZhaMoMa:J07}.
By jointly characterizing rate and decoding reliability, \ac{dmt} serves as a valuable performance metric for evaluating \ac{mimo} communication systems~\cite{ElGCaiDam:J06,JalEli:J10}.
The exact piecewise-linear characterization of decoding error and rate offered by \ac{dmt} motivates its use as the communication metric for studying the three-way \ac{sac} tradeoff in the high-\ac{snr} regime.
However, extending classical \ac{dmt} analysis to \ac{isac} requires accounting for additional constraints imposed by sensing on spatial waveforms.

Spatial waveform design is central to studying the \ac{sac} tradeoff in \ac{mimo} \ac{isac}~\cite{LiuHuaLi:J22}.
While the communication-optimal waveform has been well established\cite{TseVis:B05,ZheTse:J02}, sensing places different demands on the transmitted waveforms\cite{LiuLiuCui:J26}.
Existing \ac{sac} tradeoff characterizations typically depend on the chosen sensing metric, such as the \ac{crb}~\cite{XioLiuCui:J23}, \ac{mmse}~\cite{WanWanCai:J26}, or \ac{smi}~\cite{XieLiuLuo:J25}.
Despite their different formulations, these metrics all depend on the transmitted waveform through its sample covariance matrix, and share a common preference for a deterministic sample covariance.
This preference is also reflected in conventional \ac{mimo} radar design~\cite{StoLiXie:J07}.
Specifically, the seminal work~\cite{XioLiuCui:J23} shows that, under mild conditions, \ac{crb}-optimal sensing requires all codewords to share a fixed sample covariance matrix, which may be rank-deficient.
This constraint confines the codewords to a smooth manifold embedded in Euclidean space.
Building upon this key observation, \cite{XioLiuCui:J23} identified two fundamental mechanisms underlying the \ac{sac} tradeoff: the \ac{st} and the \ac{drt}.
\ac{st} arises as \ac{sac} favor different transmit subspaces. However, fixing the statistical covariance, and hence the transmit subspace, does not preclude sample-covariance fluctuations across codewords. Such fluctuations occur under communication-favoring Gaussian signaling, whereas sensing favors a deterministic sample covariance, yielding the \ac{drt}.

As sensing prefers a deterministic sample covariance where codewords are confined to a smooth manifold, we are motivated to first study the \ac{dmt} under this common geometric constraint.
Characterizing this sensing-constrained \ac{dmt} provides an important starting point for understanding the full three-way \ac{sac} tradeoff.
However, existing \ac{dmt} analyses concern codebooks in Euclidean space\cite{ZheTse:J03,ZhaMoMa:J07,NarSri:J06,ElGCaiDam:J06}, while the \ac{dmt} of manifold-constrained codebooks remains unexplored.
Beyond sensing optimality, a broader characterization should reveal how varying sensing requirements shapes communication reliability and rate, shedding new light on the roles of \ac{drt} and \ac{st} in balancing \ac{sac} performance.
Such a characterization requires a sufficiently general asymptotic metric for sensing requirements, and an analysis of how the communication \ac{dmt} varies with this metric.

This paper investigates the three-way \ac{sac} tradeoff among sensing performance, decoding reliability and communication rate in \ac{mimo} \ac{isac} through the lens of diversity and multiplexing.
Focusing on a Rayleigh-fading communication channel and a general parametric sensing channel, we address the following fundamental question in \ac{mimo} \ac{isac}:

\textit{How much diversity and multiplexing gain must be sacrificed to incorporate sensing capabilities in \ac{mimo} \ac{isac}, and how should the associated sensing requirements be quantified?}

The main contributions of this paper are as follows.
\begin{itemize}
    \item We propose the sensing-constrained \ac{dmt} as the diversity--multiplexing tradeoff achievable when all codewords share the same sensing-optimal sample covariance matrix.
        This requirement confines codewords to a generalized Stiefel manifold, on which we extend classical \ac{dmt} analysis to derive the exact \ac{snr} exponent of the outage probability, thereby establishing a converse bound on the sensing-constrained \ac{dmt}.
    \item We establish an achievability bound on the sensing-constrained \ac{dmt} that matches the converse bound at both the diversity and multiplexing endpoints.
        The bound combines Haar random coding with Gallager-type expurgation to capture their complementary advantages across different multiplexing gains.
    \item Building on the preceding analysis, we identify the \ac{spe} as a general asymptotic sensing metric and establish the \ac{sdmt}.
        We derive converse and achievability bounds of \ac{sdmt} that characterize how varying sensing requirements  shapes the diversity and multiplexing gains in a continuous manner.
    \item We further demonstrate the significance of the sensing-constrained \ac{dmt} and \ac{sdmt} bounds through case studies of two practical sensing tasks in \ac{mimo} \ac{isac} systems. For sufficiently large blocklengths, the converse and achievability bounds coincide, quantifying exactly how much diversity and multiplexing gain must be sacrificed to incorporate sensing capabilities. These results also provide new insights into how \ac{drt} and \ac{st} fundamentally balance the three-way \ac{sac} performance.
\end{itemize}
To the best of our knowledge, this work provides the first characterization of the \ac{dmt} for manifold-constrained codebooks.

The remainder of this paper is organized as follows.
Section~\ref{sec:sysmod} presents the \ac{mimo} \ac{isac} signal model, identifies the sensing constraint, and formulates the sensing-constrained \ac{dmt}.
Section~\ref{sec:converse} establishes the outage converse bound on the sensing-constrained \ac{dmt}, and Section~\ref{sec:haarach} derives two complementary achievability bounds via Haar random coding on the generalized Stiefel manifold.
Building on these results, Section~\ref{sec:sdmt} introduces \ac{spe} as an asymptotic sensing metric and characterizes the \ac{sdmt} to capture the continuous three-way \ac{sac} tradeoff.
Section~\ref{sec:casestudy} illustrates the derived bounds, interprets them through the lens of the \ac{drt} and \ac{st}, and presents two practical \ac{mimo} \ac{isac} case studies.
Finally, Section~\ref{sec:conclusion} concludes the paper.

\begin{table*}[t]
    \centering
    \caption{Notation for Important Quantities}
    \label{tab:notation}
    \begingroup
    \setlength{\tabcolsep}{4pt}
    \renewcommand{\arraystretch}{1.18}
    \footnotesize
    \begin{tabular}{p{0.12\textwidth}p{0.348\textwidth}!{\vrule width 0.4pt}p{0.12\textwidth}p{0.348\textwidth}}
        \toprule
        \textbf{Notation} & \textbf{Definition} & \textbf{Notation} & \textbf{Definition}\\
        \midrule
        \rowcolor{blue!8}
        $M$ & Number of Tx antennas & $T$ & Blocklength\\
        $N_\zz{c}$ & Number of communication \ac{rx} antennas & $N_\zz{s}$ & Number of sensing \ac{rx} antennas\\
        \rowcolor{blue!8}
        $\RM{X}\in\Complex^{M\times T}$ & Random transmitted codeword matrix & $\RV{\theta}\in\Real^K$ & Latent sensing parameter vector\\
        $\RM{H}_\zz{c}\in\Complex^{\nc\times M}$ & Communication channel matrix & $\RM{H}_\zz{s}\in\Complex^{N_\zz{s}\times M}$ & Sensing channel matrix\\
        \rowcolor{blue!8}
        $\snrc$ & Receive SNR at the communication \ac{rx} & $\zeta_{\zz{sc}}$ & Relative SNR gain of the sensing link\\
        $\RM{R}\in\PSD^{M}$ & Transmit sample covariance, $T^{-1}\RM{X}\RM{X}\ermtrans$ & $\M{R}_0\in\PSD^{M}$ & Sensing-optimal transmit covariance matrix\\
        \rowcolor{blue!8}
        $\kappa_0$ & Rank of $\M{R}_0$ & $\lambda_i$ & $i$-th largest positive eigenvalue of $\M{R}_0$\\
        $r$ & Multiplexing gain & $d$ & Diversity gain\\
        \rowcolor{blue!8}
        $d^*(r)$ & Classical DMT in \cite{ZheTse:J03} & $d_{\M{R}_0}^*(r)$ & Sensing-constrained DMT\\
        $S_{\M{A}}^{(k,n)}\subset\Complex^{k\times n}$ & Generalized Stiefel manifold & $\mathcal{P}_\zz{H}$ & Haar probability measure\\
        \rowcolor{blue!8}
        $P_\zz{out}(R)$ & Outage probability at target rate $R$ & $q$ & Minimum of $\kappa_0$ and $\nc$\\
        $\sigma_i$ & $i$th largest nonzero singular value of $\hcnb\RM{X}/\sqrt{T}$ & $\alpha_i$ & Singular-value exponent, $-\log\sigma_i/\log\snrc$\\
        \rowcolor{blue!8}
        $m$ & number of singular-value exponents $\alpha_i$ below $0.5$ & $g(\V{\alpha})$ & Capacity pre-log\\
        $\mathcal I(\V{\alpha})$ & Fading density exponent & $d^\zz{out}_{\kappa_0}(r)$ & Outage converse bound on $d_{\M{R}_0}^*(r)$\\
        \rowcolor{blue!8}
        $d_{\kappa_0}^\zz{H}(r)$ & Haar coding bound on $d_{\M{R}_0}^*(r)$ & $d_{\kappa_0}^\zz{E}(r)$ & Haar expurgated bound on $d_{\M{R}_0}^*(r)$\\
        $d^*_{\kappa_0}(r)$ & $d_{\M{R}_0}^*(r)$ for $T\geq\nc+\kappa_0$ & $p$ & Minimum of $M$ and $\nc$\\
        \rowcolor{blue!8}
        $s$ & SPE & $d^*_{\M{R}_0}(s,r)$ & SDMT\\
        $\nu_0$ & Nullity of $\M{R}_0$, $M-\kappa_0$ & $\M{R}_{s}(\snrc)\in\PSD^{M}$ & Reference covariance matrix\\
        \rowcolor{blue!8}
        $d_{\zz{ref}}^*(s,r)$ & Reference DMT for fixed $s$ & $\mathcal I_s(\V{\alpha})$ & Sensing-modulated fading density exponent\\
        \bottomrule
    \end{tabular}
    \endgroup
\end{table*}

\textit{Notations:}
Throughout this paper, random variables, vectors, and matrices are written in the form of $\rv{x}$, $\RV{x}$, and $\RM{X}$, respectively.
Their realizations are denoted by $x$, $\V{x}$, and $\M{X}$, respectively.
$\Real^N$ and $\Complex^N$ denote the Euclidean and complex vector spaces with dimension $N$, respectively.
$\PD^N$ and $\PSD^N$ denote the cones of $N\times N$ Hermitian positive definite and positive semidefinite matrices, respectively.
$\jmath=\sqrt{-1}$ denotes the imaginary unit.
$\Re(\cdot)$ and $\Im(\cdot)$ refer to the real and imaginary parts of their argument.
For a matrix $\M{A}$, $\M{A}\trans$, $\M{A}^*$, $\M{A}\ermtrans$, $\det(\M{A})$, $\operatorname{vec}(\M{A})$, and $\operatorname{tr}(\M{A})$ denote the transpose, conjugate, conjugate transpose, determinant, vectorization, and trace of $\M{A}$, respectively.
The column space and null space of $\M{A}$ are denoted by $\operatorname{col}(\M{A})$ and $\operatorname{null}(\M{A})$, respectively.
The symbol $\otimes$ denotes the Kronecker product.
$\Expect_{\rv{x}}\{\cdot\}$ denotes the expectation with respect to the random variable $\rv{x}$, and $\Prob\{\cdot\}$ denotes the probability of its argument.
$\RV{x}\sim\mathcal{P}$ means that $\RV{x}$ has distribution $\mathcal{P}$, and $\overset{\zz{d}}{=}$ denotes equality in distribution.
$\|\V{x}\|_2$ and $\|\M{A}\|_{\zz{F}}$ denote the Euclidean and Frobenius norms, respectively.
The notation $\operatorname{diag}(\cdot)$ represents a diagonal matrix with its diagonal elements given by the arguments.
We write $\V{0}_m$ and $\V{1}_m$ for the $m$-dimensional vectors of zeros and ones, $\M{0}_{m\times n}$ for the $m\times n$ zero matrix, and $\M{I}_m$ for the $m\times m$ identity matrix.
We omit dimension subscripts when clear from context.
$|\Set{A}|$ and $\mathbf{1}_{\Set{A}}(\cdot)$ denote the cardinality and indicator function of $\Set{A}$, respectively.
The notation $\V{x}_{k_1:k_2}$ denotes the vector generated by concatenating the entries of $\V{x}$, i.e., $\V{x}_{k_1:k_2}=[x_{k_1},x_{k_1+1},\cdots,x_{k_2}]\trans$.
We use the convention $\log 0=-\infty$.
For positive functions, $a(x)\doteq b(x)$ means $\lim_{x\to\infty}\frac{\log a(x)-\log b(x)}{\log x}=0$.
The relations $\overset{.}{\leq}$ and $\overset{.}{\geq}$ hold if the limit superior of this ratio is nonpositive and its limit inferior is nonnegative, respectively.
We also use $(\cdot)^{+}\triangleq\max \{0,\cdot\}$. Finally, the notation for important quantities used throughout the paper is summarized in Table~\ref{tab:notation}.

\section{Problem Formulation}\label{sec:sysmod}
\subsection{\ac{mimo} \ac{isac} Model and Scheme}
We consider a \ac{mimo} \ac{isac} system in which the \ac{tx} transmits data to the communication \ac{rx} using unified \ac{sac} codewords, while the sensing \ac{rx} simultaneously performs radar sensing based on the received echoes and the known transmitted codewords.
The \ac{tx}, communication Rx, and sensing \ac{rx} are equipped with $M$, $N_\zz{c}$, and $N_\zz{s}$ antennas, respectively.
The corresponding quasi-static \ac{sac} channels are given by:
\begin{subnumcases}{\label{eq:channelmodel}}
    \RM{Y}_\zz{s}=\sqrt{\frac{\zeta_{\zz{sc}}\snrc}{M}}\RM{H}_\zz{s}\RM{X}+\RM{Z}_\zz{s}, \label{eq:channelmodel_s}\\
    \RM{Y}_\zz{c}=\sqrt{\frac{\snrc}{M}}\RM{H}_\zz{c}\RM{X}+\RM{Z}_\zz{c}, \label{eq:channelmodel_c}
\end{subnumcases}
where $\RM{X}\in\Complex^{M\times T}$ is the transmitted \ac{isac} codeword over a blocklength of $T\geq M$, and
$\RM{Y}_\zz{s}\in\Complex^{N_\zz{s}\times T}$ and $\RM{Y}_\zz{c}\in\Complex^{N_\zz{c}\times T}$ denote the received \ac{sac} signals.
$\RM{H}_\zz{s} = \M{g}(\RV{\theta}) \in \Complex^{N_\zz{s}\times M}$ represents the sensing channel response uniquely determined by a latent random parameter $\RV{\theta}\in\Real^{K}$ via an injective mapping $\M{g}(\cdot)$.
The communication channel $\RM{H}_\zz{c}\in\Complex^{N_\zz{c}\times M}$ undergoes Rayleigh fading with normalized power, i.e. $\operatorname{vec}\left({\RM{H}_\zz{c}}\right)\sim\mathcal{CN}(\V{0},\M{I}_{MN_c})$, and is independent of $\RM{H}_\zz{s}$. The terms $\RM{Z}_\zz{s}$ and $\RM{Z}_\zz{c}$ represent additive white Gaussian noise.
$\hc$ is assumed to be known to the communication \ac{rx}\footnote{This \ac{csi}-R assumption is widely adopted in \ac{isac} theory\cite{AhmKobWig:J22,LuLiuDon:J24,XioLiuCui:J23,WanWanCai:J26}. Extending our \ac{dmt} framework to noncoherent settings\cite{Zhe:T02,ZheTse:J02} is left for future work.}, but not to the transmitter.
Without loss of generality, we let $\RM{X},\RM{H}_\zz{s},\RM{H}_\zz{c}$ have per-entry normalized power, i.e.
\begin{equation}\label{eq:powernormalization}
    \frac{\Expect\left[\text{tr}\left(\RM{X}\RM{X}\ermtrans\right)\right]}{MT}=\frac{\Expect\left[\text{tr}\left(\RM{H}_\zz{s}\RM{H}_\zz{s}\ermtrans\right)\right]}{N_\zz{s}M}=1
\end{equation}
and the entries of $\RM{H}_\zz{c}$, $\RM{Z}_\zz{s}$, and $\RM{Z}_\zz{c}$ are modeled as i.i.d. $\mathcal{CN}(0,1)$.
Under these normalizations, $\snrc$ denotes the receive \ac{snr} at the communication Rx, while $\zeta_{\zz{sc}}$ represents the constant relative \ac{snr} gain of the sensing link.

\begin{figure}[t]
    \centering
    \includegraphics[width=0.5\columnwidth]{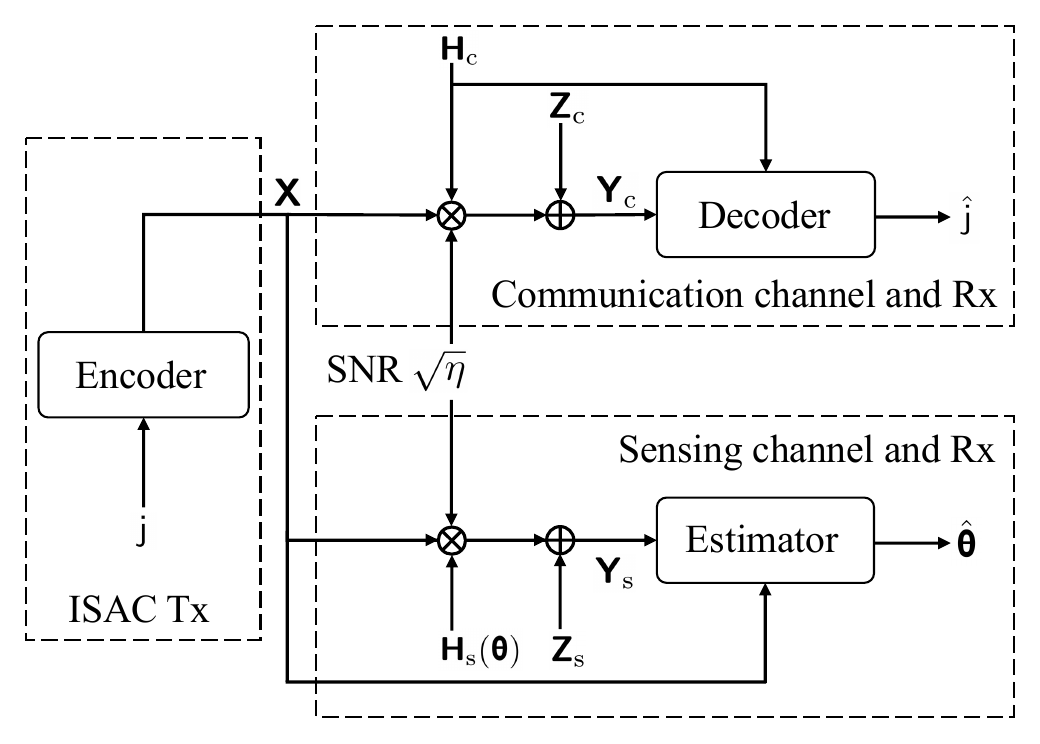}
    \caption{The block diagram of the \ac{isac} scheme. The constant \ac{snr} prefactors ${1/\sqrt{M}}$ and $\sqrt{\zeta_{\zz{sc}}}$ are omitted for brevity.}
    \label{fig:system}
\end{figure}

In \eqref{eq:channelmodel_s}, we adopt the sensing channel model used in the seminal work \cite{XioLiuCui:J23}. Such sensing modeling accommodates diverse sensing tasks through different choices of $\RV{\theta}$ and $\V{g}(\cdot)$, including common scenarios such as target-angle estimation\cite{StoLiXie:J07} and direct estimation of the sensing channel matrix\cite{WanWanCai:J26}.
Together with the communication model \eqref{eq:channelmodel_c}, this \ac{mimo} \ac{isac} model is relevant to urban low-altitude aerial networks, where base stations sense aerial targets through strong \ac{los} echoes while communicating with ground users over links dominated by multipath scattering.

The \ac{isac} system operates as follows.
Let $\mathcal{C}\triangleq\{\M{X}_1,\cdots,\M{X}_{|\mathcal{C}|}\}\subset\Complex^{M\times T}$ be a codebook with $|\mathcal{C}|\geq2$.
The \ac{tx} uniformly selects a message $\rv{j}\in\{1,\cdots,|\mathcal{C}|\}$ and maps it to the corresponding codeword $\RM{X}$.
The \ac{tx} codeword $\RM{X}$ is then transmitted to the \ac{sac} \acp{rx} over the wireless channel \eqref{eq:channelmodel}.
The communication \ac{rx} decodes the received signal $\RM{Y}_\zz{c}$ to obtain an estimate $\hat{\rv{j}}$ of the transmitted message.
The sensing \ac{rx} estimates the latent parameter $\RV{\theta}$ from the received signal $\RM{Y}_\zz{s}$ and the known transmitted codeword $\RM{X}$, yielding the parameter estimate $\hat{\RV{\theta}}$.
The block diagram of the \ac{isac} operating scheme is shown in Fig.~\ref{fig:system}.

\subsection{Sensing Metrics and Fixed Sample Covariance}\label{sec:sysmod:smetric}
This subsection identifies a common codebook constraint imposed by sensing under different performance metrics.
A variety of sensing metrics have been considered in \ac{sac} tradeoff research.
For parameter estimation, representative choices include metrics based on \ac{crb}\cite{XioLiuCui:J23,LiXuSto:J08}, \ac{mmse}\cite{WanWanCai:J26,LuLiuDon:J24}, and \ac{smi}\cite{XieLiuLuo:J25}.

\subsubsection{\ac{crb}}
Among these metrics, the \ac{crb} and its Bayesian variant, the \ac{bcrb} are the most widely adopted\cite{LiuHuaLi:J22}, with \cite{XioLiuCui:J23} providing a representative framework.
Specifically, the conditional \ac{bfim} is defined as
\begin{align}
    \RM{J}_{\RV{\theta}|\RM{X}}\triangleq&\Expect_{\RM{Y}_\zz{s},\RV{\theta}|\RM{X}}\left[
    \frac{\partial \ln p(\RM{Y}_\zz{s}|\RM{X},\RV{\theta})}{\partial \V{\theta}}
    \frac{\partial \ln p(\RM{Y}_\zz{s}|\RM{X},\RV{\theta})}{\partial \V{\theta}\trans}
    \right]+\Expect_{\RV{\theta}}\left[
    \frac{\partial \ln p(\RV{\theta})}{\partial \V{\theta}}
    \frac{\partial \ln p(\RV{\theta})}{\partial \V{\theta}\trans}
    \right]=\frac{\snrc\zeta_{\zz{sc}}T}{M}\M{\Phi}(\RM{R})
    ,\label{eq:bfim}
\end{align}
where $\M{\Phi}(\cdot)$ is an affine map in \cite[Prop. 2]{XioLiuCui:J23}
, and
\begin{equation}
    \RM{R}\triangleq T^{-1}\RM{X}\RM{X}\ermtrans
\end{equation}
is the transmit sample covariance matrix with $\Expect\left[\operatorname{tr}\left(\RM{R}\right)\right]=M$. The corresponding Cram\'{e}r-Rao inequality and \ac{bcrb} are thus
\begin{align}
    \label{eq:sensing_crb}
    \text{BCRB}={\frac{M}{\snrc\zeta_{\zz{sc}}T}\Expect_{\RM{X}}\left[\operatorname{tr}\left(\M{\Phi}^{-1}(\RM{R})\right)\right]}&=\Expect_{\RM{X}}\left[\operatorname{tr}\left(\RM{J}_{\RV{\theta}|\RM{X}}^{-1}\right)\right]\leq \Expect\left(\|\hat{\RV{\theta}}-\RV{\theta}\|_2^2\right)
\end{align}

\subsubsection{Channel \ac{mmse} \& \ac{smi}}
For direct estimation of $\RM{H}_\zz{s}$, i.e., $\RV{\theta}=\left(\Re\left[\operatorname{vec}\left(\RM{H}_\zz{s}\right)\right]\trans,\Im\left[\operatorname{vec}\left(\RM{H}_\zz{s}\right)\right]\trans\right)\trans$, the \ac{mmse} and \ac{smi} metrics are studied in \cite{WanWanCai:J26} and \cite{XieLiuLuo:J25}, respectively. Consider a Kronecker spatial correlation channel model $\operatorname{vec}(\RM{H}_\zz{s}\ermtrans)\sim\mathcal{CN}(\V{0},\M{\Sigma}_\zz{s})$, with $\M{\Sigma}_\zz{s}\triangleq\M{\Sigma}_\zz{r}\trans\otimes\M{\Sigma}_\zz{t}$
where $\M{\Sigma}_\zz{t}\in\PSD^M$ and $\M{\Sigma}_\zz{r}\in\PSD^{N_\zz{s}}$ describe the transmit and receive spatial correlation.
Let $\M{\Sigma}_\zz{s}=\M{U}_\zz{s}\M{\Lambda}_\zz{s}\M{U}_\zz{s}\ermtrans$ be the compact eigendecomposition of $\M{\Sigma}_\zz{s}$.
By a straightforward reformulation of the expressions in \cite{WanWanCai:J26} and \cite{XieLiuLuo:J25}, the \ac{mmse} and \ac{smi} are, respectively,
\begin{align}
    \text{MMSE}=&\Expect_{\RM{X}}\!\left[\operatorname{tr}\!\left(\left[\M{\Lambda}_\zz{s}^{-1}
    +\frac{\snrc\zeta_{\zz{sc}}T}{M}\M{U}_\zz{s}\ermtrans
    (\M{I}_{N_\zz{s}}\otimes\RM{R})\M{U}_\zz{s}\right]^{-1}\right)\right],\label{eq:sensing_mmse}
    \\
    \text{SMI}=&\Expect_{\RM{X}}\!\left\{\log_2\det\left[\M{\Lambda}_\zz{s}^{-1}
    +\frac{\snrc\zeta_{\zz{sc}}T}{M}\M{U}_\zz{s}\ermtrans
    (\M{I}_{N_\zz{s}}\otimes\RM{R})\M{U}_\zz{s}\right]\right\}+\log_2\det\M{\Lambda}_\zz{s}.\label{eq:sensing_smi}
\end{align}

By the convexity of $\operatorname{tr}[(\cdot)^{-1}]$ and $-\log_2\det(\cdot)$ on $\PD^N$, Jensen's inequality provides bounds on these sensing metrics.
For the \ac{bcrb} in \eqref{eq:sensing_crb}, the affine structure of $\M{\Phi}(\cdot)$ gives
\begin{equation}
    \Expect_{\RM{X}}\left[\operatorname{tr}\left(\M{\Phi}^{-1}(\RM{R})\right)\right]\geq \operatorname{tr}\left[\left(\Expect_{\RM{X}}\M{\Phi}(\RM{R})\right)^{-1}\right]=\operatorname{tr}\left[\left(\M{\Phi}(\Expect_{\RM{X}}\RM{R})\right)^{-1}\right]
\end{equation}
Applying the same argument to \eqref{eq:sensing_mmse} and \eqref{eq:sensing_smi} shows that \ac{crb}, \ac{mmse}, and \ac{smi} share a common preference for a deterministic sample covariance matrix.
Furthermore, \cite[Props.~4 and~5]{XioLiuCui:J23} provides explicit conditions for the uniqueness of the sensing-optimal sample covariance matrix, which may be rank-deficient\cite[Cor.~2]{XioLiuCui:J23}.

To conclude, sensing favors \ac{mimo} codebooks whose codewords share a common sample covariance matrix.
This motivates us to consider a common sensing-constrained \ac{mimo} \ac{isac} transmission scheme through the constraint
$\RM{R}=\Expect_{\RM{X}}\RM{R}=\M{R}$ with $\M{R}\in\PSD^{M}$.
\begin{remark}
    Our framework also applies to sensing channel models with non-Bayesian parameters, as commonly seen in radar and sensing-centric \ac{isac} studies\cite{LiXuSto:J08,LiuHuaLi:J22}.
    The corresponding \ac{crb} has the same $\Expect[\operatorname{tr}[(\cdot)^{-1}]]$ structure, leading to the same preference for a deterministic sample covariance\cite{LiXuSto:J08}.
    Besides, our sample covariance constraint encompasses \ac{ustm}\cite{HocMar:J00,HocMarRic:J00} as a special case, thus also providing further characterizations of \ac{ustm}'s communication performance.
\end{remark}

Although our subsequent analysis applies to codebooks with arbitrary fixed sample covariance matrix, the question posed in the introduction motivates us to begin with the sensing-optimal case to first characterize how much diversity and multiplexing one must sacrifice to incorporate optimal sensing capabilities. That is,
\begin{equation}\label{eq:sensingconstraint}
    \RM{R}=\Expect_{\RM{X}}\RM{R}=\M{R}_0,\quad \text{with probability one},
\end{equation}
where $\M{R}_0$ is the sensing-optimal covariance determined by the specific sensing channel model and the sensing metric. Let $\kappa_0\triangleq\operatorname{rank}(\M{R}_0)$ and denote its positive eigenvalues by $\lambda_1\geq\cdots\geq\lambda_{\kappa_0}>0$. We write the eigendecomposition
\begin{equation}\label{eq:r0evd}
    \M{R}_0=\M{U}\ermtrans\M{\Lambda}\M{U}
    =\M{U}_{+}\ermtrans\M{\Lambda}_+\M{U}_{+},
\end{equation}
where$\M{\Lambda}\triangleq\operatorname{diag}(\lambda_1,\cdots,\lambda_{\kappa_0},\V{0}_{1\times (M-\kappa_0)})\triangleq\operatorname{diag}(\V{\lambda})$,  $\M{\Lambda}_+\triangleq\operatorname{diag}(\lambda_1,\cdots,\lambda_{\kappa_0})\triangleq\operatorname{diag}(\V{\lambda}_+)$, and $\M{U}\in\Complex^{M\times M}$ is unitary. The matrix $\M{U}_{+}$ consists of the first $\kappa_0$ rows of $\M{U}$.

\subsection{Diversity, Multiplexing and Sensing-Constrained DMT}
This subsection introduces diversity and multiplexing gains as the fundamental communication metrics for \ac{mimo} \ac{isac} and establishes the sensing-constrained \ac{dmt}.
In \ac{mimo} communications, diversity and multiplexing gains characterize the high-\ac{snr} scaling of the decoding error probability $P_\zz{e}\triangleq\Prob(\hat{\rv{j}}\neq\rv{j})$ and the transmission rate $R\triangleq(\log |\mathcal{C}|)/T$, respectively.
Their interplay is captured by the celebrated \ac{dmt}\cite{ZheTse:J03}, which provides an asymptotic framework for jointly characterizing reliability and rate.

Specifically, since higher \ac{snr} permits larger codebooks, a communication scheme $\{\mathcal{C}(\snrc)\}$ is described by a family of codebooks $\mathcal{C}(\snrc)$ indexed by the SNR $\snrc$. The corresponding diversity and multiplexing gains are defined as follows.
\begin{definition}[Diversity, Multiplexing and the DMT {\cite[Def.~1]{ZheTse:J03}}]\label{def:dmt}
    For a communication scheme $\{\mathcal{C}(\snrc)\}$, let $R(\snrc)\triangleq(\log|\mathcal{C}(\snrc)|)/T$ and $P_\zz{e}(\snrc)$ denote its rate and average decoding error probability, respectively. The scheme achieves multiplexing gain $r\geq 0$ and diversity gain $d\geq 0$ if
    \begin{subequations}\label{eq:defdm}
        \begin{align}
        \liminf_{\snrc\to\infty}\frac{R(\snrc)}{\log\snrc}&=r\\
        \liminf_{\snrc\to\infty} \frac{-\log P_\zz{e}(\snrc)}{\log \snrc}&=d.
        \end{align}
    \end{subequations}
    The \ac{dmt} $d^*(r)$ is
    \begin{equation}
        \begin{split}
            d^*(r)\triangleq
            \sup\{d:(r,d)\text{ is achievable with a scheme } \{\mathcal{C}(\snrc)\}\}.
        \end{split}\nonumber
    \end{equation}
    The maximal diversity and multiplexing gains are defined by $d^*_{\zz{max}}\triangleq d^*(0)$ and $r^*_{\zz{max}}\triangleq\sup\{r:d^*(r)>0\}$, respectively.
\end{definition}

The \ac{dmt} characterizes the fundamental tradeoff between diversity and multiplexing.
For $T\geq M+\nc-1$, Zheng and Tse\cite{ZheTse:J03} showed that the maximal diversity and multiplexing gains are $d^*_{\zz{max}}=M\nc$ and $r^*_{\zz{max}}=\min\{M,\nc\}$, respectively.
Over $0\leq r\leq r^*_{\zz{max}}$, the \ac{dmt} $d^*(r)$ is the piecewise-linear function connecting the points $(k,d^*(k))$, where
\begin{equation}\label{eq:originaldmt}
    d^*(k)=(M-k)(\nc-k),\quad k=0,\cdots,\min\{M,\nc\}
\end{equation}
which can be achieved with Gaussian random codebooks.

To understand how sensing shapes diversity and multiplexing, we consider the \ac{dmt} with the sensing-constrained \ac{mimo} \ac{isac} transmission scheme discussed in Section~\ref{sec:sysmod:smetric}, and begin with the sensing-optimal case \eqref{eq:sensingconstraint}.
Given covariance $\M{R}_0$, a sensing-constrained communication scheme $\{\mathcal{C}_{\M{R}_0}(\snrc)\}$ is defined by a family of codebooks $\mathcal{C}_{\M{R}_0}(\snrc)$ indexed by $\snrc$, with each codeword lying on the set:
\begin{equation}
    \{\M{X}\in\Complex^{M\times T}:\M{X}\M{X}\ermtrans=T\M{R}_0\}.
\end{equation}
With the definitions of diversity and multiplexing gains in \eqref{eq:defdm} readily extending to the sensing-constrained setting, we consider the following sensing-constrained \ac{dmt}.

\begin{definition}[Sensing-Constrained \ac{dmt}]
    With $\M{R}_0\in\PSD^M$, the sensing-constrained \ac{dmt} $d_{\M{R}_0}^*(r)$ is
    \begin{align}
            d_{\M{R}_0}^*(r)\triangleq
            \sup\{&d:(r,d)\text{ is achievable with a sensing-constrained scheme } \{\mathcal{C}_{\M{R}_0}(\snrc)\}\}.\nonumber
    \end{align}
    The maximal sensing-constrained diversity and multiplexing gains are defined by $d^*_{\M{R}_0,\zz{max}}\triangleq d_{\M{R}_0}^*(0)$ and $r^*_{\M{R}_0,\zz{max}}\triangleq\sup\{r:d_{\M{R}_0}^*(r)>0\}$, respectively.
\end{definition}

In comparison with the classic \ac{dmt} $d^*(r)$, the sensing-constrained \ac{dmt} $d_{\M{R}_0}^*(r)$ directly characterizes the amount of diversity and multiplexing sacrificed by limiting the sample covariance to $\M{R}_0$ with potential rank deficiency, and offers the starting point of the $\ac{sdmt}$, whose formulation is introduced in Section~\ref{sec:sdmt}.

\section{Outage Converse Bound of sensing-constrained \ac{dmt}}
\label{sec:converse}
In this section, we establish a converse bound for the sensing-constrained \ac{dmt} $d_{\M{R}_0}^*(r)$ through an outage analysis. Specifically, we first show that the sensing constraint confines codewords to a generalized Stiefel manifold with useful geometric properties. Using these properties, we then derive the exact outage probability exponent under the sensing constraint for target rate $R(\snrc)=r\log\snrc>0$, which serves as a converse bound for the sensing-constrained \ac{dmt}.

\subsection{Generalized Stiefel Manifold and Its Properties}
We first introduce some geometric tools to be used throughout the paper. Since we are considering the communication performance when transmitting with sample covariance constraint $\RM{X}\RM{X}\ermtrans=T\M{R}_0$,
sets of the form $\left\{\M{X}\in\Complex^{k\times n};\M{X}\M{X}\ermtrans=\M{A}\right\}$, with $\M{A}\in\PSD^k$, are central to our analysis.
Fortunately, they belong to the family of generalized Stiefel manifolds, defined below:
\begin{definition}[Generalized Stiefel Manifold]\label{def:stiefel}
    \footnote{Terminology varies across the literature. In optimization, ``generalized Stiefel manifold'' often denotes $\{\M{X}:\M{X}\trans\M{A}\M{X}=\M{I}\}$ for real $\M{X}$ and symmetric $\M{A}\succ\M{0}$ \cite{AbsMahSep:B08}. The term ``rescaled complex Stiefel manifold'' is used for $\M{X}\M{X}\ermtrans=\M{\Lambda}$ with positive-definite diagonal $\M{\Lambda}$ in \cite{XioLiuCui:J23}.
    For $\M{A}\in\PD^{k}$, $S_{\M{A}}^{(k,n)}$ is also referred to as ``Stiefel $\M{A}$-manifold'' \cite{Chi:B03} and ``$\sqrt{\M{A}}$-transformed Stiefel manifold''  \cite{Str:J11}.
    Here, we also allow singular $\M{A}$.}
    For a matrix $\M{A}\in\PSD^k$ and an integer $n
    \geq\rank{A}$, a generalized Stiefel manifold is
    \begin{equation}
        S_{\M{A}}^{(k,n)}\triangleq\left\{\M{X}\in\Complex^{k\times n};\M{X}\M{X}\ermtrans=\M{A}\right\}
    \end{equation}
    which is a smooth embedded real submanifold of $\Complex^{k\times n}$ with dimension $\rank{A}(2n-\rank{A})$\cite{Chi:B03,Lee:B03}.
    Notably, the standard complex Stiefel manifold $S_{\M{I}_k}^{(k,n)}=\{\M{X}\in\Complex^{k\times n};\M{X}\M{X}\ermtrans=\M{I}_k\}$ and the unitary group $U(n)\triangleq\{\M{U}\in\Complex^{n\times n}; \M{U}\M{U}\ermtrans=\M{I}_{n}\}$ are special cases of generalized Stiefel manifolds.
\end{definition}

In this work, we always view any generalized Stiefel manifold $S_{\M{A}}^{(k,n)}$ as an embedded submanifold of $\Complex^{k\times n}$, and endow the generalized Stiefel manifolds with the standard Euclidean metric induced by this natural embedding. That is, for any tangent vectors $\M{\Delta}_1,\M{\Delta}_2$ in the tangent space $\zz{T}_{\M{S}}S_{\M{A}}^{(k,n)}$ of $\M{S}\in S_{\M{A}}^{(k,n)}$, the metric tensor is given by
\begin{equation}
    g(\M{\Delta}_1,\M{\Delta}_2)\triangleq\Re\{\text{tr}(\M{\Delta}_1 \M{\Delta}_2\ermtrans)\}
\end{equation}
with the corresponding norm $\|\cdot\|\triangleq \sqrt{g(\cdot,\cdot)}$, and the induced Euclidean volume measure on $S_{\M{A}}^{(k,n)}$ is denoted as $\operatorname{Vol}(\cdot)$.

Note that the unitary group $U(n)$ exerts a smooth and transitive group action on $S_{\M{A}}^{(k,n)}$ via right matrix multiplication, thus $S_{\M{A}}^{(k,n)}$ is a $U(n)$-homogeneous space\cite{Lee:B03}. There exists a unique $U(n)$-invariant probability measure, the Haar measure, on $S_{\M{A}}^{(k,n)}$.
The following lemma collects the properties of this measure needed for our subsequent analysis.

\begin{lemma}[Haar Probability Measure on $S_{\M{A}}^{(k,n)}$]\label{lem:stielfelproperty}
    \begin{enumerate}[(a)]
        \item
        The metric $g(\cdot,\cdot)$ and measure $\operatorname{Vol}(\cdot)$ are $U(n)$-invariant, and the uniform probability measure
        \begin{equation}\label{eq:haardef}
        \mathcal{P}_\zz{H}(\cdot)\triangleq \operatorname{Vol}(\cdot)/\operatorname{Vol}(S_{\M{A}}^{(k,n)})
        \end{equation}
        is the unique $U(n)$-invariant probability measure on $S_{\M{A}}^{(k,n)}$, i.e. the Haar probability measure.\label{prop:homogeneous}
        \item The Haar distribution is preserved under deterministic left matrix multiplication: Let random matrix $\RM{F}\sim\mathcal{P}_\zz{H}$ on $S_{\M{A}}^{(k,n)}$. For any $\M{K}\in \Complex^{m\times k}$, $\M{K}\RM{F}\sim\mathcal{P}_\zz{H}$ on $S_{\M{K}\M{A}\M{K}\ermtrans}^{(m,n)}$.\label{prop:invariancestay}
    \end{enumerate}
\end{lemma}
\begin{proof}
    See Appendix~\ref{appen:prop:stiefelproperty}.
\end{proof}

Although the properties in Lemma~\ref{lem:stielfelproperty} follow from standard geometric arguments\cite{Lee:B03,Lee:B18}, this formulation may facilitate the broader use of these geometric tools in information theory, as sample covariance constraints appear regularly in the \ac{mimo} literature\cite{XioLiuCui:J23,LiXuSto:J08,WanWanCai:J26}.
For example, the involved derivation in \cite[Appen. I-B]{XioLiuCui:J23} is a special case of Lemma~\ref{lem:stielfelproperty}-(b).

\begin{remark}
    We can now give a geometric perspective of communication with fixed sample covariance.
    The transmitted codewords lie on a generalized Stiefel manifold embedded in $\Complex^{M\times T}$. With a channel realization $\M{H}_\zz{c}$, they are mapped onto the noiseless \ac{rx} manifold embedded in $\Complex^{\nc\times T}$, i.e.
    \begin{align}\label{eq:receiveconstraint}
        \RM{X}\in S_{T\M{R}_0}^{(M,T)},\quad
            \sqrt{\frac{\snrc}{M}}\M{H}_\zz{c}\RM{X}\in S_{\frac{\snrc T}{M}{\M{H}_\zz{c}\M{R}_0\M{H}_\zz{c}\ermtrans}}^{(N_\zz{c},T)}.
    \end{align}
    Additive noise $\RM{Z}_\zz{c}$ perturbs the noiseless received signal in the ambient Euclidean space $\Complex^{\nc\times T}$, yielding the observation $\RM{Y}_\zz{c}$.
    As \ac{snr} $\snrc$ increases, the \ac{rx} manifold ``inflates'' relative to the noise scale, suggesting that the manifold's geometry governs the diversity and multiplexing gain as $\snrc\to\infty$.
    This intuition is solidified in the remainder of this section.
\end{remark}

\subsection{Outage Characterization}\label{sec:converse:outagech}
To establish the converse bound, we first formulate the outage event for the following fading channel:
\begin{equation}
    \label{eq:compoundch}
    \RM{Y}_{\zz{c},t}=\sqrt{\frac{\snrc}{M}}\RM{H}_\zz{c}\RM{X}_t+\RM{Z}_{\zz{c},t}, \quad t=1,2,\dots
\end{equation}
where infinite blocks are transmitted via the same fading channel $\RM{H}_\zz{c}$, and each block is constrained on the sensing-optimal manifold, i.e., $\RM{X}_t\in S_{T\M{R}_0}^{(M,T)}$. Omitting subscript $t$ for brevity, the outage probability\cite{ElKim:B11} at target rate $R$ is:
\begin{equation}\label{eq:outageformulation}
    P_\zz{out}(R)=\min_{\mathcal{P}_{\RM{X}};\RM{X}\indep\RM{H}_\zz{c}}\left\{P_{\RM{H}_\zz{c}}\left(I_{\RM{H}_\zz{c}}(\RM{X};\RM{Y}_\zz{c})<TR\right)\right\},
\end{equation}
where $\indep$ denotes the independence of random variables and $\mathcal{P}_{\RM{X}}$ denotes the probability measure of $\RM{X}$.
It's important to note that given a fixed realization $\M{H}_\zz{c}$, we use $I_{\M{H}_\zz{c}}(\RM{X};\RM{Y}_\zz{c})\triangleq I(\RM{X};\RM{Y}_\zz{c}|\hc=\hcnb)$ to signify the mutual information conditioned on such realization, whereas $I_{\RM{H}_\zz{c}}(\RM{X};\RM{Y}_\zz{c})$ represents the associated random variable with random $\hc$, different from the scalar $I(\RM{X};\RM{Y}_\zz{c}|\hc)=\Expect_{\hc}\left[ I_{\RM{H}_\zz{c}}(\RM{X};\RM{Y}_\zz{c})\right]$. We use the same convention for mutual information and differential entropy throughout the paper.

This outage formulation is relevant since, for target rate $R(\snrc)=r\log\snrc>0$ corresponding to multiplexing gain $r$, the polynomial decay exponent of $P_\zz{out}(r\log\snrc)$, i.e. the outage probability exponent, provides a converse bound on the sensing-constrained \ac{dmt}\cite{ZheTse:J03}, as we show later.

To calculate \eqref{eq:outageformulation}, with channel realization $\hcnb$, we have
\begin{equation}\label{eq:mutualinformation}
\begin{split}
    I_{\M{H}_\zz{c}}(\RM{X};\RM{Y}_\zz{c})
    &=h_{\M{H}_\zz{c}}(\RM{Y}_\zz{c})-h_{\M{H}_\zz{c}}(\RM{Y}_\zz{c}|\RM{X})=h\left(\sqrt{\frac{\snrc}{M}}\M{H}_\zz{c}\RM{X}+\RM{Z}_\zz{c}\right)-N_\zz{c}T\log (\pi e).
\end{split}
\end{equation}
Since $S_{\frac{\snrc T}{M}{\M{H}_\zz{c}\M{R}_0\M{H}_\zz{c}\ermtrans}}^{(N_\zz{c},T)}$ is homogeneous, intuitively, the uniform distribution $\mathcal{P}_\zz{H}$ on the noiseless Rx manifold should maximize $I_{\M{H}_\zz{c}}(\RM{X};\RM{Y}_\zz{c})$.
By Lemma~\ref{lem:stielfelproperty}-(b), this uniform distribution is induced by choosing $\RM{X}\sim\mathcal{P}_\zz{H}$, regardless of the channel realization $\M{H}_\zz{c}$.
The following proposition verifies this intuition.
 \begin{proposition}\label{prop:maxmutual}
    The maximum mutual information \eqref{eq:mutualinformation} and the outage probability \eqref{eq:outageformulation} are both obtained by $\mathcal{P}_\zz{H}$ on $S_{T\M{R}_0}^{(M,T)}$, i.e.
    \begin{equation}\label{eq:argmaxmi}
            \mathcal{P}_\zz{H}\in\underset{\mathcal{P}_{\RM{X}}}{\operatorname{argmax}}\left[I_{\M{H}_\zz{c}}(\RM{X};\RM{Y}_\zz{c})\right],
    \end{equation}
    as $\mathcal{P}_\zz{H}$ maximizes $I_{\M{H}_\zz{c}}(\RM{X};\RM{Y}_\zz{c})$ regardless of $\hcnb$, thus
    \begin{equation}\label{eq:argminout}
        \begin{split}
            \mathcal{P}_\zz{H}\in\underset{\mathcal{P}_{\RM{X}};\RM{X}\indep\RM{H}_\zz{c}}{\operatorname{argmin}}\left\{P_{\RM{H}_\zz{c}}\left(I_{\RM{H}_\zz{c}}(\RM{X};\RM{Y}_\zz{c})<TR\right)\right\}.
        \end{split}
    \end{equation}
\end{proposition}
\begin{proof}
See Appendix~\ref{appen:prop:maxmutual}.
\end{proof}
\begin{remark}
    For \ac{awgn} channels with inputs constrained to compact smooth Euclidean submanifolds, \cite{Wei:T17} shows that the uniform input distribution is asymptotically capacity-achieving at high \ac{snr}.
    For the generalized Stiefel manifolds considered here, Proposition~\ref{prop:maxmutual} establishes that $\mathcal{P}_\zz{H}$, which is also the uniform distribution by Lemma \ref{lem:stielfelproperty}-(a), maximizes mutual information at every \ac{snr} and for every channel realization.
\end{remark}

By Proposition \ref{prop:maxmutual}, we henceforth assume in this section that
\begin{equation}
    \RM{X}\sim \mathcal{P}_\zz{H}
    \text{ on } S_{T\M{R}_0}^{(M,T)}.
\end{equation}
Next, we apply the \ac{svd} to $\M{H}_\zz{c}\RM{X}$ to isolate the singular values governing the mutual information $I_{\M{H}_\zz{c}}(\RM{X};\RM{Y}_\zz{c})$.
Using the notation $ q\triangleq \min(\kappa_0,\nc)$
and utilizing the fact that $\M{H}_\zz{c}\RM{X}$ only has up to $q$ non-zero singular values, we use the decomposition
\begin{align}
\begin{split}\label{eq:svd}
\frac{1}{\sqrt{T}}\M{H}_\zz{c}\RM{X}
&=\underbrace{\M{V}\ermtrans}_{\in U(\nc)}
\underbrace{\begin{bmatrix}
    \M{\Sigma}\\
    \M{0}_{(\nc-q)\times q}
\end{bmatrix}}_{\triangleq{\M{\Sigma}_{\zz{0}}}\in\Complex^{\nc\times q}}
\underbrace{\RM{W}}_{\in S_{\M{I}_{q}}^{(q,T)}}=\M{V}\ermtrans\M{\Sigma}_{\zz{0}}\RM{W},\\
 \M{\Sigma}&=\operatorname{diag}(\sigma_1,\cdots,\sigma_q)\triangleq \operatorname{diag}(\V{\sigma})
\end{split}
 \end{align}
with $\sigma_1\geq\cdots\geq\sigma_q\geq0$ being the nontrivial singular values. Given a channel realization $\hcnb$, $\M{V}, \M{\Sigma}$ are non-random
as they follow the eigendecomposition
\begin{equation}\label{eq:evd}
    \hcnb\M{R}_0\hcnb\ermtrans=\M{V}\ermtrans{\M{\Sigma}_{\zz{0}}}{\M{\Sigma}_{\zz{0}}}\ermtrans\M{V}=\M{V}\ermtrans\operatorname{diag}(\V{\sigma},\V{0}_{1\times(\nc-q)})^2\M{V}.
\end{equation}
By Lemma~\ref{lem:stielfelproperty}-(b), the Haar distribution of $\RM{X}$ and $\hcnb \RM{X}$ ensures that we can choose
\begin{align}
    \RM{W} \sim \mathcal{P}_\zz{H} \text{ on } S_{\M{I}_{q}}^{(q,T)}.
\end{align}

Utilizing the \ac{svd} in \eqref{eq:svd}, with channel realization $\hcnb$, we may left-multiply the received signal $\RM{Y}_\zz{c}=\sqrt{\frac{\snrc T}{M}}\M{V}\ermtrans\M{\Sigma}_{\zz{0}}\RM{W}+\RM{Z}_\zz{c}$ by $\M{V}$ to yield an equivalent channel. Specifically,
with notation
\begin{equation}
    \RM{C} \triangleq \sqrt{\frac{\snrc T}{M}}{\M{\Sigma}_{\zz{0}}}\RM{W}
    =
    \sqrt{\frac{\snrc T}{M}}
    \begin{bmatrix}
        \operatorname{diag}\left(\sigma_1,\cdots,\sigma_q\right)\\
        \M{0}_{(\nc-q)\times q}
    \end{bmatrix}
    \RM{W},
\end{equation}
and $\RM{C}\sim\mathcal{P}_\zz{H}$ on $S_{\frac{\snrc T}{M}{\M{\Sigma}_{\zz{0}}}{\M{\Sigma}_{\zz{0}}}\ermtrans}^{(\nc,T)}$, the following equations hold
\begin{align}
    I_{\M{H}_\zz{c}}(\RM{X};\RM{Y}_\zz{c})
    &\overset{(a)}{=}h\left({\sqrt{\frac{\snrc T }{M}}{\M{\Sigma}_{\zz{0}}}\RM{W}}+\RM{Z}_\zz{c}\right)-N_\zz{c}T\log (\pi e)=h_{\V{\sigma}}(\RM{C}+\RM{Z}_\zz{c})-N_\zz{c}T\log (\pi e)=I_{\V{\sigma}}\left(\RM{W};\RM{C}+\RM{Z}_\zz{c}\right),\label{eq:XequalsC}
\end{align}
where $(a)$ uses \eqref{eq:mutualinformation} with the fact that $|\det\M{V}|=1$ and $\M{V}\RM{Z}_\zz{c}\overset{\zz{d}}{=}\RM{Z}_\zz{c}$.
The equalities in \eqref{eq:XequalsC} effectively construct an equivalent communication channel with input $\RM{W}$ and output $\RM{C}+\RM{Z}_\zz{c}={\sqrt{\frac{\snrc T }{M}}{\M{\Sigma}_{\zz{0}}}\RM{W}}+\RM{Z}_\zz{c}$.
It indicates that $\hcnb$ determines the mutual information $I_{\M{H}_\zz{c}}(\RM{X};\RM{Y}_\zz{c})=I_{\V{\sigma}}(\RM{W};\RM{C}+\RM{Z}_\zz{c})$ only through the singular values $\V{\sigma}$, which is non-decreasing in each component $\sigma_i$.

To characterize outage with rising \ac{snr} $\snrc$ and the target rate $R(\snrc)=r\log\snrc$, we use the following singular-value exponents as a change-of-variable to $\V{\sigma}$ to quantify the degree of channel singularity on an appropriate log-\ac{snr} scale.

\begin{definition}[Singular-Value Exponents]
    Let $\sigma_1\geq\cdots\geq\sigma_q>0$ denote the nonzero singular values of $\frac{1}{\sqrt{T}}\M{H}_\zz{c}\RM{X}$. For $\snrc>1$, define the singular-value exponents as
    \begin{equation}\label{eq:alphadef}
        \alpha_i\triangleq-\frac{\log\sigma_i}{\log\snrc},
        \quad 1\leq i\leq q.
    \end{equation}
    We write $\V{\alpha}\triangleq(\alpha_1,\cdots,\alpha_q)$, with $\alpha_1\leq\cdots\leq\alpha_q$.
    For fixed $\snrc$, $\V{\alpha}$ is determined by the channel realization $\hcnb$ through \eqref{eq:evd}. With random $\hc$, the resulting random vector is $\RV{\alpha}$.
\end{definition}

Under the change of variables \eqref{eq:alphadef}, the mutual information in \eqref{eq:XequalsC} can equivalently be expressed as a function of $\snrc$ and $\V{\alpha}$.
We can rewrite $\RM{C}$ as
\begin{equation}\label{eq:CW}
    \RM{C}=\sqrt{\frac{T}{M}}
    \begin{bmatrix}
        \operatorname{diag}\left(\snrc^{0.5-\alpha_1},\cdots,\snrc^{0.5-\alpha_q}\right)\\
        \M{0}_{(\nc-q)\times q}
    \end{bmatrix}
    \RM{W}.
\end{equation}

\begin{remark}
Since $\RM{W}$ is uniform on the standard Stiefel manifold $S_{\M{I}_{q}}^{(q,T)}$, neglecting the last $\nc-q$ rows of $\RM{C}$, \eqref{eq:CW} characterizes an ``inflation'' process in $\Complex^{q\times T}$. Specifically, while the rising \ac{snr} drives a polynomial expansion of the generalized Stiefel manifold with an exponential order of $0.5$, the channel $\M{H}_\zz{c}$ moderates this growth by reducing the expansion order by $\alpha_i$. When the composite channel $\M{H}_\zz{c}\RM{X}$ exhibits atypically small singular values (i.e., high $\alpha_i$), the output manifold $S_{\frac{\snrc T}{M}{\M{\Sigma}_{\zz{0}}}{\M{\Sigma}_{\zz{0}}}\ermtrans}^{(\nc,T)}$ wouldn't be inflated enough to support reliable communication at target rate, that is when the outage event appears, i.e., the channel realization $\hcnb$ is in ``deep fade'' \cite{ZheTse:J03}.
\end{remark}

By \eqref{eq:XequalsC} and set target rate $R=r\log\snrc>0$, we identify the non-asymptotic outage event by the set of singular-value exponents
\begin{equation}\label{eq:Aosnr}
    {\mathcal{A}_{\snrc}^\zz{o}}\triangleq\{\V{\alpha}\in \Real^q ;I_{\V{\alpha}}(\RM{W};\RM{C}+\RM{Z}_\zz{c})< Tr\log\snrc, \alpha_i\leq\alpha_{i+1}\}
\end{equation}
which lies on the $\V{\alpha}$-space, and the outage probability \eqref{eq:outageformulation} can be reformulated as
\begin{equation}\label{eq:outagereformulation}
        P_\zz{out}(r\log\snrc)=\Prob({\mathcal{A}_{\snrc}^\zz{o}})=\int \mathbf{1}_{{{\mathcal{A}_{\snrc}^\zz{o}}}}(\V{\alpha})p_{\RV{\alpha}}(\V{\alpha})\zz{d}\V{\alpha}.
\end{equation}
To derive an asymptotic result for \eqref{eq:outagereformulation}, we first characterize the point-wise limit of $I_{\V{\alpha}}(\RM{W};\RM{C}+\RM{Z}_\zz{c})$ with fixed $\V{\alpha}$ realizations in the high-\ac{snr} regime.

\subsection{Asymptotic Mutual Information}\label{sec:converse:asymptoticmi}
In this subsection, we characterize the mutual information  $I_{\V{\alpha}}(\RM{W};\RM{C}+\RM{Z}_\zz{c})$ for fixed $\V{\alpha}$ as $\snrc \to \infty$. According to  \eqref{eq:CW},
the exponents $\{0.5-\alpha_i\}$ govern how the equivalent channel scales across dimensions,
implying that the effective communication is predominantly determined by singular-value exponents satisfying $\alpha_i < 0.5$.
We define
\begin{equation}\label{eq:mdef}
    m \triangleq \left|\{i \mid \alpha_i < 0.5\}\right|.
\end{equation}
Since $m=0$ results in a trivially bounded mutual information and outage is unavoidable, we focus on the $m > 0$ case, where $\alpha_m$ is the largest singular-value exponent satisfying $\alpha_i < 0.5$.
The following proposition shows that $\V{\alpha}_{1:m}$ indeed dominates the growth of the mutual information.

\begin{proposition}\label{prop:onehalf}
    Given $\V{\alpha}$, define $\RM{W}_1\sim \mathcal{P}_\zz{H}$ on $S_{\M{I}_m}^{(m,T)}$ and let $\RM{Z}_\zz{c1}\in\Complex^{m\times T}$ be a noise random matrix with i.i.d. $\mathcal{CN}(0,1)$ entries. Using the notation
    \begin{equation}\label{eq:appen:sigmaalpha}
        \M{\Xi}_{\snrc,\V{\alpha}}\triangleq\operatorname{diag}(\xi_1,\cdots,\xi_m)\triangleq{\sqrt{\frac{T}{M}}{\operatorname{diag}(\snrc^{0.5-\V{\alpha}_{1:m}})}}
    \end{equation}
    and define
    \begin{equation}
        \RM{C}_1\triangleq \M{\Xi}_{\snrc,\V{\alpha}} \RM{W}_1\sim\mathcal{P}_\zz{H} \text{ on } S_{\M{\Xi}_{\snrc,\V{\alpha}}^2}^{(m,T)},
    \end{equation}
    as $\snrc\to\infty$, the following asymptotic equivalence holds:
    \begin{equation}\label{eq:asympequivalence}
        \lim_{\snrc\to\infty}\frac{I_{\V{\alpha}}\left(\RM{W}_1;\RM{C}_1+\RM{Z}_\zz{c1}\right)}{I_{\V{\alpha}}(\RM{W};\RM{C}+\RM{Z}_\zz{c})}=
        \lim_{\snrc\to\infty}\frac{h_{\V{\alpha}}\left(\RM{C}_1+\RM{Z}_\zz{c1}\right)}{I_{\V{\alpha}}(\RM{W};\RM{C}+\RM{Z}_\zz{c})}=1.
    \end{equation}
\end{proposition}
\begin{proof}
See Appendix~\ref{appen:prop:onehalf}.
\end{proof}

\begin{remark}\label{remark:onehalf}
    Proposition \ref{prop:onehalf} shows that the asymptotic mutual information is determined solely by the singular-value exponents $\V{\alpha}_{1:m}$, corresponding to the first $m$ rows of $\RM{C}$ that expand at a positive rate according to \eqref{eq:CW}.
    As $\snrc\to\infty$, $S_{\M{\Xi}_{\snrc,\V{\alpha}}^2}^{(m,T)}$ expands at a positive polynomial speed on all its axes. Such an asymptotic equivalence enables high-\ac{snr} entropy analysis on $S_{\M{\Xi}_{\snrc,\V{\alpha}}^2}^{(m,T)}$, which is difficult on the original manifold $S_{\frac{\snrc T}{M}{\M{\Sigma}_{\zz{0}}}{\M{\Sigma}_{\zz{0}}}\ermtrans}^{(\nc,T)}=S^{(\nc,T)}_{{\frac{T}{M}}{\operatorname{diag}(\snrc^{1-2\V{\alpha}_{1:q}},\V{0})}}$ with axes of nonpositive inflating speed.
\end{remark}

By Proposition \ref{prop:onehalf}, we may focus on fixed $\V{\alpha}_{1:m}$ and turn to calculate the following entropy with $\snrc\to\infty$:
\begin{equation}
h_{\V{\alpha}}\left(\RM{C}_1+\RM{Z}_\zz{c1}\right)=h\left(\sqrt{\frac{T}{M}} \operatorname{diag}(\snrc^{0.5-\V{\alpha}_{1:m}}) \RM{W}_1+\RM{Z}_\zz{c1}\right).
\end{equation}
Previous works \cite{XioLiuCui:J23} utilized Weyl's tube formula \cite{Wey:J39} to approximate similar but simpler entropy terms. Specifically, \cite[Thm. 1]{XioLiuCui:J23} estimated the differential entropy $h_{\hcnb}(\RM{C}_\zz{x}+\RM{Z}_\zz{c})$ for $\RM{C}_\zz{x}\sim \mathcal{P}_\zz{H}$ on $S_{\frac{\snrc T}{M}\hcnb\M{R}_0\hcnb\ermtrans}^{(\nc,T)}$
by estimating the noise distribution normal to the manifold and assuming uniformity on the surface of every $\epsilon$-tube.
However, since $S_{\M{\Xi}_{\snrc,\V{\alpha}}^2}^{(m,T)}$ exhibits row-dependent expansion rates $\snrc^{0.5-\alpha_i}$, such approximations are inadequate for our analysis.
We thus turn to the entropy estimates developed in \cite{Wei:T17} for general manifold-constrained inputs perturbed by additive white Gaussian noise.

\begin{proposition}[Asymptotic Entropy]\label{proposition:asympent}
As $\snrc\to\infty$ with $\V{\alpha}$ fixed, the differential entropy of $\RM{C}_1+\RM{Z}_\zz{c1}$ satisfies
\begin{equation}\label{eq:entropyspeed}
       \lim_{\snrc\to\infty}\left|h_{\V{\alpha}}\left(\RM{C}_1+\RM{Z}_\zz{c1}\right)-\frac{m^2}{2}\log(\pi e)-\log \operatorname{Vol}\left(S_{\M{\Xi}_{\snrc,\V{\alpha}}^2}^{(m,T)}\right)\right|=0
\end{equation}
\end{proposition}
\begin{proof}(Sketch)
Utilizing the results in \cite{Wei:T17} which directly use tubular neighborhood theory\cite{Lee:B18,Gra:B03}, we bound the difference between $h_{\V{\alpha}}(\RM{C}_1+\RM{Z}_\zz{c1})$ and $\log\operatorname{Vol}(S_{\M{\Xi}_{\snrc,\V{\alpha}}^2}^{(m,T)})+\frac{m^2}{2}\log(\pi e)$ through three key geometric quantities: the maximum normal curvature, the reciprocals of the maximal uniform tubular neighborhood radius, and the injectivity radius.
All three are shown to converge to zero with polynomial order $O(\snrc^{\alpha_m-0.5})$, yielding a vanishing error with a suitable choice of the auxiliary parameter in the bound.
For a detailed proof, please refer to Appendix~\ref{appen:proposition:asympent}.
\end{proof}

\begin{figure}[t]
    \centering
    \includegraphics[width=0.5\columnwidth]{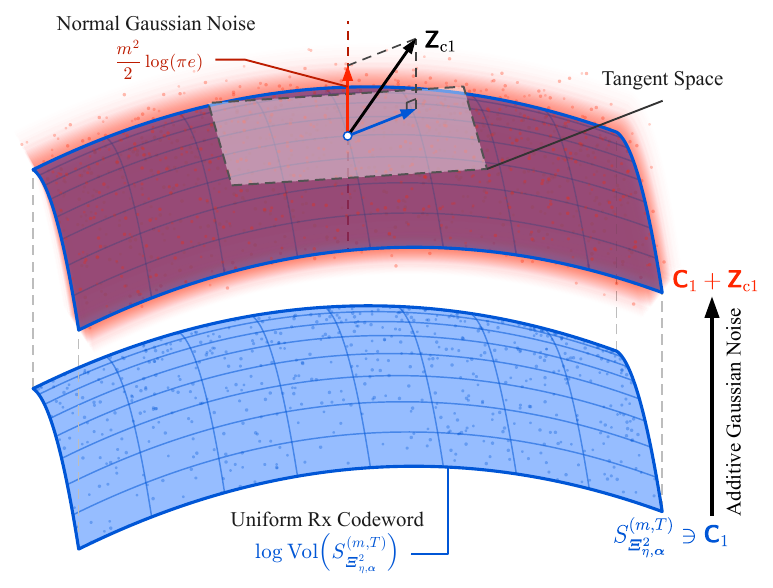}
    \caption{A geometric illustration of the entropy decomposition in Proposition~\ref{proposition:asympent}. The output entropy asymptotically comprises the randomness of the \ac{rx} codeword $\RM{C}_1$ on the manifold and that of the Gaussian noise $\RM{Z}_\zz{c1}$ in the normal directions. Since $\RM{C}_1$ is already uniform on the manifold, the tangential component of the noise induces no additional entropy in the high-\ac{snr} regime.}
    \label{fig:remark6}
\end{figure}

\begin{remark}
Proposition~\ref{proposition:asympent} decomposes the output entropy into two terms, as illustrated in Fig.~\ref{fig:remark6}.
The first term, $\log \operatorname{Vol}(S_{\M{\Xi}_{\snrc,\V{\alpha}}^2}^{(m,T)})$, captures the randomness of the \ac{rx} codeword $\RM{C}_1$ on the manifold. Since $\RM{C}_1$ is uniformly distributed on the manifold by Lemma~\ref{lem:stielfelproperty}-(a), this term is precisely its generalized entropy~\cite{Gra:B11} restricted to this manifold.
The second term, $\frac{m^2}{2}\log(\pi e)$, is the entropy contributed by the Gaussian noise $\RM{Z}_\zz{c1}$ in the manifold's $m^2$ real normal directions.
These two terms asymptotically account for the entire output entropy.
The absence of an additional tangential noise contribution reflects that an isotropic random perturbation in the tangent space to the already uniform codeword distribution contributes no additional randomness.
\end{remark}

Building on Proposition~\ref{proposition:asympent}, we evaluate the manifold volume to obtain the following high-\ac{snr} scaling characterization of mutual information.

\begin{corollary}[Capacity Pre-log]\label{corollary:capacityexpo}
Define
\begin{equation}\label{eq:galphadef}
    g(\V{\alpha})\triangleq
    \sum_{i=1}^{q}(2T+1-2i)(0.5-\alpha_i)^+.
\end{equation}
As $\snrc\to\infty$, the following point-wise mutual information scaling result holds:
\begin{align}\label{eq:asympmi}
    \lim_{\snrc\to\infty}\frac{I_{\V{\alpha}}(\RM{W};\RM{C}+\RM{Z}_\zz{c})}{\log\snrc}&=\lim_{\snrc\to\infty}\frac{h_{\V{\alpha}}\left(\RM{C}_1+\RM{Z}_\zz{c1}\right)}{\log\snrc}=\lim_{\snrc\to\infty}\frac{\log \operatorname{Vol}\left(S_{\M{\Xi}_{\snrc,\V{\alpha}}^2}^{(m,T)}\right)}{\log\snrc}=
    {g(\V{\alpha})},
\end{align}
thus we also refer to $g(\V{\alpha})$ as the capacity pre-log\footnote{The mutual-information scaling result also holds for $m=0$, since the mutual information remains bounded and $g(\V{\alpha})=0$.}.
\end{corollary}
\begin{proof}
See Appendix~\ref{appen:corollary:capacityexpo}.
\end{proof}

For fixed singular-value exponents $\V{\alpha}$, Corollary~\ref{corollary:capacityexpo} identifies $g(\V{\alpha})$ as the pre-log in $I_{\V{\alpha}}(\RM{W};\RM{C}+\RM{Z}_\zz{c})=I_{\M{H}_\zz{c}}(\RM{X};\RM{Y}_\zz{c})$,
 governed by the volume growth of the manifold $S_{\M{\Xi}_{\snrc,\V{\alpha}}^2}^{(m,T)}$.
For target rate $R=r\log\snrc>0$, we therefore define the asymptotic outage region
\begin{equation}\label{eq:asympAo}
   \mathcal{A}^\zz{o}\triangleq\{
    \V{\alpha}\in\Real^q;
    g(\V{\alpha})<rT,\alpha_i\leq\alpha_{i+1}\}
\end{equation}
as the high-\ac{snr} counterpart of $\mathcal{A}_{\snrc}^\zz{o}$ in \eqref{eq:Aosnr}.
For every fixed $\V{\alpha}\in\mathcal{A}^\zz{o}$, we have $\V{\alpha}\in\mathcal{A}_{\snrc}^\zz{o}$ for all sufficiently large $\snrc$, i.e. $\mathbf{1}_{\mathcal{A}_{\snrc}^\zz{o}}(\V{\alpha})\to\mathbf{1}_{\mathcal{A}^\zz{o}}(\V{\alpha})$ for $g(\V{\alpha})\neq rT$.
In the following section, we analyze the distribution of $\RV{\alpha}$ to evaluate the asymptotic outage probability exponent and derive a converse bound on the sensing-constrained \ac{dmt}.

\subsection{Outage Probability Exponent and Converse Bound of Sensing-Constrained \ac{dmt}}\label{sec:converse:converse}
The preceding subsections consider a fixed channel realization and identify that the mutual information depends on $\hcnb$ and $\M{R}_0$ only through the singular-value exponents $\V{\alpha}$.
With outage regions identified in the $\V{\alpha}$-space, we now turn to characterize the distribution of $\RV{\alpha}$ to characterize the outage probability and provide a converse bound of $d_{\M{R}_0}^*(r)$.

We start with the following lemma on $p_{\RV{\alpha}}(\V{\alpha})$.

\begin{lemma}[Distribution of $\RV{\alpha}$]\label{lemma:singularvalue}
    Define
    \begin{equation}
        \mathcal I(\V{\alpha})\triangleq
        2\sum_{i=1}^q(\nc+\kappa_0+1-2i)\alpha_i.
        \label{eq:haardensitycost}
    \end{equation}
    The joint density of $\RV{\alpha}=(\rv{\alpha}_1,\cdots,\rv{\alpha}_{q})$ satisfies
    \begin{equation}\label{eq:boundedpalpha}
        p_{\RV{\alpha}}(\V{\alpha})
        \leq
        C_{\M{\Lambda},\nc,\kappa_0}(2\log\snrc)^{q}e^{-\frac{\sum_{i=1}^{q}\snrc^{-2\alpha_i}}{\lambda_1}}\snrc^{-\mathcal{I}(\V{\alpha})}
    \end{equation}
    with constant $C_{\M{\Lambda},\nc,\kappa_0}$ defined in \eqref{eq:appen:unitaryaverage}. As $\snrc\to\infty$, we further have
    \begin{align}
        \lim_{\snrc\to\infty}
        \frac{\log p_{\RV{\alpha}}(\V{\alpha})}{\log\snrc}
        =
        \begin{cases}
            -\mathcal{I}(\V{\alpha}),
            &\alpha_1>0,\\
            -\infty,&\alpha_1<0.
        \end{cases}
        \label{eq:alphadistributionasymp}
    \end{align}
    with $\alpha_1<\cdots<\alpha_q$, and we also refer to $\mathcal I(\V{\alpha})$ as the fading density exponent.
\end{lemma}
\begin{proof}(Sketch)
    We use a change-of-measure approach\cite{DieWar:J09}, choosing the $\kappa_0$-dimensional white Wishart distribution with $\nc$ degrees of freedom, $\mathcal W_{\kappa_0}(\nc,\M{I}_{\kappa_0})$,  as the reference distribution.
    For a detailed proof, please refer to Appendix~\ref{appen:lemma:singularvalue}.
\end{proof}

Lemma~\ref{lemma:singularvalue} identifies two decay regimes for $p_{\RV{\alpha}}(\V{\alpha})$ as $\snrc\to\infty$: super-polynomial decay for $\alpha_1<0$ and polynomial decay with exponent $\mathcal I(\V{\alpha})$ for $\alpha_1>0$. The fading density exponent $\mathcal I(\V{\alpha})$ depends on $\M{R}_0$ only through its rank $\kappa_0$, with $q=\min(\kappa_0,\nc)$.
For the case $\kappa_0=M$, we further find that \eqref{eq:alphadistributionasymp} recovers the classical Rayleigh density exponent derived in \cite{ZheTse:J03} for $\hc\hc\ermtrans$ after the corresponding change of variables\footnote{\cite{ZheTse:J03} used a different convention for $\alpha_i$ with different ordering $\alpha_i\geq\alpha_{i+1}$. To match the convention in \cite{ZheTse:J03}, set $\tilde{\alpha}_i=2\alpha_{q+1-i}$, accounting for the reversed ordering and the use of squared singular values.}.
This agreement follows from \eqref{eq:appen:wishartrepresentation}: the unequal transmit powers induced by $\M{R}_0$ introduce only constant rescalings of the channel columns, and therefore do not affect the \ac{snr} exponent. This is made explicit in our change-of-measure analysis in Appendix~\ref{appen:lemma:singularvalue} through $F(\cdot)$ defined in \eqref{eq:appen:Qdef}, which converges to $1$ with $\alpha_1>0$.

Finally, we combine the pointwise results for fixed $\V{\alpha}$ in Sections~\ref{sec:converse:outagech} and \ref{sec:converse:asymptoticmi} with $p_{\RV{\alpha}}(\V{\alpha})$ estimates in Lemma~\ref{lemma:singularvalue} to characterize the asymptotic outage probability $P_\zz{out}(r\log\snrc)$.
Recall that $\mathcal{A}_{\snrc}^\zz{o}$ in \eqref{eq:Aosnr} is the exact outage region at finite \ac{snr}, with $P_\zz{out}(r\log\snrc)=\int \mathbf{1}_{\mathcal{A}_{\snrc}^\zz{o}}(\V{\alpha})p_{\RV{\alpha}}(\V{\alpha})\zz{d}\V{\alpha}$ by \eqref{eq:outagereformulation}.
As $\snrc\to\infty$, the pointwise mutual-information limit identifies the asymptotic outage region $\mathcal{A}^\zz{o}$ in \eqref{eq:asympAo}, and yields $\mathbf{1}_{\mathcal{A}_{\snrc}^\zz{o}}(\V{\alpha})\to\mathbf{1}_{\mathcal{A}^\zz{o}}(\V{\alpha})$ for $g(\V{\alpha})\neq rT$. We further define
\begin{align}\label{eq:Aplus}
    \mathcal A^+&\triangleq
    \{\V{\alpha}:0<\alpha_1<\cdots<\alpha_q\},
\end{align}
on which $p_{\RV{\alpha}}(\V{\alpha})\overset{.}{=}\snrc^{-\mathcal{I}(\V{\alpha})}$ by Lemma~\ref{lemma:singularvalue}.
As the \ac{snr}-dependent exact outage region $\mathcal{A}_{\snrc}^\zz{o}$ is difficult to characterize, the following theorem shows that it can be replaced by the static $\mathcal{A}^\zz{o}\cap\mathcal{A}^+$ without changing the outage probability exponent, i.e.
\begin{align}
    \int \mathbf 1_{{{\mathcal{A}_{\snrc}^\zz{o}}}}(\V{\alpha}) p_{\RV{\alpha}}(\V{\alpha})\zz{d}\V{\alpha}
    \overset{.}{=}\int \mathbf 1_{{{\mathcal{A}^\zz{o}}}\cap \mathcal{A}^+}(\V{\alpha}) p_{\RV{\alpha}}(\V{\alpha})\zz{d}\V{\alpha},\label{eq:pouteqeq}
\end{align}
and the exact outage probability exponent is obtained via Laplace's principle\cite{Dem:B09} and, in turn, a converse bound on the sensing-constrained \ac{dmt}.

\begin{theorem}[Outage Converse Bound $d^\zz{out}_{\kappa_0}(r)$]\label{theo:converse}
    For $r>0$, the outage probability $P_\zz{out}(r\log\snrc)$ satisfies
    \begin{equation}\label{eq:outageanddout}
            P_\zz{out}(r\log \snrc)
            \doteq
            \snrc^{-d^\zz{out}_{\kappa_0}(r)},
    \end{equation}
    with
    \begin{equation}\label{eq:dooptim}
        d^\zz{out}_{\kappa_0}(r)\triangleq \underset{\V{\alpha}\in\mathcal{A}^{\zz{o}}\cap \mathcal{A}^+}{\inf}\mathcal I(\V{\alpha}),
    \end{equation}
    which is zero for $r\geq q(1-q/2T)$ and otherwise given by the lower convex envelope of
    $\{(r_{\kappa_0,k}^{\zz{out}},d_{\kappa_0,k}^{\zz{out}})\}_{k=0}^q$ with
    \begin{equation}\label{eq:newdmt}
        (r_{\kappa_0,k}^{\zz{out}},d_{\kappa_0,k}^{\zz{out}})
        =\left(k\left(1-\frac{k}{2T}\right),(\nc-k)(\kappa_0-k)\right),\quad k=0,\cdots,q,
    \end{equation}
    for $0<r< q(1-q/2T)$. If $2T>\nc+\kappa_0$, this envelope is the piecewise-linear function joining every consecutive pair of points in \eqref{eq:newdmt}. If $2T\leq\nc+\kappa_0$, it is the line segment joining the two endpoints, namely,
    \begin{equation}\label{eq:newdmtchord}
        d^{\zz{out}}_{\kappa_0}(r)
        =\nc\kappa_0\left(1-\frac{r}{q\left(1-{q}/{2T}\right)}\right).
    \end{equation}
    Let $d^{\zz{out}}_{\kappa_0}(0)\triangleq\nc\kappa_0=\lim_{r\downarrow0}d^\zz{out}_{\kappa_0}(r)$,
    the function $d^{\zz{out}}_{\kappa_0}(r)$ serves as the converse bound for the sensing-constrained \ac{dmt} $d^*_{\M{R}_0}(r)$:
    \begin{equation}\label{eq:newdmtupbound}
        d^*_{\M{R}_0}(r) \leq d^{\zz{out}}_{\kappa_0}(r),
    \end{equation}
    since $P_\zz{e}(\snrc)\overset{.}{\geq}\snrc^{-d^{\zz{out}}_{\kappa_0}(r)}$ for any sensing-constrained communication scheme.
\end{theorem}
\begin{proof}
    See Appendix~\ref{appen:theo:converse}.
\end{proof}

\begin{remark}\label{lab:theo1}
    In the classical setting without sensing constraints\cite{ZheTse:J03}, the \ac{dmt} outage bound $d^{\zz{out}}(r)$ is the lower convex envelope of $\{\left(k,(\nc-k)(M-k)\right)\}_{k=0}^{\min(M,\nc)}$. Its sensing-constrained counterpart, $d^{\zz{out}}_{\kappa_0}(r)$ in Theorem~\ref{theo:converse}, differs in three main respects.
    First, the sensing constraint limits the effective number of \ac{tx} antennas to $\kappa_0=\operatorname{rank}(\M{R}_0)\leq M$. When $\kappa_0<M$, the outage bound exhibits a loss in diversity.
    Second, even when $\kappa_0=M$, each point defining the envelope still incurs a multiplexing penalty of $k^2/2T$ compared with the classical case.
    Third, unlike the classical bound, the sensing-constrained bound depends on the blocklength $T$, with the multiplexing penalty $k^2/2T$ decreasing as $T$ increases. For short blocklengths $T<(\nc+\kappa_0)/2$, the bound reduces to the line segment joining its two extreme points.
    These differences reflect the combined effects of subspace and manifold constraints on the transmitted codewords. We will further interpret their implications through \ac{drt} and \ac{st} in Section~\ref{sec:casestudy}.
\end{remark}

\section{Haar Achievability Bounds of sensing-constrained \ac{dmt}}\label{sec:haarach}
In this section, we establish achievability bounds for the sensing-constrained \ac{dmt} $d_{\M{R}_0}^*(r)$ through error probability analysis of Haar random coding on the generalized Stiefel manifold $S_{T\M{R}_0}^{(M,T)}$ and \ac{ml} decoding.

For arbitrary codeword realizations $\M{X}$ and $\M{X}'$ and a channel realization $\hcnb$, a pairwise error occurs when the \ac{ml} decoder favors $\M{X}'$ over the transmitted $\M{X}$. We define the corresponding \ac{pep} as
\begin{align}\label{eq:pepdef}
    P(\M{X}\to&\M{X}'\mid\hcnb)\triangleq P(\text{pairwise error}\mid\RM{X}=\M{X},\RM{X}'=\M{X}',\hc=\hcnb).
\end{align}
Under the adopted Gaussian noise model, we have the following classical \ac{pep} upper bound
\begin{align}\label{eq:haarpairwise}
    P(\M{X}\to\M{X}'\mid\hcnb)
    &=Q\left(\sqrt{\frac{\snrc}{2M}}\|\hcnb(\M{X}-\M{X}')\|_\zz{F}\right)\leq e^{-\frac{\snrc}{4M}
    \|\hcnb(\M{X}-\M{X}')\|_\zz{F}^2},
\end{align}
where $Q(\cdot)$ is the standard Gaussian tail function and the last inequality follows from the Chernoff bound\cite{CovTho:B91,Gal:B68}.
We interpret the \ac{pep} in \eqref{eq:pepdef} as a function of the codewords and channel realization. Evaluating this function at random arguments yields a random variable.
For example, $P(\RM{X}\to\RM{X}'\mid\hcnb)$ denotes the conditional probability $P(\text{pairwise error}\mid\RM{X},\RM{X}',\hc=\hcnb)$ and is a random variable for each fixed $\hcnb$.
Throughout this section, we assume \ac{ml} decoding and apply \eqref{eq:haarpairwise} to Haar random codewords to derive our achievability bounds.

\subsection{Haar Coding Bound of Sensing-Constrained \ac{dmt}}\label{sec:haarach:codingbound}
We first consider the sensing-constrained communication scheme $\{\mathcal{C}_{\M{R}_0}^{\zz{H}}(\snrc)\}$ with multiplexing gain $r$, which consists of Haar random codebooks of size $\lceil\max\{3,\snrc^{rT}\}\rceil$ whose codewords are independently drawn from $\mathcal{P}_\zz{H}$ on $S_{T\M{R}_0}^{(M,T)}$\footnote{By Lemma~\ref{lem:stielfelproperty}-(b), Haar codewords can be generated by sampling uniformly from $S_{\M{I}_M}^{(M,T)}$\cite{Chi:B03} and left-multiplying by $\M{L}$ satisfying $\M{L}\M{L}\ermtrans=T\M{R}_0$.}.
To bound its ensemble-average error probability, we first analyze the Haar-averaged \ac{pep} between two independent Haar-distributed codewords $\RM{X}$ and $\RM{X}'$ conditioned on channel realization $\hcnb$, i.e. $\Expect_{\RM{X},\RM{X}'}\left[
    P(\RM{X}\to\RM{X}'\mid\hcnb)\right]$.
The following inequalities hold
\begin{align}
    \Expect_{\RM{X},\RM{X}'}\left[
    P(\RM{X}\to\RM{X}'\mid\hcnb)\right]\leq \Expect_{\RM{X},\RM{X}'}\left[e^{-\frac{\snrc}{4M}
    \|\hcnb(\RM{X}-\RM{X}')\|_\zz{F}^2}\right]&\overset{(a)}{=}\Expect_{\RM{W}}\left[e^{-\frac{\snrc T}{4M}
    \|\M{\Sigma}(\RM{W}-\M{E}_q)\|_\zz{F}^2}\right]\label{eq:haarpepaverage}\\
    &=\Expect_{\RM{W}}\left[e^{-\frac{T}{4M}\sum_{i=1}^q\snrc^{1-2\alpha_i}
    \|\RV{w}_i-\V{e}_i\|_2^2}\right]\triangleq K_{\snrc}(\V{\alpha})
    \nonumber\\
    &\doteq\Expect_{\RM{W}_1}\left[e^{-\frac14\|\M{\Xi}_{\snrc,\V{\alpha}}(\RM{W}_1-\M{E}_m)\|_\zz{F}^2}\right]
      \nonumber
\end{align}
where the first inequality follows from \eqref{eq:haarpairwise}, and $(a)$ follows from the \ac{svd} in \eqref{eq:svd} and the right-unitary invariance of the Haar distribution, with $\M{E}_q\triangleq[\M{I}_q\ \M{0}]$.
Here, $\RV{w}_i$ and $\V{e}_i$ denote the $i$th rows of $\RM{W}$ and $\M{E}_q$, respectively.
The final relation uses the notation of Proposition~\ref{prop:onehalf} with $\RM{W}_1\sim\mathcal{P}_\zz{H}$ on $S_{\M{I}_m}^{(m,T)}$, and holds because the omitted rows contribute only a bounded term to the exponent, since $1-2\alpha_i\leq0$ for $i>m$.

Equation~\eqref{eq:haarpepaverage} shows that the Haar-averaged \ac{pep} depends on $\hcnb$ and $\M{R}_0$ predominantly through the singular-value exponents $\alpha_i$ that are below $0.5$, i.e. $\V{\alpha}_{1:m}$.
This is the coding counterpart of the mutual-information result in Proposition~\ref{prop:onehalf}, reflecting the same geometric intuition described in Remark~\ref{remark:onehalf}.
Since $-\|\M{\Xi}_{\snrc,\V{\alpha}}(\M{W}_1-\M{E}_m)\|_\zz{F}^2$ has a unique maximum at $\M{E}_m$, we may apply Laplace's method\cite{Won:B01} using a local parameterization of $S_{\M{I}_m}^{(m,T)}$ around $\M{E}_m$ to determine the \ac{snr} exponent of the bound as $\snrc\to\infty$.
This yields the following lemma.

\begin{lemma}\label{lemma:pep}
As $\snrc\to\infty$, the following upper bound on the Haar-averaged \ac{pep} holds\footnote{The exponent characterization result also holds for $m=0$, as error probability is in constant order and $g(\V{\alpha})=0$.}:
\begin{align}\label{eq:asympaverpep}
    \Expect_{\RM{X},\RM{X}'}P(\RM{X}\to\RM{X}'\mid\hcnb)\leq K_{\snrc}(\V{\alpha})\doteq\snrc^{-g(\V{\alpha})}.
\end{align}
\end{lemma}
\begin{proof}
See Appendix~\ref{appen:haarlaplace}.
\end{proof}

\begin{remark}\label{remark:geometricorigin}
    The capacity pre-log $g(\V{\alpha})$ in Corollary~\ref{corollary:capacityexpo}  is also the decay exponent of the Haar-averaged \ac{pep} upper bound $K_{\snrc}(\V{\alpha})$ here.
    Both roles of $g(\V{\alpha})$ stem from the manifold volume scaling $\operatorname{Vol}(S_{\M{\Xi}_{\snrc,\V{\alpha}}^2}^{(m,T)})\doteq\snrc^{g(\V{\alpha})}$, which determines the mutual information scaling via \eqref{eq:asympmi}.
    Here, $K_{\snrc}(\V{\alpha})$ is governed by the event that $\M{\Xi}_{\snrc,\V{\alpha}}\RM{W}_1$ lies within a noise-scale neighborhood of $\M{\Xi}_{\snrc,\V{\alpha}}\M{E}_m$ possessing a non-scaling constant volume.
    Since $\M{\Xi}_{\snrc,\V{\alpha}}\RM{W}_1$ is Haar-distributed on $S_{\M{\Xi}_{\snrc,\V{\alpha}}^2}^{(m,T)}$, Lemma~\ref{lem:stielfelproperty}-(a) implies that it is also uniform w.r.t. the Euclidean volume $\operatorname{Vol}(\cdot)$.
    The probability of this random matrix falling inside the constant-volume neighborhood scales inversely with the manifold volume $\operatorname{Vol}(S_{\M{\Xi}_{\snrc,\V{\alpha}}^2}^{(m,T)})$.
\end{remark}

Building upon the \ac{pep} results, we now turn to the decoding error event with the complete codebook $\mathcal C_{\M{R}_0}^{\zz{H}}(\snrc)$ with $\lceil\max\{3,\snrc^{rT}\}\rceil$ codewords. Utilizing the capped union bound, the error probability of the \ac{ml} decoder is bounded as
\begin{align}
        P(\zz{error}|\hcnb)
        \leq B_{\snrc}(\V{\alpha})&\triangleq{\min\left\{1,\max\{3,\snrc^{rT}\}K_{\snrc}(\V{\alpha})\right\}}\doteq \snrc^{-[g(\V{\alpha})-Tr]^+}.
        \label{eq:haarcapped}
\end{align}
The pointwise asymptotic relation in \eqref{eq:haarcapped} distinguishes two regions in the $\V{\alpha}$-space.
In the channel outage region $\mathcal A^\zz{o}$, $B_{\snrc}(\V{\alpha})\doteq1$\footnote{The common threshold $g(\V{\alpha})=Tr$ reflects the role of $g(\V{\alpha})$ as both the capacity pre-log and the decay exponent of the Haar-averaged \ac{pep} upper bound $K_{\snrc}(\V{\alpha})$; see Remark~\ref{remark:geometricorigin}.}.
In the non-outage region $\{\V{\alpha}:\alpha_i\leq\alpha_{i+1}\}\setminus\mathcal A^\zz{o}$, the bound decays in a polynomial order  $B_{\snrc}(\V{\alpha})\doteq\snrc^{-(g(\V{\alpha})-Tr)}$.

Following the same philosophy of Section~\ref{sec:converse:converse}, we next combine the pointwise error probability results in \eqref{eq:haarcapped} for fixed $\V{\alpha}$  with $p_{\RV{\alpha}}(\V{\alpha})$ estimates in Lemma~\ref{lemma:singularvalue} to characterize the decoding error probability of Haar random codebooks, i.e. $P_\zz{e}^{\zz{H}}(\snrc)$. Note that
\begin{equation}
    P_\zz{e}^{\zz{H}}(\snrc)=\Expect_{\hc}\left\{P(\zz{error}|\hc)\right\}\leq \Expect_{\RV{\alpha}}\left[B_{\snrc}(\RV{\alpha})\right],
\end{equation}
as $\snrc\to\infty$, in the next theorem, we show that
\begin{align}
    \int
    B_{\snrc}(\V{\alpha})p_{\RV{\alpha}}(\V{\alpha})
    \zz{d}\V{\alpha}
    \doteq\int \mathbf 1_{\mathcal{A}^+}(\V{\alpha}) B_{\snrc}(\V{\alpha})p_{\RV{\alpha}}(\V{\alpha})\zz{d}\V{\alpha}
\end{align}
and use Laplace's principle\cite{Dem:B09} to construct an achievability bound of sensing-constrained \ac{dmt} $d^*_{\M{R}_0}(r)$.
\begin{theorem}[Haar Coding Bound $d_{\kappa_0}^\zz{H}(r)$]\label{theo:haarach}
For Haar random codebooks $\mathcal C_{\M{R}_0}^{\zz{H}}(\snrc)$, the decoding error probability satisfies
\begin{equation}\label{eq:fffffff}
    P_\zz{e}^{\zz{H}}(\snrc)\overset{.}{\leq}\snrc^{-d_{\kappa_0}^\zz{H}(r)}
\end{equation}
for $r\geq 0$, where
\begin{equation}\label{eq:dhoptim}
    d_{\kappa_0}^\zz{H}(r)\triangleq
    \inf_{\V{\alpha}\in\mathcal A^+}
    \{\mathcal I(\V{\alpha})+[g(\V{\alpha})-Tr]^+\}
\end{equation}
is  positive for $ r<q(1-q/2T)$  and zero otherwise.
Consequently, $d_{\kappa_0}^\zz{H}(r)\leq d^*_{\M{R}_0}(r)$.
To characterize this bound explicitly, define
\begin{equation}
    k_{\kappa_0,T}\triangleq\min\{(\nc+\kappa_0-T)^+,q\}.
\end{equation}
The bound $d_{\kappa_0}^\zz{H}(r)$ is the piecewise-linear function joining the points
$\{(r_{\kappa_0,0}^{\zz H},d_{\kappa_0,0}^{\zz H})\}\cup
\{(r_{\kappa_0,k}^{\zz H},d_{\kappa_0,k}^{\zz H})\}_{k=k_{\kappa_0,T}}^q$
in increasing order of multiplexing gain, where
\begin{equation}\label{eq:zeromultiplexing}
    \left(r_{\kappa_0,0}^{\zz H},d_{\kappa_0,0}^{\zz H}\right)
    =\left(0,\nc\kappa_0-k_{\kappa_0,T}
    \left(\nc+\kappa_0-T-\frac{1}{2}k_{\kappa_0,T}\right)\right).
\end{equation}
For $k_{\kappa_0,T}\leq k\leq q$, the points coincide with the outage-converse points in \eqref{eq:newdmt}:
\begin{equation}
    \left(r_{\kappa_0,k}^{\zz H},d_{\kappa_0,k}^{\zz H}\right)
    =\left(r_{\kappa_0,k}^{\zz{out}},d_{\kappa_0,k}^{\zz{out}}\right).
\end{equation}
If $T\geq\nc+\kappa_0$, then $k_{\kappa_0,T}=0$ and the bound is exact:
\begin{equation}
    d_{\kappa_0}^\zz{H}(r)
    =d_{\kappa_0}^{\zz{out}}(r)
    =d^*_{\M{R}_0}(r).
\end{equation}
If $T\leq\max\{\nc,\kappa_0\}$, then $k_{\kappa_0,T}=q$ and the bound reduces to the single line segment
\begin{equation}\label{eq:haarshortblockline}
    d_{\kappa_0}^{\zz H}(r)
    =T\left[q\left(1-\frac{q}{2T}\right)-r\right]^+.
\end{equation}
\end{theorem}
\begin{proof}
    See Appendix~\ref{appen:haarach}.
\end{proof}

\begin{remark}\label{remark:theo2}
    When $T\geq\nc+\kappa_0$, which is typical in \ac{mimo} \ac{isac} systems\cite{LuLiuDon:J24,XieLiuLuo:J25}, the Haar coding bound matches the outage converse, yielding the exact sensing-constrained \ac{dmt}: $d^*_{\M{R}_0}(r)=d_{\kappa_0}^{\zz H}(r)=d_{\kappa_0}^{\zz{out}}(r)$. The observations in Remark~\ref{lab:theo1} therefore apply to the exact tradeoff.
    For $T<\nc+\kappa_0$, however, the Haar bound falls strictly below the outage converse for $0\leq r<k_{\kappa_0,T}(1-\frac{k_{\kappa_0,T}}{2T})$.
    The maximum gap occurs at $r=0$ and follows directly from \eqref{eq:zeromultiplexing}.
    For shorter blocks, the smaller $g(\V{\alpha})$ leads to slower decay of the Haar-averaged \ac{pep} bound in \eqref{eq:asympaverpep}. At low rates, the non-outage contribution then dominates the ensemble-average error bound over the outage probability, reflecting the influence of unusually close received codeword pairs\cite{ZheTse:J03,ZhaMoMa:J07}. This behavior is also evident from the solution to \eqref{eq:dhoptim} in Appendix~\ref{appen:haarach}, where the minimizing $\V{\alpha}$ lies outside the outage region $\mathcal{A}^{\zz{o}}$ in such cases.
\end{remark}

\subsection{Haar Expurgated Bound of Sensing-Constrained \ac{dmt}}\label{sec:achie:exp}
As  Haar coding bound $d_{\kappa_0}^\zz{H}(r)$ falls strictly below the outage converse at low multiplexing gains for short blocklengths,
in this subsection, we apply codebook expurgation\cite{Gal:B68,ScaPenMer:J14} to the original Haar random codebooks $\mathcal C_{\M{R}_0}^{\zz{H}}(\snrc)$ to obtain expurgated Haar codebooks $\mathcal C_{\M{R}_0}^{\zz{E}}(\snrc)$, thereby improving the achievable sensing-constrained diversity in this regime.

We start with bounding the channel-averaged \ac{pep} under given codeword pairs $\M{X}$ and $\M{X}'$ and \ac{ml} decoding, denoted as $\Prob(\M{X}\to\M{X}')\triangleq \Expect_{\hc}\left[
    P(\M{X}\to\M{X}'\mid\hc)\right]$. Averaging \eqref{eq:haarpairwise} over $\hc$ yields
\begin{align}
    \Prob(\M{X}\to\M{X}')\leq\Expect_{\hc} \left[e^{-\frac{\snrc}{4M}
    \|\hc(\M{X}-\M{X}')\|_\zz{F}^2}\right]&=\left(\Expect_{\RV{h}} \left[e^{
        -\frac{\snrc}{4M}
        \RV{h}\ermtrans(\M{X}-\M{X}')(\M{X}-\M{X}')\ermtrans\RV{h}
    }\right]\right)^{\nc}\label{eq:pepExpH}\\
    &=\det\left(\M{I}_M+\frac{\snrc}{4M}(\M{X}-\M{X}')(\M{X}-\M{X}')\ermtrans\right)^{-\nc}\nonumber
\end{align}
where $\RV{h}\sim \mathcal{CN}(\V{0},\M{I}_M)$, and the last equality follows from the identity
$\Expect[e^{-\RV{h}\ermtrans\M{A}\RV{h}}]
=\det(\M{I}_M+\M{A})^{-1}$ for $\M{A}\succeq0$.

\begin{remark}
In Section~\ref{sec:haarach:codingbound}, our Haar coding analysis  fixes the channel and averages over codeword pairs, yielding a Haar-averaged \ac{pep} bound \eqref{eq:haarpepaverage} characterized by $\V{\alpha}$, and gives the Haar coding bound using $p_{\RV{\alpha}}(\V{\alpha})$ similar to the outage converse in Section~\ref{sec:converse}.
Here, fixing the codeword pair and averaging over the channel gives the channel-averaged \ac{pep} bound \eqref{eq:pepExpH} which preserves the codeword dependence needed for codebook expurgation.
This channel-averaging formulation allows us to identify and remove codewords with large error contributions, improving the achievable diversity at short blocklengths and low rates\cite{ScaPenMer:J14}.
\end{remark}

Next, we expurgate the original Haar random codebooks $\mathcal{C}_{\M{R}_0}^{\zz{H}}(\snrc)$ according to \cite[Thm. 1]{ScaPenMer:J14}, which follows Gallager's original technique\cite[(5.7.2)]{Gal:B68}.
The following lemma establishes the existence of Haar expurgated codebooks $\mathcal{C}_{\M{R}_0}^{\zz{E}}(\snrc)$ and bounds their decoding error probabilities in terms of the channel-averaged \ac{pep}.

\begin{lemma}[Gallager-type Haar Expurgated Codebook]\label{lemma:Gallager}
    For any $\rho\geq1$, \ac{snr} $\snrc\geq 1$, and target multiplexing gain $r\geq0$, there exists a codebook $\mathcal{C}_{\M{R}_0}^\zz{E}(\snrc)$ of size $|\mathcal{C}_{\M{R}_0}^\zz{E}(\snrc)|=\max\{2,\lceil{\snrc^{rT}}/{2}\rceil\}$ whose decoding error probability $P_\zz{e}^{\zz{E}}(\snrc)$ satisfies
    \begin{equation}\label{eq:expurgatedepbound}
        P_\zz{e}^{\zz{E}}(\snrc)\leq \left(4\snrc^{rT}\Expect_{\RM{X},\RM{X}'}\left[P\left(\RM{X}\to\RM{X}'\right)^{\frac{1}{\rho}}\right]\right)^\rho
    \end{equation}
    where independent random codewords $\RM{X},\RM{X}'\sim \mathcal{P}_\zz{H}$ on $S_{T\M{R}_0}^{(M,T)}$.
\end{lemma}
\begin{proof}
    The existence of $\mathcal C_{\M{R}_0}^{\zz{E}}(\snrc)$ and \eqref{eq:expurgatedepbound} follow directly by adapting \cite[Thm. 1]{ScaPenMer:J14} to Haar random codebooks $\mathcal{C}_{\M{R}_0}^{\zz{H}}(\snrc)$. The size condition $|\mathcal C_{\M{R}_0}^{\zz{H}}(\snrc)|\geq2|\mathcal C_{\M{R}_0}^{\zz{E}}(\snrc)|-1$ permits the choice $|\mathcal{C}_{\M{R}_0}^\zz{E}(\snrc)|=\max\{2,\lceil{\snrc^{rT}}/{2}\rceil\}$, while $4(|\mathcal C_{\M{R}_0}^{\zz{E}}(\snrc)|-1)\leq4\snrc^{rT}$ yields the stated error bound \eqref{eq:expurgatedepbound}.
\end{proof}

Performing codebook expurgation to $\mathcal{C}_{\M{R}_0}^{\zz{H}}(\snrc)$ at every \ac{snr} $\snrc$, Lemma~\ref{lemma:Gallager} gives a sensing-constrained communication scheme $\{\mathcal C_{\M{R}_0}^{\zz{E}}(\snrc)\}$ of multiplexing gain $r$.
It also bounds the decoding error probability $P_\zz{e}^{\zz{E}}(\snrc)$ of the corresponding codebooks with parameter $\rho\geq1$.
By analyzing these bounds using the channel-averaged \ac{pep} upper bound in \eqref{eq:pepExpH} and optimizing over $\rho$ as $\snrc\to\infty$, we obtain a Haar expurgated bound $d_{\kappa_0}^{\zz{E}}(r)$ that complements the Haar coding bound $d_{\kappa_0}^{\zz{H}}(r)$, as stated in the following theorem.

\begin{theorem}[Haar Expurgated Bound $d_{\kappa_0}^\zz{E}(r)$]\label{theorem:haarexpurgatedbound}
For Haar expurgated codebooks $\mathcal C_{\M{R}_0}^{\zz{E}}(\snrc)$, the decoding error probability satisfies
\begin{equation}
    P_\zz{e}^{\zz{E}}(\snrc)\overset{.}{\leq}\snrc^{-d_{\kappa_0}^\zz{E}(r)}
\end{equation}
for $r\geq 0$.
Consequently, $d_{\kappa_0}^\zz{E}(r)\leq d^*_{\M{R}_0}(r)$.
The bound $d_{\kappa_0}^{\zz E}(r)$ is the piecewise-linear function joining the points
\begin{equation}\label{eq:haarexpvertices}
    \left(r_{\kappa_0,k}^{\zz E},d_{\kappa_0,k}^{\zz E}\right)
    =\left(\frac{k^2}{2T},\nc(\kappa_0-k)\right),
    \quad k=0,\cdots,q,
\end{equation}
in increasing order of multiplexing gain.
If $\kappa_0>\nc=q$, the sequence also includes the endpoint
\begin{equation}\label{eq:haarexpendpoint}
    \left(r_{\kappa_0,q+1}^{\zz E},d_{\kappa_0,q+1}^{\zz E}\right)
    =\left(q\left(\frac{\kappa_0}{T}-\frac{q}{2T}\right),0\right).
\end{equation}
The bound is extended by zero beyond its last breakpoint.
\end{theorem}
\begin{proof}
    See Appendix~\ref{appen:haarexpurgatedbound}.
\end{proof}

Theorem~\ref{theorem:haarexpurgatedbound} provides an alternative achievability bound $d_{\kappa_0}^{\zz E}(r)$ for $d^*_{\M{R}_0}(r)$, attaining the maximum-diversity extreme point $(0,\nc\kappa_0)$ regardless of blocklength $T$.
Collecting the converse and achievability bounds from Theorems~\ref{theo:converse}, \ref{theo:haarach}, and~\ref{theorem:haarexpurgatedbound} yields the following comprehensive characterization of the sensing-constrained \ac{dmt}.

\begin{corollary}[Sensing-Constrained \ac{dmt} Characterization]\label{cor:sensingdmt}
The maximal sensing-constrained diversity and multiplexing gains are $d^*_{\M{R}_0,\zz{max}}=\nc\kappa_0$ and $r^*_{\M{R}_0,\zz{max}}=q(1-\frac{q}{2T})$.
For $0\leq r\leq q(1-q/(2T))$, the sensing-constrained \ac{dmt} $d^*_{\M{R}_0}(r)$ satisfies
\begin{equation}\label{eq:sensingdmtbounds}
    \max\left\{d_{\kappa_0}^{\zz H}(r),d_{\kappa_0}^{\zz E}(r)\right\}
    \leq d^*_{\M{R}_0}(r)\leq d_{\kappa_0}^{\zz{out}}(r).
\end{equation}
If $T\geq\nc+\kappa_0$, the Haar-coding and converse bounds coincide, yielding $d^*_{\M{R}_0}(r)=d_{\kappa_0}^{\zz{out}}(r)=d_{\kappa_0}^{\zz H}(r)$.
The exact sensing-constrained \ac{dmt} is therefore the piecewise-linear function joining consecutive points in $\{(r_{\kappa_0,k}^{\zz{out}},d_{\kappa_0,k}^{\zz{out}})\}_{k=0}^q$, as specified in \eqref{eq:newdmt}.
\end{corollary}

\begin{remark}\label{remark:cor2}
    The achievability bound in Corollary~\ref{cor:sensingdmt} takes the maximum of the Haar coding bound $d_{\kappa_0}^{\zz H}(r)$ and the Haar expurgated bound $d_{\kappa_0}^{\zz E}(r)$.
    For $T\geq\nc+\kappa_0$, the former coincides with the converse and hence characterizes the sensing-constrained \ac{dmt} exactly.
    In this regime, the exact sensing-constrained \ac{dmt} depends on $\M{R}_0$ only through its rank $\kappa_0$, so we write $d^*_{\kappa_0}(r)\triangleq d^*_{\M{R}_0}(r)$.
    For shorter blocks, the Haar coding and expurgated bounds offer complementary advantages at high and low multiplexing gains, respectively, as discussed further in Section~\ref{sec:casestudy}. Their maximum yields a comprehensive achievability bound that matches the converse at both diversity and multiplexing extreme points.
\end{remark}

We have now characterized the sensing-constrained \ac{dmt} for codewords sharing a fixed sensing-optimal sample covariance $\M{R}_0$.
Corollary~\ref{cor:sensingdmt} provides a partial answer to the fundamental question posed at the end of Section~\ref{sec:intro}, as it establishes the sensing-optimal endpoint of the three-way \ac{sac} tradeoff and explicitly quantifies the diversity and multiplexing gains sacrificed to achieve optimal sensing, laying the foundation for our investigation of varying sensing requirements in the next section.

\section{The Sensing-Diversity-Multiplexing Tradeoff}\label{sec:sdmt}
In this section, we extend our analysis beyond the sensing-constrained case to further investigate how varying sensing requirements affect diversity and multiplexing gains in \ac{mimo} \ac{isac}.
We allow the common sample covariance to vary with \ac{snr} and introduce the \acf{spe} as a new asymptotic sensing metric. Using this metric, we formulate the \acf{sdmt} and derive converse and achievability bounds that characterize the continuous three-way \ac{sac} tradeoff in the high-\ac{snr} regime\footnote{In this section, we relax sensing requirements but retain the common-sample-covariance constraint at each \ac{snr}. That is, for every \ac{snr}, the sample covariance $\RM{X}\RM{X}\ermtrans/T$ remains deterministic. Relaxing this constraint to accommodate more general communication schemes is left for future work.}.

\subsection{\ac{sdmt} Formulation}
Previously, we considered the sensing-constrained communication scheme $\{\mathcal C_{\M{R}_0}(\snrc)\}$, in which all codewords share the fixed sensing-optimal sample covariance $\RM{R}=\M{R}_0$.
Corollary~\ref{cor:sensingdmt} shows that both the converse and achievability bounds depend on $\M{R}_0$ only through its rank $\kappa_0$, yielding a discrete family of \ac{dmt} curves that increase as $\kappa_0$ ranges from $1$ to $M$.
This has a natural geometric interpretation: $\kappa_0$ determines the real dimension $\kappa_0(2T-\kappa_0)$ of the transmit manifold $S_{T\M{R}_0}^{(M,T)}$ and thus governs the available communication \acp{dof}.
When $\kappa_0=M$, transmitting with $\M{R}_0$ already achieves the maximal manifold dimension and the full-rank sensing-constrained \ac{dmt}\footnote{For brevity, in the remainder of this paper, full-rank results (such as the full-rank sensing-constrained \ac{dmt} and its bounds) refer to the sensing-constrained results in Sections~\ref{sec:converse} and~\ref{sec:haarach} specialized to a fixed sample covariance of rank $M$.}. Therefore, throughout this section, we focus on the rank-deficient case $\kappa_0<M$, where a nontrivial \ac{sac} tradeoff arises.

Since sensing performance depends on the transmitted signal only through its sample covariance, when transmitting without this stringent constraint,
the mismatch $\|\M{R}-\M{R}_0\|_{\zz{F}}$ between the actual sample covariance $\M{R}$ and the reference $\M{R}_0$ provides a natural metric of sensing performance.
Such a metric has been used to quantify sensing performance in prior \ac{mimo} \ac{isac} studies under non-asymptotic settings~\cite{LiuMasLi:J18,LiuHuaZhe:J25}.
However, since $\kappa_0<M$, a fixed full-rank transmit covariance $\M{R}$ can be chosen arbitrarily close to $\M{R}_0$ while yielding a superior full-rank \ac{dmt}. For example, one may choose $\M{R}$ to be $\M{R}_0+\epsilon(\M{I}_M-\M{R}_0)$ with arbitrarily small $\epsilon>0$.
Consequently, a naive covariance-mismatch metric for sensing will not yield a continuous \ac{sac} tradeoff in the high-\ac{snr} regime, since even a negligible covariance mismatch penalty produces an abrupt jump in the achievable diversity and multiplexing gains.

Motivated by this observation, we relax the static covariance constraint and consider the sensing-modulated communication scheme $\left\{\left(\M{R}(\snrc),\mathcal C_{\M{R}}(\snrc)\right)\right\}$, which includes both a family of \ac{snr}-dependent sample covariances $\M{R}(\snrc)\in\PSD^M$ and a family of \ac{snr}-dependent codebooks $\mathcal C_{\M{R}}(\snrc)$.
At each $\snrc$, all codewords share the common sample covariance $\M{R}(\snrc)$ and therefore lie on the generalized Stiefel manifold $S_{T\M{R}(\snrc)}^{(M,T)}=\{\M{X}:\M{X}\M{X}\ermtrans=T\M{R}(\snrc)\}$.
The definitions of diversity $d$ and multiplexing $r$ in \eqref{eq:defdm} readily translate to this scheme. We next introduce the \ac{spe} as their sensing counterpart and formulate the \ac{sdmt} to characterize the continuous three-way \ac{sac} tradeoff.

\begin{definition}[\ac{spe} and \ac{sdmt}]
    A sensing-modulated communication scheme $\left\{\left(\M{R}(\snrc),\mathcal C_{\M{R}}(\snrc)\right)\right\}$ is said to achieve an \ac{spe} of $s\geq0$ if
    \begin{equation}\label{eq:spedef}
        \liminf_{\snrc\to\infty}\frac{-\log \|\M{R}(\snrc)-\M{R}_0\|_{\zz{F}}}{\log\snrc}= s.
    \end{equation}
    The \ac{sdmt} $d^*_{\M{R}_0}(s,r)$ is
    \begin{equation}
        \begin{aligned}
        d^*_{\M{R}_0}(s,r)\triangleq
        &\sup\left\{d:(s,r,d)\text{ is achievable with a sensing-modulated scheme } \left\{\left(\M{R}(\snrc),\mathcal C_{\M{R}}(\snrc)\right)\right\}\right\}.
        \end{aligned}\nonumber
    \end{equation}
\end{definition}

In our asymptotic formulation, the \ac{spe} $s$ characterizes the rate at which $\M{R}(\snrc)$ converges to $\M{R}_0$.
At the worst-sensing extreme $s=0$, $\M{R}(\snrc)$ need not converge to $\M{R}_0$ at all and can be chosen as any full-rank covariance.
Conversely, a sensing-constrained scheme $\{\mathcal C_{\M{R}_0}(\snrc)\}$ in previous sections is a special case of the sensing-modulated scheme with $\M{R}(\snrc)=\M{R}_0$ and corresponds to the best-sensing extreme $s=\infty$.
For $s>0$, the covariance mismatch decays polynomially with \ac{snr}. This decay competes with the increasing signal power in \eqref{eq:channelmodel_c} on a matching scale, inducing a nontrivial three-way \ac{sac} tradeoff.

\subsection{Reference Scheme and \ac{sdmt} Characterization}

This subsection derives the converse and achievability bounds of the \ac{sdmt} through constructing a family of reference communication schemes achieving \ac{spe} $s$.
We first establish the \ac{dmt} bounds for these reference schemes, and then show that these bounds carry over to the \ac{sdmt} over all sensing-modulated schemes.

Let $\nu_0\triangleq M-\kappa_0$ denote the nullity of $\M{R}_0$, and recall the eigendecomposition $\M{R}_0=\M{U}\ermtrans\M{\Lambda}\M{U}=\M{U}_{+}\ermtrans\M{\Lambda}_+\M{U}_{+}$ in \eqref{eq:r0evd}.
To achieve an \ac{spe} target of $s\geq 0$, we consider the following \ac{snr}-dependent reference covariance:
\begin{align}
    \M{R}_{s}(\snrc)&\triangleq \M{R}_0+\epsilon_s(\snrc)(\M{I}_M-\M{R}_0)\label{eq:sdefinition}\\
    &=\M{U}\ermtrans\operatorname{diag}\left(\V{\lambda}_{+}(1-\epsilon_s )+\epsilon_s \V{1}_{1\times \kappa_0},\epsilon_s \V{1}_{1\times \nu_0}\right)\M{U},\nonumber
\end{align}
where $\epsilon_s(\snrc)\triangleq\snrc^{-s}$. In particular, the reference covariance equals $\M{I}_M$ at $s=0$.
In the sensing-constrained case, the common sample covariance $\M{R}_0$ confines the \ac{tx} subspace to $\operatorname{col}(\M{R}_0)$, leaving $\operatorname{null}(\M{R}_0)$ unused.
The reference covariance reallocates part of the total power to $\operatorname{null}(\M{R}_0)$, unlocking previously unused transmit dimensions for enhanced communication. To characterize the communication performance attainable with this covariance family, we introduce the following sensing reference schemes and reference \ac{dmt}.

\begin{definition}[Reference Scheme and \ac{dmt}]
    A reference communication scheme  $\{(\M{R}_s(\snrc),\mathcal C_{\M{R}_s}(\snrc))\}$ is a sensing-modulated communication scheme with $\M{R}(\snrc)=\M{R}_s(\snrc)$. For fixed $s$, the reference \ac{dmt} $d_{\zz{ref}}^*(s,r)$ is
    \begin{equation}
        \begin{aligned}
        d^*_{\zz{ref}}(s,r)\triangleq
        &\sup\left\{d:(r,d)\text{ is achievable with a reference scheme } \left\{\left(\M{R}_s(\snrc),\mathcal C_{\M{R}_s}(\snrc)\right)\right\}\right\}.
        \end{aligned}\nonumber
    \end{equation}
\end{definition}

As the reference schemes are special cases of sensing-modulated schemes, we have $d_{\zz{ref}}^*(s,r)\leq d^*_{\M{R}_0}(s,r)$, so any achievability bound for the reference \ac{dmt} also applies to the \ac{sdmt}.
In Theorem~\ref{theo:sdmt}, we will further show that the converse bound derived for the reference \ac{dmt} also applies to the \ac{sdmt}.

To facilitate our analysis, we introduce notations analogous to those in Sections~\ref{sec:converse} and~\ref{sec:haarach}.
Specifically, let $\RM{X}_s\sim\mathcal P_{\zz H}$ on $S_{T\M{R}_s(\snrc)}^{(M,T)}$, and set $p\triangleq\min(M,\nc)$, with $q=\min(\kappa_0,\nc)\leq p$ as before.
For channel realization $\hcnb$, let $\sigma_{s,1}\geq\cdots\geq\sigma_{s,p}>0$ denote the nonzero singular values of $\hcnb\RM{X}_s/\sqrt{T}$.
Their squares $\{\sigma_{s,i}^2\}$ are the nonzero eigenvalues of $\hcnb\M{R}_s(\snrc)\hcnb\ermtrans$, so for fixed $s$, these singular values depend only on $\hcnb$ and $\snrc$.
Following \eqref{eq:alphadef}, we define the corresponding singular-value exponents as $\alpha_{\zz{s},i}\triangleq-{\log\sigma_{s,i}}/{\log\snrc}$.
We collect these exponents in $\V{\alpha}_{\zz{s}}=(\alpha_{\zz{s},1},\cdots,\alpha_{\zz{s},p})$, with $\alpha_{\zz{s},1}\leq\cdots\leq\alpha_{\zz{s},p}$, and denote the corresponding random vector under fading by $\RV{\alpha}_{\zz{s}}$. When no confusion arises, we may drop the subscript $s$, write $\alpha_i$ for $\alpha_{\zz{s},i}$ and $\V{\alpha}$ for $\V{\alpha}_{\zz{s}}$.

Since the reference codewords at each \ac{snr} are confined to a generalized Stiefel manifold $S_{T\M{R}_s(\snrc)}^{(M,T)}$, we can derive the outage converse and Haar coding bounds for $d_{\zz{ref}}^*(s,r)$ following the same approach as in Sections~\ref{sec:converse} and~\ref{sec:haarach:codingbound}.
Recall that in those sections, both bounds are obtained by first establishing pointwise results for a fixed singular-value exponent realization $\V{\alpha}$ and then averaging over the fading distribution of $\RV{\alpha}$.
The key observation is that the mutual information in \eqref{eq:XequalsC} and the conditional Haar error bound in \eqref{eq:haarcapped} depend on the transmit covariance only through the singular-value exponents $\V{\alpha}$.
Here, for any fixed $\V{\alpha}_{\zz{s}}$, the preceding pointwise analyses carry over directly with $q$ replaced by $p$ as $\M{R}_s(\snrc)$ is full rank.
It therefore remains to characterize the joint density of $\RV{\alpha}_{\zz{s}}$,  given in the following lemma as the counterpart of Lemma~\ref{lemma:singularvalue}.

\begin{lemma}[Distribution of $\RV{\alpha}_{\zz{s}}$]\label{lemma:singularvaluesdmt}
    Define
    \begin{align}
        \mathcal I_s(\V{\alpha})
        &\triangleq 2\sum_{i=1}^{q}\left[
            (\nc+\kappa_0+1-2i)\alpha_i
            +\nu_0\left(\alpha_i-\frac{s}{2}\right)^+
        \right]+2\sum_{i=q+1}^{p}(\nc+M+1-2i)
        \left(\alpha_i-\frac{s}{2}\right)^+.
        \label{eq:isdef}
    \end{align}
    The joint density of $\RV{\alpha}_{\zz{s}}$ satisfies
    \begin{align}\label{eq:boundedpalphasdmt}
        p_{\RV{\alpha}_{\zz{s}}}(\V{\alpha})
        &\leq C_1'(2\log\snrc)^p\snrc^{-\mathcal I_s(\V{\alpha})}\exp\left[-C_2'\left(\sum_{i=1}^{q}\snrc^{-2\alpha_i}+\sum_{i=q+1}^{p}\snrc^{s-2\alpha_i}\right)\right],
    \end{align}
    where $C_1',C_2'>0$ depend only on $\M{R}_0$, $M$, and $\nc$. As $\snrc\to\infty$, we further have
    \begin{equation}\label{eq:alphadistributionasympsdmt}
        \lim_{\snrc\to\infty}\frac{\log p_{\RV{\alpha}_{\zz{s}}}(\V{\alpha})}{\log\snrc}
        =\begin{cases}
            -\mathcal I_s(\V{\alpha}),
            &\alpha_1>0,\quad\alpha_{q+1}>\frac{s}{2},\\
            -\infty,&\alpha_1<0\text{ or }\alpha_{q+1}<\frac{s}{2},
        \end{cases}
    \end{equation}
    for fixed $\alpha_1<\cdots<\alpha_p$, with the conditions on $\alpha_{q+1}$ omitted when $q=p$.
    We refer to $\mathcal I_s(\V{\alpha})$ as the sensing-modulated fading density exponent.
\end{lemma}
\begin{proof}
    See Appendix~\ref{appen:singularvaluesdmt}.
\end{proof}

\begin{figure}[t]
    \centering
    \includegraphics[width=0.5\columnwidth]{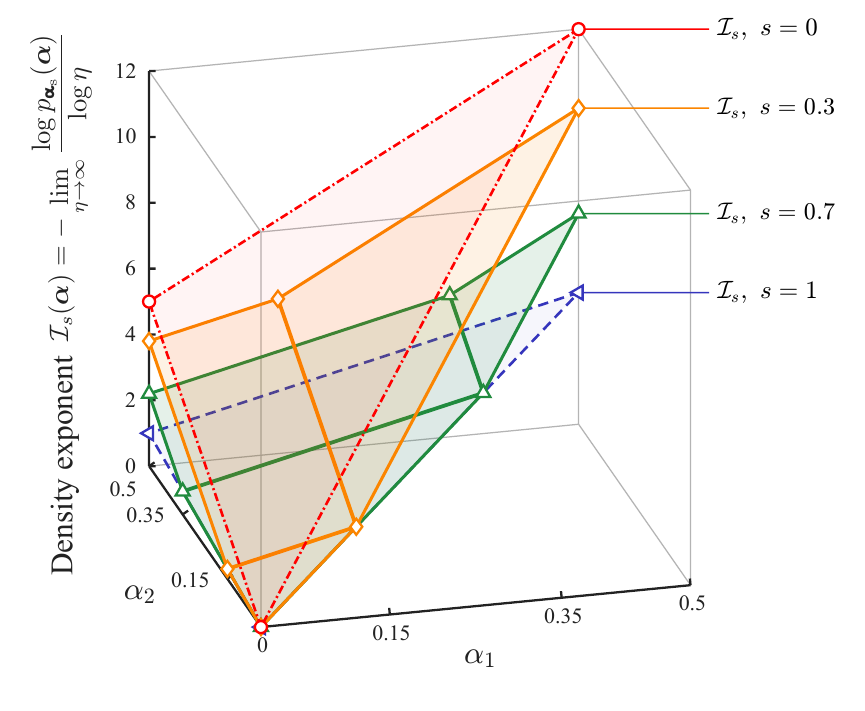}
    \caption{The sensing-modulated fading density exponent $\mathcal I_s$ for $M=6$ and $\nc=\kappa_0=2$.
    At $s=0$, $\mathcal I_s$ recovers the full-rank case ($\kappa_0=M$) of $\mathcal I$ in \eqref{eq:haardensitycost}.
    As $s$ increases, $\mathcal I_s$ decreases continuously toward the original $\mathcal I$. The two coincide on the region $0\leq\alpha_1\leq\alpha_2\leq s/2$, which expands to cover the entire plotted domain at $s=1$. Note that for ease of illustration, in this setting, $p=q=2$ and the second sum in \eqref{eq:isdef} vanishes.}
    \label{fig:lemma5}
\end{figure}

The sensing-modulated fading density exponent $\mathcal I_s$ extends upon $\mathcal I$ in \eqref{eq:haardensitycost}, continuously connecting its full-rank and original rank-deficient forms.
As shown in Fig.~\ref{fig:lemma5}, at $s=0$, $\M{R}_s=\M{I}_M$, and the identity $\kappa_0+\nu_0=M$ yields the full-rank coefficients $2(\nc+M+1-2i)$ for all coordinates.
Thus, $\mathcal I_s$ recovers the full-rank case of $\mathcal I$. As $s$ increases, $\mathcal I_s$ decreases with the threshold $s/2$ shifting towards deeper fading.
In the limit $s\to\infty$, $\M{R}_s\to\M{R}_0$, and all $(\cdot)^+$ terms in \eqref{eq:isdef} vanish, leaving the original exponent $\mathcal I(\V{\alpha}_{1:q})$ with coefficients $2(\nc+\kappa_0+1-2i)$.
A smaller $\mathcal I_s$ implies that the fading density $p_{\RV{\alpha}_{\zz{s}}}(\V{\alpha})$ decays more slowly as the \ac{snr} increases. More stringent sensing requirements, i.e. a larger $s$, thus make deep fades more likely, thereby degrading communication performance.

\begin{remark}
Compared with $\mathcal I$, $\mathcal I_s$ depends on the \ac{spe} $s$ and differs in two respects.
First, for $i\leq q$, $\mathcal I_s$ has the same slope $2(\nc+\kappa_0+1-2i)$ w.r.t. $\alpha_i$ as $\mathcal I$ when $\alpha_i<s/2$. When $\alpha_i>s/2$, this slope increases to the full-rank value $2(\nc+M+1-2i)$.
This steeper slope increases the fading density exponent, thereby reducing the probability of deep fading events.
Second, when $q<p$, $\M{R}_s(\snrc)$ unlocks additional spatial dimensions at the receiver by activating $p-q$ eigenvalues of $\hc\M{R}_s(\snrc)\hc\ermtrans$ that are zero under $\M{R}_0$.
Their corresponding exponents $\RV{\alpha}_{q+1:p}$ have a finite density exponent only for $\alpha_i\geq s/2$, with the full-rank slopes $2(\nc+M+1-2i)$ above this threshold.
These observations can be understood through the sensing-modulated component $\epsilon_s\M{I}_M=\snrc^{-s}\M{I}_M$ in $\M{R}_s(\snrc)$.
This component keeps the reference covariance full rank at every finite \ac{snr} and supplies power $\snrc^{-s}$ to each of the $M-\kappa_0$ transmit directions unused under $\M{R}_0$.
The common threshold $\alpha_i=s/2$ marks where the eigenvalue $\sigma_{s,i}^2=\snrc^{-2\alpha_i}$ matches the scale of this added power level.
For $i\leq q$, $\alpha_i>s/2$ therefore corresponds to an eigenvalue below this level.
Producing such a small eigenvalue requires the contributions from these newly powered directions to fade as well, explaining the increased fading density exponent.
When $q<p$, sensing modulation also produces $p-q$ additional nonzero eigenvalues $\{\sigma_{s,i}^2\}_{i=q+1}^p$ of typical order $\snrc^{-s}$, giving their corresponding singular-value exponents $\{\alpha_{i}\}_{i=q+1}^p$ the same threshold $s/2$.
\end{remark}

In parallel with \eqref{eq:Aplus}, define
\begin{equation}
    \mathcal{A}_s^+\triangleq\{\V{\alpha}: 0<\alpha_1<\cdots<\alpha_p, \quad\alpha_{q+1}>
    \frac{s}{2}\ \text{if }q<p\},
\end{equation}
on which $p_{\RV{\alpha}_{\zz{s}}}(\V{\alpha})\doteq \snrc^{-\mathcal{I}_s(\V{\alpha})}$ by Lemma~\ref{lemma:singularvaluesdmt}.
We reuse $g$ in \eqref{eq:galphadef} with $q$ replaced by $p$.
Corollary~\ref{corollary:capacityexpo} then gives the capacity pre-log $g(\V{\alpha}_{\zz{s}})$ and the asymptotic outage region $\{g(\V{\alpha}_{\zz{s}})<rT\}$, again denoted by $\mathcal A^\zz{o}$.
Likewise, Lemma~\ref{lemma:pep} gives a Haar-averaged \ac{pep} upper bound with decay exponent $g(\V{\alpha}_{\zz{s}})$.
The capped union bound in \eqref{eq:haarcapped} then yields a conditional Haar decoding error bound with decay exponent $[g(\V{\alpha}_{\zz{s}})-Tr]^+$.

Following  Theorems~\ref{theo:converse} and~\ref{theo:haarach}, we combine the density estimates in Lemma~\ref{lemma:singularvaluesdmt} with the preceding pointwise results to obtain the following outage converse and Haar coding achievability bounds for the reference \ac{dmt}.

\begin{proposition}[Reference \ac{dmt} Characterization]\label{prop:referencedmt}
Define
\begin{align}
    d^\zz{out}_{\kappa_0}(s,r)&\triangleq \underset{\V{\alpha}\in\mathcal{A}^{\zz{o}}\cap \mathcal{A}_s^+}{\inf}\mathcal I_s(\V{\alpha}),\\
    d^\zz{H}_{\kappa_0}(s,r)&\triangleq \inf_{\V{\alpha}\in\mathcal A_s^+}
    \{\mathcal I_s(\V{\alpha})+[g(\V{\alpha})-Tr]^+\}
\end{align}
in parallel with \eqref{eq:dooptim} and \eqref{eq:dhoptim}. The reference \ac{dmt} satisfies
\begin{equation}\label{eq:sdmtbound}
    d_{\kappa_0}^{\zz{H}}(s,r)
    \leq d_{\zz{ref}}^*(s,r)
    \leq d_{\kappa_0}^{\zz{out}}(s,r).
\end{equation}
Specifically, for $\ell\in\{\zz{out},\zz{H}\}$,
\begin{align}
    d_{\kappa_0}^{\ell}(s,r)=
    \begin{cases}
    d_M^{\ell}(r),\qquad s=0,\\
    d_{\kappa_0}^{\ell}(r),\qquad s\geq1,
    \end{cases}
    \label{eq:referencedmtendpoints}
\end{align}
where $d_{\cdot}^{\zz{out}}(r)$ and $d_{\cdot}^{\zz{H}}(r)$ are given in Theorems~\ref{theo:converse} and~\ref{theo:haarach}.
For $0<s<1$, $d_{\kappa_0}^{\ell}(s,r)$ is the value at $(s,r)$ of the lower convex envelope of the two endpoint curves $(0,r,d_M^{\ell}(r))$ and $(1,r,d_{\kappa_0}^{\ell}(r))$ at $s=0$ and $s=1$.
Using their finite-point representations, these two envelopes can equivalently be constructed from the finite points in \eqref{eq:appen:pointsconverse} and \eqref{eq:appen:pointsachie}, respectively.
If $T\geq\nc+M$, the two bounds coincide, yielding the exact reference \ac{dmt}:
$d_{\zz{ref}}^*(s,r)
    =d_{\kappa_0}^{\zz{H}}(s,r)
    =d_{\kappa_0}^{\zz{out}}(s,r).$
\end{proposition}
\begin{proof}
    See Appendix~\ref{appen:finalpropappen}.
\end{proof}

\begin{remark}\label{remark:13}
    The bounds $d_{\kappa_0}^{\ell}(s,r)$, $\ell\in\{\zz{out},\zz{H}\}$, in Proposition~\ref{prop:referencedmt} continuously bridge the sensing-constrained \ac{dmt} bounds $d_{\kappa_0}^{\ell}(r)$ and their full-rank counterparts $d_M^{\ell}(r)$ across varying \ac{spe} $s$.
    At $s=0$, the reference scheme maintains the fixed full-rank covariance $\M{R}_{s=0}(\snrc)=\M{I}_M$, so the two bounds reduce to $d_M^{\ell}(r)$.
    For $s>0$, while a larger $s$ drives $\M{R}_s(\snrc)$ to converge faster toward  $\M{R}_0$ and lowers diversity and multiplexing gain, a notable takeaway of \eqref{eq:referencedmtendpoints} is that both bounds already collapse to $d_{\kappa_0}^{\ell}(r)$ once $s\geq 1$, rather than only in the limit $s\to\infty$.
    This saturation can be understood from \eqref{eq:sdefinition}, the effective received \ac{snr} contributed by the additional transmit directions scales as $\snrc^{1-s}$.
    Once $s\geq1$, it no longer grows with \ac{snr}, leaving these directions unable to provide additional diversity or multiplexing gain.
    This saturation can also be understood by comparing the threshold $s/2$ in Remark~12 with the cutoff $1/2$ of the capacity pre-log in Corollary~\ref{corollary:capacityexpo}. Once $s\geq1$, the former reaches or exceeds the latter, beyond which deeper fading, i.e. a larger $\alpha_i\geq 1/2$, no longer affects $g(\V{\alpha})$.
\end{remark}

In the final theorem of this paper, we show that the reference \ac{dmt} bounds in Proposition~\ref{prop:referencedmt} carry over to the \ac{sdmt}.

\begin{theorem}[\ac{sdmt} Characterization]\label{theo:sdmt}
The bounds in Proposition~\ref{prop:referencedmt} also apply to the \ac{sdmt}. That is,
\begin{equation}
    d_{\kappa_0}^{\zz{H}}(s,r)
    \leq d_{\M{R}_0}^*(s,r)
    \leq d_{\kappa_0}^{\zz{out}}(s,r).
\end{equation}
If $T\geq\nc+M$, the two bounds coincide, yielding the exact \ac{sdmt}:
\begin{equation}
    d_{\M{R}_0}^*(s,r)
    =d_{\kappa_0}^{\zz{H}}(s,r)
    =d_{\kappa_0}^{\zz{out}}(s,r).
\end{equation}
We thus write $d_{\kappa_0}^*(s,r)\triangleq d_{\M{R}_0}^*(s,r)$ in this regime.
\end{theorem}
\begin{proof}
    See Appendix~\ref{appen:finaltheoappen}.
\end{proof}

Theorem~\ref{theo:sdmt} completes our theoretical analysis and answers the fundamental question posed at the end of Section~\ref{sec:intro}.
We thereby establish a continuous three-way \ac{sac} tradeoff among sensing performance, decoding reliability, and communication rate, expressed in terms of \ac{spe}, diversity and multiplexing.

\section{Discussions and Case Studies}\label{sec:casestudy}

In this section, we use numerical examples to illustrate the theory developed in this paper and bring out the intuition behind our results.
We first plot our bounds for different blocklengths and compare the sensing-constrained \ac{dmt} with the classical \ac{dmt} to explain how the \acf{drt} and the \acf{st} contribute to the losses in diversity and multiplexing.
We then examine the sensing-constrained \ac{dmt} and the \ac{sdmt} through two case studies, illustrating how \ac{drt} and \ac{st} govern the three-way \ac{sac} tradeoff in \ac{mimo} \ac{isac} systems.

\subsection{Diversity and Multiplexing Losses Through the Lens of \ac{drt} and \ac{st}}

\begin{figure*}[t]
    \centering
    \begin{minipage}[t]{0.49\textwidth}
        \centering
    \includegraphics[width=\linewidth]{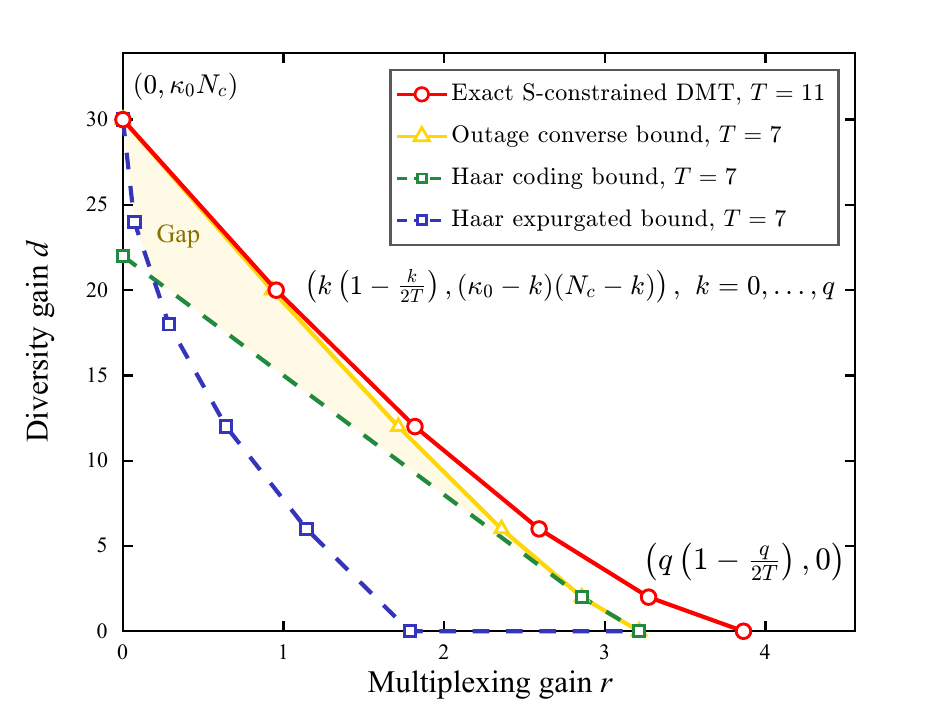}
    \caption{The outage converse bound $d^{\zz{out}}_{\kappa_0}(r)$, Haar coding bound $d^{\zz{H}}_{\kappa_0}(r)$, and Haar expurgated bound $d^{\zz{E}}_{\kappa_0}(r)$ of the sensing-constrained \ac{dmt} for $M=\nc=6$ and $\kappa_0=5$. At $T=7$, the true \ac{dmt} lies in the pale yellow region. For $T\geq\kappa_0+\nc=11$, $d^{\zz{out}}_{\kappa_0}(r)=d^{\zz{H}}_{\kappa_0}(r)$, yielding the exact sensing-constrained \ac{dmt} $d^*_{\kappa_0}(r)$, shown here for $T=11$.}
    \label{fig:scdmt}
    \end{minipage}
    \hfill
    \begin{minipage}[t]{0.49\textwidth}
        \centering
    \includegraphics[width=\linewidth]{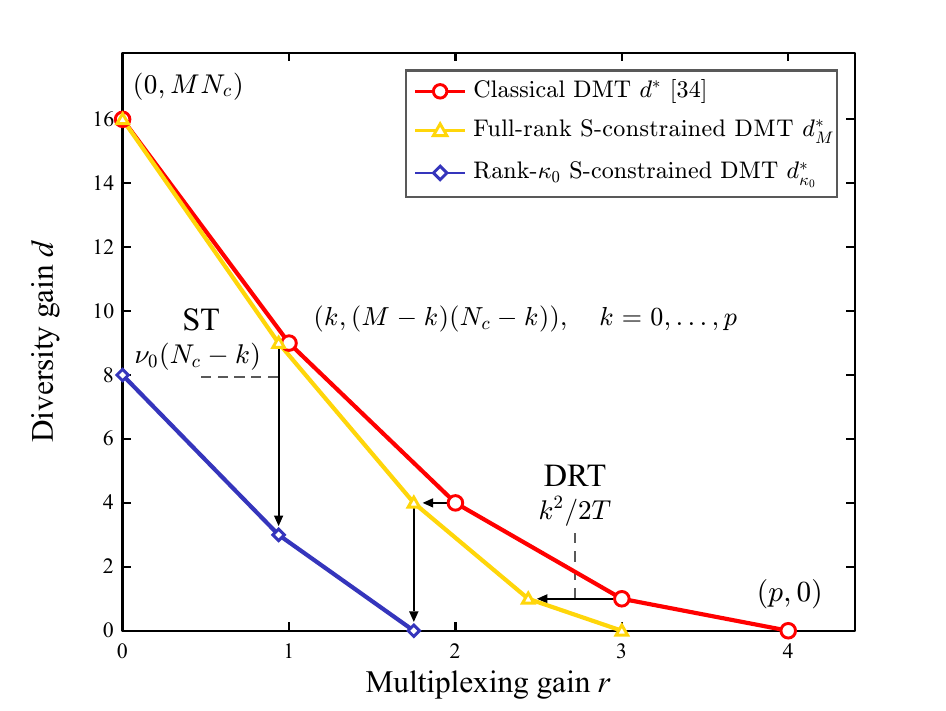}
    \caption{Comparison of the classical \ac{dmt} $d^*(r)$ with the sensing-constrained \acp{dmt} $d_M^*(r)$ and $d_{\kappa_0}^*(r)$ for $M=\nc=4$, $\kappa_0=2$, and $T=8$. The horizontal and vertical gaps between corresponding breakpoints quantify the multiplexing and diversity loss induced by \ac{drt} and \ac{st}, respectively.}
    \label{fig:stdrt}
    \end{minipage}
\end{figure*}

We first illustrate the sensing-constrained \ac{dmt} bounds established in Sections~\ref{sec:converse} and~\ref{sec:haarach}, which are summarized in Corollary~\ref{cor:sensingdmt}.
Fig.~\ref{fig:scdmt} shows how these bounds characterize the sensing-constrained \ac{dmt} of a \ac{mimo} \ac{isac} system in different blocklength regimes.
For short blocklengths $T<\nc+\kappa_0$, Fig.~\ref{fig:scdmt} illustrates the complementarity of our achievability bounds, as briefly discussed in Remark~\ref{remark:cor2}.
The Haar coding bound $d_{\kappa_0}^{\zz H}(r)$ is tighter at high multiplexing gains and attains the maximum-multiplexing point, but falls below the converse at low multiplexing gains.
Conversely, the Haar expurgated bound $d_{\kappa_0}^{\zz E}(r)$ is tighter at low multiplexing gains and attains the maximum-diversity point, but drops to zero before the maximum multiplexing gain is reached.
Their maximum thus provides a comprehensive characterization of the sensing-constrained \ac{dmt}.
For $r\geq r_{\kappa_0,k_{\kappa_0,T}}^{\zz{out}}$, the Haar coding bound coincides with the outage converse, yielding the exact \ac{dmt} in this region. Here, $k_{5,7}=4$ and $r_{\kappa_0,k_{5,7}}^{\zz{out}}=\frac{20}{7}$.
When $T\geq\nc+\kappa_0$, $k_{\kappa_0,T}$ drops to zero, and the two bounds coincide over the entire range of multiplexing gains, yielding the exact sensing-constrained \ac{dmt} $d_{\kappa_0}^*(r)$.
This piecewise-linear curve joins consecutive points in $\{(r_{\kappa_0,k}^{\zz{out}},d_{\kappa_0,k}^{\zz{out}})\}_{k=0}^{q}$, whose coordinates are given in \eqref{eq:newdmt} and also indicated in Fig.~\ref{fig:scdmt}.
To simplify the discussion, we henceforth consider $T\geq\nc+M$ and work with the exact sensing-constrained \ac{dmt} and \ac{sdmt}.

Next, we interpret the diversity and multiplexing losses incurred by sensing through Fig.~\ref{fig:stdrt}, which compares the classical unconstrained \ac{dmt} $d^*(r)$ by Zheng and Tse \cite{ZheTse:J03} with the full-rank and rank-$\kappa_0$ sensing-constrained \acp{dmt}, $d_M^*(r)$ and $d_{\kappa_0}^*(r)$.
Using $d_M^*(r)$ as an intermediate benchmark, we separate the gap between $d^*(r)$ and $d_{\kappa_0}^*(r)$ into contributions incurred by the \ac{drt} and \ac{st} identified in \cite{XioLiuCui:J23}:
\begin{itemize}
    \item \textbf{\ac{drt}:}
    For a fixed statistical covariance $\Expect_{\RM{X}} \RM{R}=\M{R}_0$, \ac{drt} reflects sensing's preference for a deterministic sample covariance and communication's preference for random signaling.
    In our case, sensing requires $\RM{R}=\M{R}_0$, whereas Gaussian signaling induces a random sample covariance with a scaled complex Wishart distribution.
    When $\M{R}_0$ is full rank, these two cases yield the sensing-constrained \ac{dmt} $d_M^*(r)$ and the classical \ac{dmt} $d^*(r)$, respectively.
    In particular, the diversity extreme point $(0,\nc M)$ remains unchanged\footnote{For a full-rank $\M{R}_0$ at $r=0$, any fixed $\M{X}\in S_{T\M{R}_0}^{(M,T)}$ combined with $-\M{X}$ forms a static codebook $\{\M{X},-\M{X}\}$ achieving diversity $\nc M$ by \eqref{eq:pepExpH}.}, whereas the multiplexing extreme point shrinks from $(p,0)$ to $(p(1-\frac{p}{2T}),0)$.
    This reduction in maximum multiplexing gain directly reflects a loss in communication \acp{dof}:
    As $\hc$ is full-rank almost surely, the \ac{rx} manifold in \eqref{eq:receiveconstraint} has real dimension $p(2T-p)$ almost surely.
    Normalizing this dimension by $2T$ yields the maximum multiplexing gain.
    \item \textbf{\ac{st}:}
    \ac{st} reflects the competing \ac{sac} requirements on the transmit subspace.
    In our case, sensing confines transmission to the $\kappa_0$-dimensional subspace $\operatorname{col}(\M{R}_0)$, whereas communication benefits from all $M$ transmit dimensions.
    Keeping the sample covariance deterministic, \ac{st} is identified by comparing $d_M^*(r)$ with $d_{\kappa_0}^*(r)$.
    At corresponding breakpoints $k=0,\ldots,q$ in Fig.~\ref{fig:stdrt}, the \ac{st} reduces diversity by $\nu_0(\nc-k)$, while preserving the multiplexing coordinates.
    In particular, the maximum-diversity endpoint drops to $(0,\nc\kappa_0)$, and when $q<p$, the maximum multiplexing gain decreases as well.
    Therefore, the \ac{st} manifests as a discrete family of sensing-constrained \ac{dmt} curves $\{d_{\kappa_0}^*(r)\}_{\kappa_0=1}^{M}$ indexed by $\kappa_0$.
\end{itemize}

\begin{figure}[t]
    \centering
    \includegraphics[width=0.5\columnwidth]{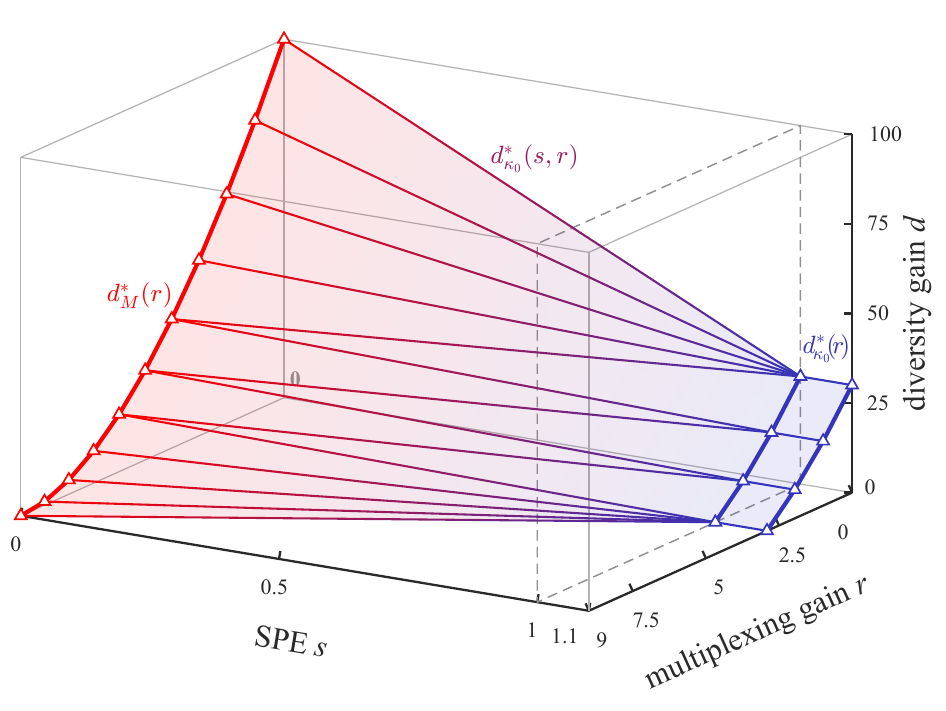}
    \caption{The exact \ac{sdmt} $d^*_{\kappa_0}(s,r)$ for $M=\nc=10$, $\kappa_0=3$, $T=50$, and $0\leq s\leq1.1$. Solid lines mark the edges of the piecewise-linear surface. Its cross-sections coincide with the sensing-constrained \acp{dmt} $d_{M}^*(r)$ at $s=0$ and $d_{\kappa_0}^*(r)$ for $s\geq1$.}
    \label{fig:sdmt}
\end{figure}

Finally, we illustrate the \ac{sdmt} results established in Section~\ref{sec:sdmt}.
Fig.~\ref{fig:sdmt} shows the \ac{sdmt} surface $d^*_{\kappa_0}(s,r)$ established in Theorem~\ref{theo:sdmt}.
Since we assume $T\geq M+\nc$, the achievability and converse bounds in Theorem~\ref{theo:sdmt} coincide, yielding the exact \ac{sdmt}.
This surface captures a continuous three-way \ac{sac} tradeoff, where each cross-section at a fixed \ac{spe} $s$ specifies the achievable \ac{dmt} under the corresponding sensing requirement.
Specifically, the cross-section recovers the full-rank sensing-constrained \ac{dmt} $d_M^*(r)$ at $s=0$, decreases continuously as $s$ grows over $0<s<1$, and saturates at $d_{\kappa_0}^*(r)$ for all $s\geq 1$, as explained in Remark~\ref{remark:13}.
By introducing the asymptotic \ac{spe} metric, our \ac{sdmt} characterization thus extends the preceding discrete family of \ac{st} curves into a continuous tradeoff.
At $s=0$, however, there still exists a gap to the classical \ac{dmt} $d^*(r)$. This is because in our sensing-modulated scheme, all codewords at each \ac{snr} still share a common deterministic sample covariance. Relaxing this constraint to further incorporate \ac{drt} into our \ac{sdmt} is left for future work.
Finally, since $d^*_{\kappa_0}(s,r)$ over $0\leq s\leq 1$ is the lower convex envelope of the finite breakpoints on the boundary curves at $s=0$ and $s=1$, the entire surface is piecewise linear, and its cross-sections at any fixed $s$, $r$, or $d$ directly yield the corresponding piecewise-linear pairwise tradeoffs among sensing performance, communication rate, and decoding reliability.

\subsection{Case Study I: Sensing Channel Estimation}\label{sec:case-channel}
In this case study, we focus on a common sensing task of estimating the sensing channel matrix $\RM{H}_\zz{s}$ itself, and the sensing parameter is thus $\RV{\theta}=\left(\Re\left[\operatorname{vec}\left(\RM{H}_\zz{s}\right)\right]\trans,\Im\left[\operatorname{vec}\left(\RM{H}_\zz{s}\right)\right]\trans\right)\trans$.
We consider the Gaussian sensing channel model $\operatorname{vec}(\RM{H}_\zz{s})\sim\mathcal{CN}(\V{0},\M{I}_{MN_\zz{s}})$.
In this setting, although the \ac{bcrb}, \ac{mmse}, and \ac{smi} introduced in Section~\ref{sec:sysmod} measure sensing performance in different ways, they all lead to the same sensing-optimal sample covariance $\M{R}_0=\M{I}_M$\cite{XioLiuCui:J23,WanWanCai:J26,XieLiuLuo:J25}.

Fig.~\ref{fig:case1} compares the sensing-constrained \ac{dmt} with the classical \ac{dmt} $d^*(r)$ for $M=\nc=10$ at different blocklengths.
Since the sensing-optimal covariance $\M{R}_0=\M{I}_M$ is full rank, the diversity and multiplexing loss compared with $d^*(r)$ in this case study comes entirely from the \ac{drt}.
As $T$ increases, the constrained curves move closer to $d^*(r)$ and recover it in the limit $T\to\infty$, showing that longer blocks can alleviate the communication cost of sensing-constrained transmission.
Geometrically, keeping the sample covariance deterministic for sensing restricts codeword randomness by removing $M^2$ real dimensions from each codeblock.
A longer block $T$ spreads this fixed cost over more channel uses, leaving more freedom for random signaling and reducing the multiplexing loss $k^2/2T$.

This observation highlights another tradeoff unique to \ac{mimo} \ac{isac}, the tension between latency and communication performance.
Unlike the classical \ac{dmt} which doesn't depend on $T$, the sensing-constrained \ac{dmt} improves as $T$ grows larger.
Shorter blocks therefore reduce latency but leave a larger \ac{drt} penalty on communication performance.
Finally, note that all sensing-constrained \ac{dmt} curves retain the diversity extreme point $(0,\nc M)$.
Thus in this setting, sensing integration is particularly well suited to applications that prioritize communication reliability over rate.

\subsection{Case Study II: Target Angle Estimation}\label{sec:case-angle}
Next, we turn to another representative sensing task: target angle estimation with a collocated \ac{tx} and sensing \ac{rx}.
Specifically, we adopt the single-target sensing model of \cite[Sec.~V-A]{XioLiuCui:J23}, in which
\begin{equation}\label{eq:anglechannel}
    \RM{H}_\zz{s}=\rv{\alpha}\V{a}(\rv{\phi}_{\zz{t}})\V{v}(\rv{\phi}_{\zz{t}})\trans,
\end{equation}
where $\rv{\phi}_{\zz{t}}$ is the target angle, $\rv{\alpha}$ is the complex echo amplitude, and $\V{a}(\cdot)$ and $\V{v}(\cdot)$ are the receive and transmit steering vectors.
Collecting the unknown parameters in $\RV{\theta}=[\rv{\phi}_{\zz{t}},\Re\{\rv{\alpha}\},\Im\{\rv{\alpha}\}]\trans$, we take the \ac{bcrb} of $\rv{\phi}_{\zz{t}}$ as the sensing metric and treat $\rv{\alpha}$ as a nuisance parameter.
As elaborated in \cite[Sec.~V-A]{XioLiuCui:J23}, under mild conditions on the angle prior, the unique sensing-optimal sample covariance is the rank-one matrix $\M{R}_0=M\V{u}_\zz{s}\V{u}_\zz{s}\ermtrans$ with $\kappa_0=1$, where the unit beamforming vector $\V{u}_\zz{s}$ is determined by the prior distribution of $\rv{\phi}_{\zz{t}}$ and the steering vectors.

\begin{figure*}[t]
    \centering
    \begin{minipage}[t]{0.49\textwidth}
        \centering
    \includegraphics[width=\linewidth]{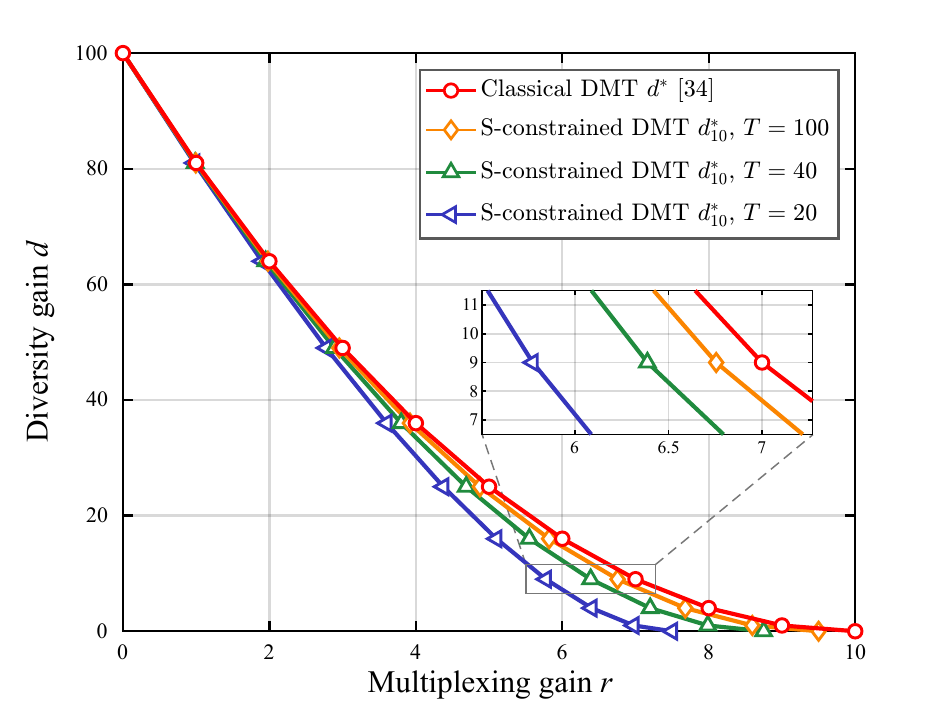}
    \caption{Sensing-constrained \ac{dmt} in Case Study I for $M=\nc=10$ and different blocklengths $T$.}
    \label{fig:case1}
    \end{minipage}
    \hfill
    \begin{minipage}[t]{0.49\textwidth}
        \centering
    \includegraphics[width=\linewidth]{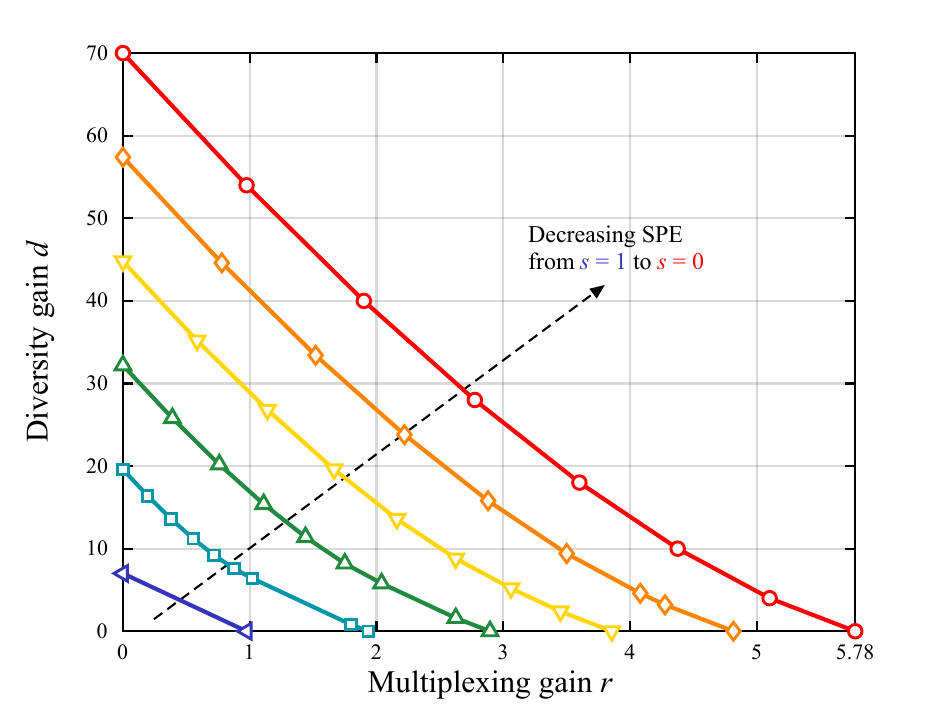}
    \caption{Cross-sections of the \ac{sdmt} at \ac{spe} values $s=1,0.8,0.6,0.4,0.2,0$ in Case Study II, with $M=10$, $\nc=7$, and $T=20$. The $s=1$ curve coincides with the sensing-constrained \ac{dmt} $d_1^*(r)$, while the $s=0$ curve equals $d_{10}^*(r)$.}
    \label{fig:case2}
    \end{minipage}
\end{figure*}

Fig.~\ref{fig:case2} illustrates the \ac{sdmt} cross-sections for $M=10$, $\nc=7$, and $T=20$ across varying \ac{spe} targets $s$.
At $s=1$, the tradeoff reduces to the rank-one sensing-constrained curve $d_1^*(r)$, a single line segment reflecting the severe diversity and multiplexing losses under rank-one transmission.
Reducing $s$ relaxes the sensing requirement and continuously recovers the diversity and multiplexing gains sacrificed through the \ac{st}, until the full-rank \ac{dmt} curve $d_{10}^*(r)$ is reached at $s=0$.

\section{Conclusions}\label{sec:conclusion}
This paper investigated the three-way \ac{sac} tradeoff among sensing performance, decoding reliability, and communication rate in \ac{mimo} \ac{isac} through the lens of diversity and multiplexing.
We first formulated the sensing-constrained \ac{dmt} for codebooks sharing a fixed sensing-optimal sample covariance, which confines codewords to a generalized Stiefel manifold.
Exploiting the geometry of this manifold, we derived the exact \ac{snr} exponent of the outage probability to establish a converse bound on the sensing-constrained \ac{dmt}.
For achievability, we combined Haar random coding with Gallager-type expurgation to establish an achievability bound that matches the converse at both the diversity and multiplexing extreme points.
Building on these results, we relaxed the sensing constraint by introducing the \ac{spe} as a general asymptotic sensing metric and formulated the \ac{sdmt}.
We then derived converse and achievability bounds on the \ac{sdmt} that characterize how the available diversity and multiplexing gains change with varying sensing requirements, giving the continuous three-way \ac{sac} tradeoff.
Through two case studies, we further demonstrated these theoretical findings and provided insights into how the \ac{drt} and \ac{st} fundamentally govern the three-way \ac{sac} balance.
For sufficiently large blocklengths, our converse and achievability bounds coincide, yielding an exact characterization of both the sensing-constrained \ac{dmt} and the \ac{sdmt}.
These results gave an answer to the question posed at the beginning of this paper by establishing the fundamental cost of sensing in terms of diversity and multiplexing gains.

\appendices

\section{Proof of Results in Section~\ref{sec:converse}}

\subsection{Proof of Lemma \ref{lem:stielfelproperty}}\label{appen:prop:stiefelproperty}
\begin{proof}
For $\M{U}\in U(n)$, choose tangent vectors $\M{\Delta}_1,\M{\Delta}_2\in \zz{T}_{\M{S}} S_{\M{A}}^{(k,n)}$ at arbitrary $\M{S}\in S_{\M{A}}^{(k,n)}$.
By right-multiplication of $\M{U}$, $\M{\Delta}_1,\M{\Delta}_2$ are pushed forward to $\M{\Delta}_1\M{U},\M{\Delta}_2\M{U}\in \zz{T}_{\M{S}\M{U}} S_{\M{A}}^{(k,n)}$, since
$
    g(\M{\Delta}_1\M{U},\M{\Delta}_2\M{U})=\Re\{\text{tr}(\M{\Delta}_1\M{U} \M{U}\ermtrans \M{\Delta}_2\ermtrans)\}=g(\M{\Delta}_1,\M{\Delta}_2)
$
, $g(\cdot,\cdot)$ is $U(n)$-invariant, i.e. $\M{U}$ introduces an isometry on $S_{\M{A}}^{(k,n)}$. It follows that $\operatorname{Vol}(\cdot)$ is also $U(n)$-invariant.
Since $U(n)$ is compact, the $U(n)$-homogeneous space $S_{\M{A}}^{(k,n)}$ admits up to a scalar, a unique $U(n)$-invariant measure\cite{Lee:B03}. Therefore, the normalized measure $\mathcal{P}_\zz{H}(\cdot)$ is the unique $U(n)$-invariant probability measure on $S_{\M{A}}^{(k,n)}$. This proves the first property.

For the second property,
as the unitary-invariant probability measure on the manifold is unique, we turn to prove that the distribution of $\M{K}\RM{F}$ is $U(n)$-invariant.
Let $\mu$ denote the probability measure of $\M{K}\RM{F}$ on $S_{\M{K}\M{A}\M{K}\ermtrans}^{(m,n)}$, for arbitrary Borel set $E\subset S_{\M{K}\M{A}\M{K}\ermtrans}^{(m,n)}$ and arbitrary $\M{U}\in U(n)$, we have:
\begin{equation}\label{eq:Prop1proof}
\begin{split}
    \mu(E\M{U})&=\mathcal{P}_\zz{H}(\M{K}^{-1}(E\M{U}))\overset{(a)}{=}\mathcal{P}_\zz{H}(\M{K}^{-1}(E)\M{U})\overset{(b)}{=}\mathcal{P}_\zz{H}(\M{K}^{-1}(E))=\mu(E).
\end{split}
\end{equation}
where $(a)$ comes from the associative property of matrix multiplication and $(b)$ comes from the group-invariance of $\mathcal{P}_\zz{H}$. The matrix inverse in \eqref{eq:Prop1proof} denotes the preimage of a set under the corresponding left or right action and no nonsingularity assumption on $\M{K}$ is required.
 Therefore, $\mu$ is $U(n)$-invariant.

\end{proof}

\subsection{Proof of Proposition \ref{prop:maxmutual}}\label{appen:prop:maxmutual}
\begin{proof}
Fix an arbitrary channel realization $\M{H}_\zz{c}$. For an arbitrary $\RM{X}\in S_{T\M{R}_0}^{(M,T)}$,
choose independent random matrix $\RM{U}\sim \mathcal{P}_{\zz{H}}$ on $U(T)$ and let
\begin{equation}
    \RM{X}_\zz{H}\triangleq\RM{X}\RM{U},\quad \RM{Y}_\zz{H}\triangleq \sqrt{\frac{\snrc}{M}}\hcnb\RM{X}_\zz{H}+\RM{Z}_\zz{c}.
\end{equation}
By Lemma~\ref{lem:stielfelproperty}-(b), for arbitrary realization $\M{X}$, $\M{X}\RM{U}\sim\mathcal{P}_\zz{H}$ on $S_{T\M{R}_0}^{(M,T)}$, thus $\RM{X}_\zz{H}\sim \mathcal{P}_\zz{H}$ on  $S_{T\M{R}_0}^{(M,T)}$.

Since for a realization of $\RM{U}=\M{U}$,
\begin{equation}
    \RM{Y}_\zz{H}\M{U}\ermtrans=\sqrt{\frac{\snrc}{M}}\hcnb\RM{X}+\RM{Z}_\zz{c}\M{U}\ermtrans, \quad \RM{Z}_\zz{c}\overset{\zz{d}}{=}\RM{Z}_\zz{c}\M{U}
\end{equation}
thus $I_{\M{H}_\zz{c}}(\RM{X};\RM{Y}_\zz{H}|\RM{U})=I_{\M{H}_\zz{c}}(\RM{X};\RM{Y}_\zz{c})$.
As $\RM{X}_\zz{H}$ is a deterministic function of $(\RM{X},\RM{U})$ and $(\RM{X},\RM{U})\indep \RM{Y}_\zz{H}$ conditioned on $\RM{X}_\zz{H}$, the chain rule of mutual information yields:
\begin{align}
    I_{\M{H}_\zz{c}}(\RM{X}_\zz{H};&\RM{Y}_\zz{H})=I_{\M{H}_\zz{c}}\left(\RM{X},\RM{U};\RM{Y}_\zz{H}\right)=I_{\M{H}_\zz{c}}(\RM{U};\RM{Y}_\zz{H})+I_{\M{H}_\zz{c}}(\RM{X};\RM{Y}_\zz{H}|\RM{U})
    \geq I_{\M{H}_\zz{c}}(\RM{X},\RM{Y}_\zz{c}),
\end{align}
which proves \eqref{eq:argmaxmi}.
Therefore, for any $\RM{X}\indep\RM{H}_\zz{c}$,
\begin{equation}
    \left\{\M{H}_\zz{c}: I_{\M{H}_\zz{c}}(\RM{X}_\zz{H};\RM{Y}_\zz{H})<TR\right\}
    \subseteq
    \left\{\M{H}_\zz{c}: I_{\M{H}_\zz{c}}(\RM{X};\RM{Y}_\zz{c})<TR\right\},
\end{equation}
proving \eqref{eq:argminout}.
\end{proof}

\subsection{Proof of Proposition \ref{prop:onehalf}}\label{appen:prop:onehalf}
\begin{proof}
Using Lemma~\ref{lem:stielfelproperty}-(b), one can view $\RM{W}_1$ as the first $m$ rows of $\RM{W}$, and $\RM{C}_1$ as the first $m$ rows of $\RM{C}$ as they are all uniformly distributed on their corresponding generalized Stiefel manifolds.

For the sake of brevity, we omit the subscript $\V{\alpha}$ and use the following notations:
\begin{equation}
    \RM{W}\triangleq\left(\RM{W}_1\ermtrans,\RM{W}_2\ermtrans\right)\ermtrans,
    \RM{C}\triangleq\left(\RM{C}_1\ermtrans,\RM{C}_2\ermtrans\right)\ermtrans,
    \RM{Z}_\zz{c}\triangleq\left(\RM{Z}_\zz{c1}\ermtrans,\RM{Z}_\zz{c2}\ermtrans\right)\ermtrans
\end{equation}
where $\RM{W}_1, \RM{C}_1$ and $\RM{Z}_\zz{c1}$ denote the first $m$ rows of the corresponding matrices.
$\RM{W}_2, \RM{C}_2$ and $\RM{Z}_\zz{c2}$ denote the remaining $q-m$ rows of $\RM{W}$ and $\nc-m$ rows of $\RM{C}$ and $\RM{Z}_\zz{c}$.
Then $I(\RM{W};\RM{C}+\RM{Z}_\zz{c})$ can be rewritten using the chain rule:
\begin{equation}
\begin{split}
    I(\RM{W};\RM{C}+\RM{Z}_\zz{c}) =& I(\RM{W}_1,\RM{W}_2;\RM{C}_1+\RM{Z}_\zz{c1},\RM{C}_2+\RM{Z}_\zz{c2})\\=&I(\RM{W}_1,\RM{W}_2;\RM{C}_1+\RM{Z}_\zz{c1}) + I(\RM{W}_1,\RM{W}_2;\RM{C}_2+\RM{Z}_\zz{c2}|\RM{C}_1+\RM{Z}_\zz{c1}) \\
    =&I(\RM{W}_1;\RM{C}_1+\RM{Z}_\zz{c1}) + I(\RM{W}_2;\RM{C}_1+\RM{Z}_\zz{c1}|\RM{W}_1) + I(\RM{W}_1,\RM{W}_2;\RM{C}_2+\RM{Z}_\zz{c2}|\RM{C}_1+\RM{Z}_\zz{c1}).
\end{split}
\end{equation}
Notice that given a realization of $\RM{W}_1$, $\RM{C}_1$ is also determined. Since the noise $\RM{Z}_\zz{c1}$ is independent of $\RM{W}$, we have
$I(\RM{W}_2;\RM{C}_1+\RM{Z}_\zz{c1}|\RM{W}_1) = 0$, yielding:
\begin{equation}\label{eq:appen:lowerI}
\begin{split}
    &I(\RM{W};\RM{C}+\RM{Z}_\zz{c}) = I(\RM{W}_1;\RM{C}_1+\RM{Z}_\zz{c1}) +I(\RM{W}_1,\RM{W}_2;\RM{C}_2+\RM{Z}_\zz{c2}|\RM{C}_1+\RM{Z}_\zz{c1})
    \geq I(\RM{W}_1;\RM{C}_1+\RM{Z}_\zz{c1}).
\end{split}
\end{equation}

On the other hand, expanding the conditional mutual information with differential entropy yields the upper bound:
\begin{align}\label{eq:appen:upperI}
    I(\RM{W};\RM{C}+\RM{Z}_\zz{c}) &= I(\RM{W}_1;\RM{C}_1+\RM{Z}_\zz{c1}) + h(\RM{C}_2+\RM{Z}_\zz{c2}|\RM{C}_1+\RM{Z}_\zz{c1}) - h(\RM{C}_2+\RM{Z}_\zz{c2}|\RM{W}_1,\RM{W}_2,\RM{C}_1+\RM{Z}_\zz{c1}) \\
    &\leq I(\RM{W}_1;\RM{C}_1+\RM{Z}_\zz{c1}) + h(\RM{C}_2+\RM{Z}_\zz{c2}) - h(\RM{Z}_\zz{c2}).\nonumber
\end{align}
The inequality holds because conditioning reduces entropy, and given $\RM{W}_1, \RM{W}_2$, the signal part $\RM{C}_2$ is deterministic, leaving only the noise entropy $h(\RM{Z}_\zz{c2})$.

Combining \eqref{eq:appen:lowerI} and \eqref{eq:appen:upperI} yields
\begin{equation}
    0 \leq I(\RM{W};\RM{C}+\RM{Z}_\zz{c}) - I(\RM{W}_1;\RM{C}_1+\RM{Z}_\zz{c1}) \leq  h(\RM{C}_2+\RM{Z}_\zz{c2}) - h(\RM{Z}_\zz{c2})
\end{equation}
Notice that
\begin{equation}
    I(\RM{W}_1;\RM{C}_1+\RM{Z}_\zz{c1})=h(\RM{C}_1+\RM{Z}_\zz{c1})-h(\RM{Z}_\zz{c1}),
\end{equation}
and $h(\RM{C}_2+\RM{Z}_\zz{c2})$, $h(\RM{Z}_\zz{c2})$ and $h(\RM{Z}_\zz{c1})$ are all trivially bounded as $\RM{C}_2$ and $\RM{Z}_\zz{c}$ have bounded energy. Since $\V{\alpha}_{1:m} < 0.5$, $I\left(\RM{W}_1;\RM{C}_1+\RM{Z}_\zz{c1}\right), h\left(\RM{C}_1+\RM{Z}_\zz{c1}\right) \to \infty$ as $\snrc \to \infty$,
we obtain \eqref{eq:asympequivalence}, with both ratios converging to one at rate $O\!\left(\frac{1}{h\!\left(\RM{C}_1+\RM{Z}_\zz{c1}\right)}\right)$.

\end{proof}

\subsection{Proof of Proposition \ref{proposition:asympent}}\label{appen:proposition:asympent}
\begin{proof}
First, we begin our proof with a lemma that bounds the difference between $h_{\V{\alpha}}\left(\RM{C}_1+\RM{Z}_\zz{c1}\right)$ and $\log\operatorname{Vol}(S_{\M{\Xi}_{\snrc,\V{\alpha}}^2}^{(m,T)})+\frac{m^2}{2}\log(\pi e)$ in terms of three key geometric quantities of the manifold.

\begin{lemma}\label{lemma:differentialentropy}
Define the following $c_{\snrc,\V{\alpha}}$
\begin{equation}\label{eq:cdefinition}
    c_{\snrc,\V{\alpha}}\triangleq\max\left\{
    \max_{\M{S}\in S_{\M{\Xi}_{\snrc,\V{\alpha}}^2}^{(m,T)}, \M{\Delta}\in \zz{T}_{\M{S}}S_{\M{\Xi}_{\snrc,\V{\alpha}}^2}^{(m,T)},\|\M{\Delta}\|=1} \left\|\two_{\M{S}}(\M{\Delta},\M{\Delta})\right\|,
    \rho_{\perp}\left(S_{\M{\Xi}_{\snrc,\V{\alpha}}^2}^{(m,T)}\right)^{-1},
    \rho_{\top}\left(S_{\M{\Xi}_{\snrc,\V{\alpha}}^2}^{(m,T)}\right)^{-1}
    \right\},
\end{equation}
where $\two_{\M{S}}(\cdot,\cdot)$ is the second fundamental form under Euclidean embedding, $\rho_{\perp}(\cdot)$ denotes the manifold's maximal uniform tubular neighborhood radius whereas $\rho_{\top}(\cdot)$ is the injectivity radius. For fixed $\V{\alpha}$ and any $\delta\in(0,1]$, the following inequality holds for all sufficiently large $\snrc$:
\begin{equation}\label{eq:boundedentropy}
    \left|h\left(\RM{C}_1+\RM{Z}_\zz{c1}\right)-\log \operatorname{Vol}\left(S_{\M{\Xi}_{\snrc,\V{\alpha}}^2}^{(m,T)}\right)-{m^2}\log(\pi e)/2\right|\leq \operatorname{const}(m,T)\delta^{-1}\left(1+\sqrt{\frac{mT}{M}}c_{\snrc,\V{\alpha}}\snrc^{0.5-\alpha_1}\right)^{\delta}c_{\snrc,\V{\alpha}}^2\log^2\left(\frac{c_{\snrc,\V{\alpha}}}{\sqrt{2}}\right).
\end{equation}
\end{lemma}
\begin{proof}
    This lemma follows from \cite[Thm. 4.2.1]{Wei:T17} in a straightforward manner by noting that: (a) By Lemma~\ref{lem:stielfelproperty}-(a), the p.d.f. of $\RM{C}_1$ relative to the volume measure $\operatorname{Vol}(\cdot)$ is the constant $\left(\operatorname{Vol}(S_{\M{\Xi}_{\snrc,\V{\alpha}}^2}^{(m,T)})\right)^{-1}$. (b) A complex random variable $\sim\mathcal{CN}(0,1)$ is a real random vector $\sim\mathcal{N}(\V{0},\frac{1}{2}\M{I}_{2\times2})$. (c) $\|\M{C}_1\|_\zz{F}=\sqrt{\operatorname{tr}\left[\frac{T}{M}\operatorname{diag}\left(\snrc^{1-2\V{\alpha}_{1:m}}\right)\right]}\leq \sqrt{\frac{mT}{M}}\snrc^{0.5-\alpha_1}$.
\end{proof}

The error between the target entropy and $\log\operatorname{Vol}(S_{\M{\Xi}_{\snrc,\V{\alpha}}^2}^{(m,T)})+\frac{m^2}{2}\log(\pi e)$ is bounded by the RHS of \eqref{eq:boundedentropy}, which is determined by $\snrc$ and the geometric parameter $c_{\snrc,\V{\alpha}}$ in \eqref{eq:cdefinition}. $c_{\snrc,\V{\alpha}}$ integrates three critical geometric properties of the manifold $S_{\M{\Xi}_{\snrc,\V{\alpha}}^2}^{(m,T)}$: the maximum normal curvature $\max\|\two_{\M{S}}(\M{\Delta},\M{\Delta})\|$, the maximal uniform tubular neighborhood radius $\rho_{\perp}(S_{\M{\Xi}_{\snrc,\V{\alpha}}^2}^{(m,T)})$, and the injectivity radius $\rho_{\top}(S_{\M{\Xi}_{\snrc,\V{\alpha}}^2}^{(m,T)})$.
Next, we show that $\max\|\two_{\M{S}}(\M{\Delta},\M{\Delta})\|$, $\rho_{\perp}(S_{\M{\Xi}_{\snrc,\V{\alpha}}^2}^{(m,T)})^{-1}$ and $\rho_{\top}(S_{\M{\Xi}_{\snrc,\V{\alpha}}^2}^{(m,T)})^{-1}$ all vanish at a rate no slower than $\snrc^{\alpha_m-0.5}$.

We prove the following three inequalities respectively:
\begin{subnumcases}{}
    \underset{\M{\Delta}\in \zz{T}_{\M{S}}S_{\M{\Xi}_{\snrc,\V{\alpha}}^2}^{(m,T)},\|\M{\Delta}\|=1}{\max}\left\|\two_{\M{S}}(\M{\Delta},\M{\Delta})\right\|=\sqrt{\frac{M}{T}}\snrc^{\alpha_m-0.5}\label{appen:eq:theo1}\\
    \rho_{\perp}\left(S_{\M{\Xi}_{\snrc,\V{\alpha}}^2}^{(m,T)}\right)^{-1}{\leq}\sqrt{\frac{M}{T}}\snrc^{\alpha_m-0.5}\label{appen:eq:theo2}\\
    \rho_{\top}\left(S_{\M{\Xi}_{\snrc,\V{\alpha}}^2}^{(m,T)}\right)^{-1}{\leq}\frac{1}{\pi}\sqrt{\frac{M}{T}}\snrc^{\alpha_m-0.5}.\label{appen:eq:theo3}
\end{subnumcases}

\subsubsection{Proof of \eqref{appen:eq:theo1}}\label{appen:corollary:capacityexpo:a}

Since $S_{\M{\Xi}_{\snrc,\V{\alpha}}^2}^{(m,T)}$ is a $U(T)$-homogeneous space, we may consider its second fundamental form at arbitrary $\M{S}\in S_{\M{\Xi}_{\snrc,\V{\alpha}}^2}^{(m,T)}$. By differentiating the manifold definition $\M{X}\M{X}\ermtrans=\M{\Xi}_{\snrc,\V{\alpha}}^2$, the tangent space $\zz{T}_{\M{S}}S_{\M{\Xi}_{\snrc,\V{\alpha}}^2}^{(m,T)}$ at $\M{S}$ is:
\begin{equation}\label{eq:appen:tangentspace}
    \zz{T}_{\M{S}}S_{\M{\Xi}_{\snrc,\V{\alpha}}^2}^{(m,T)}=\left\{\M{\Delta}\in\Complex^{m\times T};\M{S}\M{\Delta}\ermtrans+\M{\Delta}\M{S}\ermtrans=\M{0}\right\}.
\end{equation}
The corresponding normal space at $\M{S}$ is:
\begin{equation}\label{eq:appen:normalspace}
    \zz{N}_{\M{S}}S_{\M{\Xi}_{\snrc,\V{\alpha}}^2}^{(m,T)}=\left\{\M{\Gamma}\M{S};\M{\Gamma}=\M{\Gamma}\ermtrans\in\Complex^{m\times m}\right\}.
\end{equation}
which is easy to verify by first left-multiplying $\M{\Gamma}$ on the equation in \eqref{eq:appen:tangentspace} to get their orthogonality, and then counting two subspaces' dimensions.
Without loss of generality, set
\begin{equation}
    \M{S}=\left(\M{\Xi}_{\snrc,\V{\alpha}},\M{0}_{m\times (T-m)}\right).
\end{equation}

To calculate $\two_{\M{S}}(\M{\Delta},\M{\Delta})$, we consider the unit-speed geodesic $\V{\gamma}(t)$ on $S_{\M{\Xi}_{\snrc,\V{\alpha}}^2}^{(m,T)}$ starting at $\V{\gamma}(0)=\M{S}$ with initial velocity $\V{\gamma}'(0)=\M{\Delta}\in\zz{T}_{\M{S}}S_{\M{\Xi}_{\snrc,\V{\alpha}}^2}^{(m,T)}$ with $\|\M{\Delta}\|=\operatorname{tr}(\M{\Delta}\M{\Delta}\ermtrans)=1$. Further differentiating the manifold definition $\M{X}\M{X}\ermtrans=\M{\Xi}_{\snrc,\V{\alpha}}^2$ along $\V{\gamma}(t)$ at $0$ yields:
\begin{equation}\label{eq:appen:secondderitive}
    \M{S}\V{\gamma}''(0)\ermtrans+\V{\gamma}''(0)\M{S}\ermtrans=-2\M{\Delta}\M{\Delta}\ermtrans.
\end{equation}
Since $\V{\gamma}(t)$ is an embedded geodesic, by basic differential geometry, we have $\V{\gamma}''(0)\perp\zz{T}_{\M{S}}S_{\M{\Xi}_{\snrc,\V{\alpha}}^2}^{(m,T)}$, i.e. $\V{\gamma}''(0)\in\zz{N}_{\M{S}}S_{\M{\Xi}_{\snrc,\V{\alpha}}^2}^{(m,T)}$. By \eqref{eq:appen:normalspace}, we re-express $\V{\gamma}''(0)$ as:
\begin{equation}
    \V{\gamma}''(0)=\M{\Gamma}_{\M{\Delta}}\M{S}, \quad\M{\Gamma}_{\M{\Delta}}=\M{\Gamma}_{\M{\Delta}}\ermtrans
\end{equation}
and \eqref{eq:appen:secondderitive} becomes:
\begin{equation}
    \M{S}\M{S}\ermtrans\M{\Gamma}_{\M{\Delta}}\ermtrans+\M{\Gamma}_{\M{\Delta}}\M{S}\M{S}\ermtrans=\M{\Xi}_{\snrc,\V{\alpha}}^2\M{\Gamma}_{\M{\Delta}}+\M{\Gamma}_{\M{\Delta}}\M{\Xi}_{\snrc,\V{\alpha}}^2=-2\M{\Delta}\M{\Delta}\ermtrans.
\end{equation}
Since $\M{\Xi}_{\snrc,\V{\alpha}}$ is a diagonal matrix with positive diagonal entries,  one can directly calculate the Hermitian matrix $\M{\Gamma}_{\M{\Delta}}$ and curvature $\|\V{\gamma}''(0)\|$ along the geodesic as:
\begin{equation}
    \left(\M{\Gamma}_{\M{\Delta}}\right)_{ij}=-\frac{2\left(\M{\Delta}\M{\Delta}\ermtrans\right)_{ij}}{\xi_i^2+\xi_j^2}
\end{equation}

\begin{equation}\label{eq:appen:curineq}
\begin{split}
    \|\V{\gamma}''(0)\|&=\sqrt{\operatorname{tr}\left(\V{\gamma}''(0)\V{\gamma}''(0)\ermtrans\right)}
    =\sqrt{\operatorname{tr}\left(\M{\Gamma}_{\M{\Delta}}\M{\Xi}_{\snrc,\V{\alpha}}^2\M{\Gamma}_{\M{\Delta}}\ermtrans\right)}=\sqrt{\sum_{i,j}\xi_i^2\left|\left(\M{\Gamma}_{\M{\Delta}}\right)_{ij}\right|^2}
    =\sqrt{\frac{1}{2}\sum_{i,j}(\xi_i^2+\xi_j^2)\left|\left(\M{\Gamma}_{\M{\Delta}}\right)_{ij}\right|^2}\\
    &=\sqrt{\sum_{i,j}\frac{2\left|\left(\M{\Delta}\M{\Delta}\ermtrans\right)_{ij}\right|^2}{\xi_i^2+\xi_j^2}}
    \overset{(a)}{\leq}\sqrt{\sum_{i,j}\frac{2\left(\M{\Delta}\M{\Delta}\ermtrans\right)_{ii}\left(\M{\Delta}\M{\Delta}\ermtrans\right)_{jj}}{\xi_i^2+\xi_j^2}}
\end{split}
\end{equation}
where (a) comes from noting that $\M{\Delta}\M{\Delta}\ermtrans$ is positive semi-definite. Denote the diagonal part of $\M{\Delta}\M{\Delta}\ermtrans$ by $x_i\triangleq\left(\M{\Delta}\M{\Delta}\ermtrans\right)_{ii}$, we can construct the following optimization problem for an upper bound of $\|\V{\gamma}''(0)\|$.

\begin{subequations}
\begin{align}
    \mathscr{P}_\zz{a-1}: \ \max\limits_{x_i}\ & {\sum_{i,j}\frac{2x_ix_j}{\xi_i^2+\xi_j^2}}\label{eq:appen:pa1opt}\\
    \zz{s.t.}\ \ \
    &  \sum_i x_i=1,\ \ \ x_i\geq0. \label{eq:appen:pa1cons}
\end{align}
\end{subequations}
Since $\xi_i\geq\xi_m$ for all $i$, the objective in \eqref{eq:appen:pa1opt} satisfies
\begin{equation}
    \sum_{i,j}\frac{2x_ix_j}{\xi_i^2+\xi_j^2}
    \leq\frac{1}{\xi_m^2}\sum_{i,j}x_ix_j
    =\frac{1}{\xi_m^2}.
\end{equation}
The upper bound is attained by setting $x_m=1$.

Combining the solution for $\mathscr{P}_\zz{a-1}$ and \eqref{eq:appen:curineq} yields an upper bound for $\|\V{\gamma}''(0)\|$, i.e.
\begin{equation}\label{eq:appen:curupb}
    \|\V{\gamma}''(0)\|\leq\frac{1}{\xi_m}.
\end{equation}
Furthermore, the upper bound is tight. It can be achieved by choosing the initial velocity
\begin{equation}
    \M{\Delta}_m=\jmath\left(\M{E}_{mm},\M{0}_{m\times(T-m)}\right).
\end{equation}
By the Gauss formula along a curve \cite[Co. 8.3]{Lee:B18}, since $\V{\gamma}(t)$ is a unit-speed geodesic, we have:
\begin{equation}\label{eq:appen:gauss}
    \two_{\M{S}}(\M{\Delta},\M{\Delta})=\V{\gamma}''(0).
\end{equation}
Therefore, we arrive at the desired expression:
\begin{equation}\label{eq:appen:c1}
\begin{split}
       \max_{\M{\Delta}\in \zz{T}_{\M{S}}S_{\M{\Xi}_{\snrc,\V{\alpha}}^2}^{(m,T)},\|\M{\Delta}\|=1} \left\|\two_{\M{S}}(\M{\Delta},\M{\Delta})\right\|&=\sqrt{\frac{M}{T}}\snrc^{\alpha_m-0.5}.
\end{split}
\end{equation}

\subsubsection{Proof of \eqref{appen:eq:theo2}}

Since $S_{\M{\Xi}_{\snrc,\V{\alpha}}^2}^{(m,T)}$ is compact, it admits a uniform tubular neighborhood \cite[Thm. 5.25]{Lee:B18}. We show that its uniform tubular radius is at least $\xi_m$ by explicitly constructing the inverse of the normal-coordinate map. For arbitrary
\begin{equation}
    \M{S}=\M{\Xi}_{\snrc,\V{\alpha}}\M{Q}\in S_{\M{\Xi}_{\snrc,\V{\alpha}}^2}^{(m,T)},\quad
    \M{Q}\in S_{\M{I}_m}^{(m,T)},
\end{equation}
the normal-space characterization \eqref{eq:appen:normalspace} gives the Euclidean normal-coordinate map
\begin{equation}\label{eq:appen:fermi}
    \phi_\perp(\M{Q},\M{\Gamma})
    \triangleq \M{S}+\M{\Gamma}\M{S}
    =(\M{I}+\M{\Gamma})\M{\Xi}_{\snrc,\V{\alpha}}\M{Q},
    \quad \M{\Gamma}=\M{\Gamma}\ermtrans.
\end{equation}
Consider the open normal disk bundle of radius $\xi_m$, i.e., the set of $(\M{Q},\M{\Gamma})$ satisfying
\begin{equation}\label{eq:appen:tubularnbhd}
    \M{Q}\in S_{\M{I}_m}^{(m,T)},\quad
    \M{\Gamma}=\M{\Gamma}\ermtrans,\quad
    \|\M{\Gamma}\M{\Xi}_{\snrc,\V{\alpha}}\M{Q}\|_\zz{F}<\xi_m.
\end{equation}
Since $\M{Q}\M{Q}\ermtrans=\M{I}_m$ and $\M{\Gamma}$ is Hermitian, we have
\begin{align}
    \|\M{\Gamma}\M{\Xi}_{\snrc,\V{\alpha}}\M{Q}\|_\zz{F}^2
    &=\operatorname{tr}(\M{\Gamma}\M{\Xi}_{\snrc,\V{\alpha}}^2\M{\Gamma})
      =\operatorname{tr}(\M{\Xi}_{\snrc,\V{\alpha}}^2\M{\Gamma}^2)\geq \xi_m^2\operatorname{tr}(\M{\Gamma}^2)
      =\xi_m^2\|\M{\Gamma}\|_\zz{F}^2.
\end{align}
Consequently, \eqref{eq:appen:tubularnbhd} implies $\|\M{\Gamma}\|_2\leq\|\M{\Gamma}\|_\zz{F}<1$. Thus, by defining $\M{P}\triangleq\M{I}+\M{\Gamma}$, we have $\M{P}\succ\M{0}$.

Let $\M{X}=\phi_\perp(\M{Q},\M{\Gamma})$. It follows that
\begin{equation}\label{eq:appen:normalxxh}
    \M{X}\M{X}\ermtrans=\M{P}\M{\Xi}_{\snrc,\V{\alpha}}^2\M{P}.
\end{equation}
Multiplying \eqref{eq:appen:normalxxh} by $\M{\Xi}_{\snrc,\V{\alpha}}$ on both sides yields
\begin{equation}
    \M{\Xi}_{\snrc,\V{\alpha}}\M{X}\M{X}\ermtrans\M{\Xi}_{\snrc,\V{\alpha}}
    =(\M{\Xi}_{\snrc,\V{\alpha}}\M{P}\M{\Xi}_{\snrc,\V{\alpha}})^2.
\end{equation}
Since $\M{\Xi}_{\snrc,\V{\alpha}}\M{P}\M{\Xi}_{\snrc,\V{\alpha}}\succ\M{0}$, it is the unique positive-definite square root of $\M{\Xi}_{\snrc,\V{\alpha}}\M{X}\M{X}\ermtrans\M{\Xi}_{\snrc,\V{\alpha}}$. Therefore, $\M{P}$ and $\M{Q}$ can be recovered uniquely from $\M{X}$ as
\begin{subequations}\label{eq:appen:normalinverse}
\begin{align}
    \M{P}(\M{X})
    &=\M{\Xi}_{\snrc,\V{\alpha}}^{-1}
    (\M{\Xi}_{\snrc,\V{\alpha}}\M{X}\M{X}\ermtrans\M{\Xi}_{\snrc,\V{\alpha}})^{1/2}
    \M{\Xi}_{\snrc,\V{\alpha}}^{-1},\\
    \M{Q}(\M{X})
    &=\M{\Xi}_{\snrc,\V{\alpha}}^{-1}\M{P}(\M{X})^{-1}\M{X}.
\end{align}
\end{subequations}

Conversely, for any full-row-rank $\M{X}$ satisfying
\begin{equation}
    \|(\M{P}(\M{X})-\M{I})\M{\Xi}_{\snrc,\V{\alpha}}\|_\zz{F}<\xi_m,
\end{equation}
\eqref{eq:appen:normalinverse} yields a unique pair $(\M{Q},\M{\Gamma})$ satisfying \eqref{eq:appen:tubularnbhd} and $\M{X}=\phi_\perp(\M{Q},\M{\Gamma})$. Therefore, the image of the disk bundle is open. The positive-definite square-root map is smooth on the positive-definite cone, so \eqref{eq:appen:normalinverse} defines a smooth inverse of $\phi_\perp$ on this image. Hence, $\phi_\perp$ is a diffeomorphism from the normal disk bundle onto a uniform tubular neighborhood of $S_{\M{\Xi}_{\snrc,\V{\alpha}}^2}^{(m,T)}$. It follows that
$\rho_\perp(S_{\M{\Xi}_{\snrc,\V{\alpha}}^2}^{(m,T)})\geq\xi_m$.
Consequently,
\begin{equation}\label{eq:appen:c2}
\begin{split}
    \rho_{\perp}\left(S_{\M{\Xi}_{\snrc,\V{\alpha}}^2}^{(m,T)}\right)^{-1}
    &\leq \frac{1}{\xi_m}
    =\sqrt{\frac{M}{T}}\snrc^{\alpha_m-0.5}.
\end{split}
\end{equation}

\subsubsection{Proof of \eqref{appen:eq:theo3}}

Since $S_{\M{\Xi}_{\snrc,\V{\alpha}}^2}^{(m,T)}$ is compact, we may use the following celebrated result by Klingenberg \cite[Lem. 6.4.7]{Pet:B16}:
\begin{lemma}[Klingenberg]\label{lemma:appen:Klin}
{Let $(M,g)$ be a compact Riemannian manifold whose sectional curvature satisfies $K \le C$ for some constant $C>0$. Then}
\begin{equation}
    \rho_\top(M) \ge \min\left\{\frac{\pi}{\sqrt{C}},\frac{1}{2}L(\V{\gamma}_0)\right\}
\end{equation}
where $L(\V{\gamma}_0)$ is the length of the shortest nonconstant closed geodesic $\V{\gamma}_0$.
\end{lemma}

First, let $\M{\Delta}_1,\M{\Delta}_2\in\zz{T}_{\M{S}}S_{\M{\Xi}_{\snrc,\V{\alpha}}^2}^{(m,T)}$ be orthonormal tangent vectors at $\M{S}\in S_{\M{\Xi}_{\snrc,\V{\alpha}}^2}^{(m,T)}$.
The Gauss equation \cite[Thm. 8.5]{Lee:B18} gives the following bound on the sectional curvature $K(\M{\Delta}_1,\M{\Delta}_2)$:
\begin{align}\label{eq:appen:scurvatureupbound}
K(\M{\Delta}_1,\M{\Delta}_2)
&=g\left(\two_{\M{S}}(\M{\Delta}_1,\M{\Delta}_1),\two_{\M{S}}(\M{\Delta}_2,\M{\Delta}_2)\right)-\left\|\two_{\M{S}}(\M{\Delta}_1,\M{\Delta}_2)\right\|_\zz{F}^2\leq\max_{{\M{\Delta}\in\zz{T}_{\M{S}}S_{\M{\Xi}_{\snrc,\V{\alpha}}^2}^{(m,T)}, \|\M{\Delta}\|=1}}
\left\|\two_{\M{S}}(\M{\Delta},\M{\Delta})\right\|_\zz{F}^2\leq \xi_m^{-2}.
\end{align}

Second, let $\V{\gamma}(s)$ be an arbitrary nonconstant closed unit-speed geodesic in $S_{\M{\Xi}_{\snrc,\V{\alpha}}^2}^{(m,T)}$. Since
\begin{equation}
    \|\V{\gamma}''(s)\|_\zz{F}
    =\|\two_{\V{\gamma}(s)}(\V{\gamma}'(s),\V{\gamma}'(s))\|_\zz{F}
    \leq\frac{1}{\xi_m}.
\end{equation}
Therefore, Fenchel's theorem\cite[Thm. 2.15]{Tap:B16} on curves' total curvature yields
\begin{equation}
    2\pi\leq\int_0^{L(\V{\gamma})}\|\V{\gamma}''(s)\|_\zz{F}\mathrm{d}s
    \leq\frac{L(\V{\gamma})}{\xi_m},
\end{equation}
and hence
    $\frac{1}{2}L(\V{\gamma})\geq {\pi}{\xi_m}$.
Therefore, by Lemma \ref{lemma:appen:Klin}, the injectivity radius satisfies
$\rho_{\top}\left(S_{\M{\Xi}_{\snrc,\V{\alpha}}^2}^{(m,T)}\right)\geq\pi\xi_m.$
Consequently,
\begin{equation}\label{eq:appen:c3}
\begin{split}
    \rho_{\top}\left(S_{\M{\Xi}_{\snrc,\V{\alpha}}^2}^{(m,T)}\right)^{-1}
    &\leq \frac{1}{\pi\xi_m}
    =\frac{1}{\pi}\sqrt{\frac{M}{T}}\snrc^{\alpha_m-0.5}.
\end{split}
\end{equation}

Combining \eqref{appen:eq:theo1}, \eqref{appen:eq:theo2} and \eqref{appen:eq:theo3}, the geometric parameter $c_{\snrc,\V{\alpha}}$ in \eqref{eq:cdefinition} and \eqref{eq:boundedentropy} satisfies
\begin{equation}\label{eq:appen:cineq}
    c_{\snrc,\V{\alpha}}\leq\sqrt{\frac{M}{T}}\snrc^{\alpha_m-0.5}.
\end{equation}
By \eqref{eq:appen:c1}, equality holds in \eqref{eq:appen:cineq}.
Since $\alpha_1\leq\alpha_m<0.5$, we choose $\delta=(0.5-\alpha_m)/(0.5-\alpha_1)\in(0,1]$.
The RHS of \eqref{eq:boundedentropy} is then bounded above by
\begin{equation}\label{eq:appen:rhs1}
    \begin{split}
    &C_1\delta^{-1}\left(1+\sqrt{m}\snrc^{\alpha_m-\alpha_1}\right)^\delta
    \snrc^{2\alpha_m-1}\log^2\snrc\leq C_2\snrc^{2\alpha_m-1+\delta(\alpha_m-\alpha_1)}\log^2\snrc= C_2\snrc^{-(1+\delta)(0.5-\alpha_m)}\log^2\snrc,
    \end{split}
\end{equation}
where $C_1$ and $C_2$ are positive constants independent of $\snrc$ for fixed $\V{\alpha}$.
Since $(1+\delta)(0.5-\alpha_m)>0$, this bound vanishes as $\snrc\to\infty$, proving \eqref{eq:entropyspeed}.

\end{proof}

\subsection{Proof of Corollary \ref{corollary:capacityexpo}}\label{appen:corollary:capacityexpo}
\begin{proof}
To compute $\operatorname{Vol}\left(S_{\M{\Xi}_{\snrc,\V{\alpha}}^2}^{(m,T)}\right)$, consider the following diffeomorphism
\begin{equation}
    \phi: S_{\M{I}_m}^{(m,T)}\to S_{\M{\Xi}_{\snrc,\V{\alpha}}^2}^{(m,T)}, \quad\M{X}\mapsto\M{\Xi}_{\snrc,\V{\alpha}}\M{X}.
\end{equation}
Let $dV_1$ and $dV_2$ denote the induced Euclidean Riemannian volume forms on $S_{\M{I}_m}^{(m,T)}$ and $S_{\M{\Xi}_{\snrc,\V{\alpha}}^2}^{(m,T)}$, respectively, with compatible orientations. Writing $\phi^*dV_2=fdV_1$, where $f$ is the positive volume Jacobian of $\phi$, we have
\begin{align}\label{eq:appen:volumetrans}
    \operatorname{Vol}(S_{\M{\Xi}_{\snrc,\V{\alpha}}^2}^{(m,T)})
    &=\int_{S_{\M{\Xi}_{\snrc,\V{\alpha}}^2}^{(m,T)}}\!dV_2
    =\int_{S_{\M{I}_m}^{(m,T)}}\!\phi^*dV_2=\int_{S_{\M{I}_m}^{(m,T)}}\!fdV_1.
\end{align}
Here, $\phi^*$ denotes the pullback of differential forms. For any $\M{U}\in U(T)$, let $u$ denote right multiplication by $\M{U}$ on either manifold. This action preserves both volume forms,
i.e.
$u^*dV_1=dV_1$ and $u^*dV_2=dV_2$,
and satisfies $\phi\circ u=u\circ\phi$. Therefore, the following equality holds:
\begin{equation}\label{eq:appen:invariance}
    (f\circ u)dV_1=(f\circ u)u^*dV_1=u^*(fdV_1)=u^*(\phi^*dV_2)=(\phi\circ u)^*dV_2=(u\circ\phi)^*dV_2=\phi^*(u^*dV_2)=\phi^*dV_2=fdV_1,
\end{equation}
which gives $f\circ u=f$. Since the right action of $U(T)$ is transitive, $f$ is constant on $S_{\M{I}_m}^{(m,T)}$.

Since $f$ is constant, we evaluate it at
\begin{equation}
    \M{E}_m\triangleq\left(\M{I}_m,\M{0}_{m\times (T-m)}\right), \quad \phi(\M{E}_m)=\left(\M{\Xi}_{\snrc,\V{\alpha}},\M{0}_{m\times (T-m)}\right).
\end{equation}
We construct orthonormal bases for the tangent spaces \eqref{eq:appen:tangentspace} at these two points. The following matrices form an orthonormal basis for $\zz{T}_{\M{E}_m}S_{\M{I}_m}^{(m,T)}$:
\begin{subnumcases}{\label{eq:appen:orthonormalframe}}
    \M{V}_{1,ij}=\left(\frac{1}{\sqrt{2}}(\M{E}_{ij}-\M{E}_{ji}),\M{0}_{m\times (T-m)}\right),\quad i<j\\
    \M{V}_{2,ij}=\jmath\left(\frac{1}{\sqrt{2}}(\M{E}_{ij}+\M{E}_{ji}),\M{0}_{m\times (T-m)}\right),\quad i<j\\
    \M{V}_{3,i}=\jmath\left(\M{E}_{ii},\M{0}_{m\times (T-m)}\right),\\
    \M{V}_{4,ij}=\left(\M{0}_{m\times m},\M{E}_{ij}\right),\\
    \M{V}_{5,ij}=\jmath\left(\M{0}_{m\times m},\M{E}_{ij}\right),
\end{subnumcases}
where $\M{E}_{ij}$ denotes the matrix with $1$ in position $(i,j)$ and zeros elsewhere.
The index ranges are $1\leq i<j\leq m$ for the first two families, $1\leq i\leq m$ for the third, and $1\leq i\leq m$, $1\leq j\leq T-m$ for the last two. We denote the full ordered collection by $\M{V}_{1:5}$. With the same index ranges, an orthonormal basis for $\zz{T}_{\phi(\M{E}_m)}S_{\M{\Xi}_{\snrc,\V{\alpha}}^2}^{(m,T)}$ is
\begin{subnumcases}{\label{eq:appen:orthonormalframenew}}
    \M{W}_{1,ij}=\left(\frac{\xi_i\M{E}_{ij}-\xi_j\M{E}_{ji}}{\sqrt{\xi_i^2+\xi_j^2}},\M{0}_{m\times (T-m)}\right),\quad i<j\\
    \M{W}_{2,ij}=\jmath\left(\frac{\xi_i\M{E}_{ij}+\xi_j\M{E}_{ji}}{\sqrt{\xi_i^2+\xi_j^2}},\M{0}_{m\times (T-m)}\right),\quad i<j\\
    \M{W}_{3,i}=\jmath\left(\M{E}_{ii},\M{0}_{m\times (T-m)}\right)\\
    \M{W}_{4,ij}=\left(\M{0}_{m\times m},\M{E}_{ij}\right)\\
    \M{W}_{5,ij}=\jmath\left(\M{0}_{m\times m},\M{E}_{ij}\right).
\end{subnumcases}
We denote this collection by $\M{W}_{1:5}$. The differential $\phi_*$ acts on these basis vectors as
\begin{subequations}
\begin{align}
    \phi_*(\M{V}_{1,2,ij})&=\M{\Xi}_{\snrc,\V{\alpha}}\M{V}_{1,2,ij}=\sqrt{\frac{\xi_i^2+\xi_j^2}{2}}\M{W}_{1,2,ij},\\
    \phi_*(\M{V}_{3,i})&=\M{\Xi}_{\snrc,\V{\alpha}}\M{V}_{3,i}=\xi_i\M{W}_{3,i},\\
    \phi_*(\M{V}_{4,5,ij})&=\M{\Xi}_{\snrc,\V{\alpha}}\M{V}_{4,5,ij}=\xi_i\M{W}_{4,5,ij}.
\end{align}
\end{subequations}
By multilinearity of the volume form, these relations give:
\begin{equation}\label{eq:appen:fcalculation}
    f=fdV_1(\M{V}_{1:5})=\phi^*dV_2(\M{V}_{1:5})=dV_2\left(\phi_*(\M{V}_{1:5})\right)=2^{-\frac{m(m-1)}{2}}\prod_{i<j}(\xi_i^2+\xi_j^2)\prod_i\xi_i^{2T-2m+1}.
\end{equation}
In \eqref{eq:appen:fcalculation}, each pair $i<j$ contributes two factors of $\sqrt{(\xi_i^2+\xi_j^2)/2}$, and each row $i$ contributes $2(T-m)+1$ factors of $\xi_i$. Substituting this constant Jacobian $f$ into \eqref{eq:appen:volumetrans} yields
\begin{equation}\label{eq:appen:volume}
    \begin{split}
    \operatorname{Vol}&\left(S_{\M{\Xi}_{\snrc,\V{\alpha}}^2}^{(m,T)}\right)=2^{-\frac{m(m-1)}{2}}\prod_{i<j}(\xi_i^2+\xi_j^2)\prod_i\xi_i^{2T-2m+1}\operatorname{Vol}(S_{\M{I}_m}^{(m,T)}),
    \end{split}
\end{equation}
where$\operatorname{Vol}(S_{\M{I}_m}^{(m,T)})=2^{\frac{m(m-1)}{2}}\prod_{i=T-m+1}^{T}\frac{2\pi^i}{(i-1)!}$
is the induced Euclidean volume of the standard complex Stiefel manifold \cite[Thm.~1]{PitWeiTir:J18}.
Recall that $\xi_i=\sqrt{\frac{T}{M}} \snrc^{0.5-\alpha_i}$ with $\xi_i\geq\xi_j$ for $i<j$, we have $\xi_i^2\leq\xi_i^2+\xi_j^2\leq2\xi_i^2$. Therefore,
\begin{equation}
 \operatorname{Vol}(S_{\M{\Xi}_{\snrc,\V{\alpha}}^2}^{(m,T)})
 \doteq\snrc^{g(\V{\alpha})}.
\end{equation}
Combining this volume growth rate with Proposition~\ref{prop:onehalf} and Proposition~\ref{proposition:asympent} completes the proof.
\end{proof}

\subsection{Proof of Lemma \ref{lemma:singularvalue}}\label{appen:lemma:singularvalue}
\begin{proof}
Recall the eigendecomposition $\M{R}_0=\M{U}\ermtrans\M{\Lambda}\M{U}
    =\M{U}_{+}\ermtrans\M{\Lambda}_+\M{U}_{+}$ in \eqref{eq:r0evd} where $\M{\Lambda}_{+}=\operatorname{diag}(\lambda_1,\cdots, \lambda_{\kappa_0})$ contains the positive eigenvalues of $\M{R}_0$. Unitary invariance of the white complex Gaussian channel $\hc$ gives
\begin{align}\label{eq:appen:wishartrepresentation}
    \hc\M{R}_0\hc\ermtrans
    &\overset{\zz{d}}{=}
    \RM{H}_\zz{c+}\M{\Lambda}_{+}\RM{H}_\zz{c+}\ermtrans
    =\RM{B}\RM{B}\ermtrans,
    \quad
    \RM{B}\triangleq\RM{H}_\zz{c+}\M{\Lambda}_{+}^{1/2},
    \quad
    \RM{B}\ermtrans\RM{B}
    \sim\mathcal W_{\kappa_0}(\nc,\M{\Lambda}_{+}),
\end{align}
where $\RM{H}_\zz{c+}\in\Complex^{\nc\times\kappa_0}$ denotes the first $\kappa_0$ columns of $\hc$ and $\mathcal W_{\kappa_0}(\nc,\M{\Lambda}_{+})$ denotes the central complex Wishart distribution with $\nc$ degrees of freedom and covariance $\M{\Lambda}_{+}$\cite{Tul:B04}. The
$q=\min(\nc,\kappa_0)$ positive eigenvalues
of the Wishart matrix $\RM{B}\ermtrans\RM{B}$
coincide with those of $\RM{B}\RM{B}\ermtrans$. In accordance with \eqref{eq:svd}, we denote these eigenvalues' realizations by
\begin{equation}\label{eq:appen:eigenvalueexponents}
    a_i\triangleq\sigma_i^2=\snrc^{-2\alpha_i},
    \qquad i=1,\cdots,q
\end{equation}
with $a_1\geq\cdots\geq a_q>0$.

To facilitate our analysis, we adopt a change-of-measure\cite{DieWar:J09} approach by considering a reference case when $\M{\Lambda}_{+}=\M{I}_{\kappa_0}$. In this reference case, the ordered eigenvalue density is \cite[Thm.~2.17]{Tul:B04}
\begin{equation}\label{eq:appen:whiteeigendensity}
    p_0(\V{a})=
    \frac{e^{-\sum_{i=1}^q a_i}}{K_{\nc,\kappa_0}}
    \prod_{i=1}^q a_i^{|\nc-\kappa_0|}
    \prod_{i<j}(a_i-a_j)^2,
\end{equation}
where $K_{\nc,\kappa_0}>0$ is the normalizing constant.

Let $g_0(\M{B})$ denote the reference random matrix densities of $\RM{B}$ with $\M{\Lambda}_{+}=\M{I}_{\kappa_0}$, and $g_{\M{\Lambda}}(\M{B})$ denote the actual densities of $\RM{B}$ with general $\M{\Lambda}_{+}\succ0$. Their ratio at $\M{B}$ is
\begin{equation}\label{eq:appen:gaussiandensityratio}
    \frac{g_{\M{\Lambda}}(\M{B})}{g_0(\M{B})}
    =
    \frac{\exp\!\left(-\operatorname{tr}\!\left[
    (\M{\Lambda}_{+}^{-1}-\M{I}_{\kappa_0})
    \M{B}\ermtrans\M{B}\right]\right)}
    {\det(\M{\Lambda}_{+})^{\nc}}.
\end{equation}
The corresponding eigenvalue density $p_{\RV{a}}(\V{a})$ under $\M{\Lambda}_{+}$ changes by the conditional average of this ratio, i.e.
\begin{equation}\label{eq:appen:eigenvaluereweight}
    p_{\RV{a}}(\V{a})=
    p_0(\V{a})
    \Expect_0\!\left[
    \left.\frac{g_{\M{\Lambda}}(\RM{B})}{g_0(\RM{B})}
    \right|\RV{a}=\V{a}\right],
\end{equation}
where $\Expect_0$ is under the reference distribution with $\M{\Lambda}_+=\M{I}_{\kappa_0}$.
Indeed, for any measurable set $\mathcal D$, a change of measure and conditioning on $\RV{a}$ give
\begin{align}
    \int_{\mathcal D}p_{\RV{a}}(\V{a})d\V{a}
    &=\Expect_0\!\left[\mathbf{1}_{\{\RV{a}\in\mathcal D\}}
    \frac{g_{\M{\Lambda}}(\RM{B})}{g_0(\RM{B})}\right]=\int_{\mathcal D}p_0(\V{a})
    \Expect_0\!\left[\left.\frac{g_{\M{\Lambda}}(\RM{B})}{g_0(\RM{B})}
    \right|\RV{a}=\V{a}\right]\zz{d}\V{a},
\end{align}
which implies \eqref{eq:appen:eigenvaluereweight}.

To evaluate the expectation $\Expect_0\!\left[
    \left.\frac{g_{\M{\Lambda}}(\RM{B})}{g_0(\RM{B})}
    \right|\RV{a}=\V{a}\right]$ in \eqref{eq:appen:eigenvaluereweight}, set
\begin{equation}
    \M{D}_{\V{a}}=\operatorname{diag}(a_1,\cdots,a_q,0,\cdots,0)
    \in\Real^{\kappa_0\times\kappa_0}.
\end{equation}
Note that in the reference case where $\M{\Lambda}_+=\M{I}_{\kappa_0}$, conditional on $\V{a}$, the Gram matrix $\RM{B}\ermtrans\RM{B}$ is distributed as
$\RM{V}\M{D}_{\V{a}}\RM{V}\ermtrans$, where $\RM{V}\sim\mathcal{P}_\zz{H}$ on $U(\kappa_0)$.
Substituting \eqref{eq:appen:whiteeigendensity} and \eqref{eq:appen:gaussiandensityratio} into \eqref{eq:appen:eigenvaluereweight} gives the exact density
\begin{align}
    p_{\RV{a}}(\V{a})
    =C_{\M{\Lambda},\nc,\kappa_0}
    \prod_{i=1}^q a_i^{|\nc-\kappa_0|}
    \prod_{i<j}(a_i-a_j)^2F(\V{a})
    \label{eq:appen:radialeigendensity}
\end{align}
with
\begin{align}
        F(\V{a})
    &\triangleq
    \Expect_{\RM{V}}\exp\!\left(
    -\operatorname{tr}\!\left[
    \M{\Lambda}_{+}^{-1}
    \RM{V}\M{D}_{\V{a}}\RM{V}\ermtrans
    \right]\right),\label{eq:appen:Qdef}\\
    C_{\M{\Lambda},\nc,\kappa_0}
    &\triangleq
    \frac{\det(\M{\Lambda}_{+})^{-\nc}}{K_{\nc,\kappa_0}}.\label{eq:appen:unitaryaverage}
\end{align}
Since $\lambda_1^{-1}\M{I}_{\kappa_0}\preceq
\M{\Lambda}_{+}^{-1}\preceq\lambda_{\kappa_0}^{-1}\M{I}_{\kappa_0}$, we have
\begin{align}
    e^{-\sum_i a_i/\lambda_{\kappa_0}}
    \leq F(\V{a})
    &\leq e^{-\sum_i a_i/\lambda_1},
    \label{eq:appen:unitaryaveragebounds}\\
    0
    \leq1-F(\V{a})
    &\leq\lambda_{\kappa_0}^{-1}\sum_i a_i,
    \label{eq:appen:unitaryaverageerror}
\end{align}
where \eqref{eq:appen:unitaryaverageerror} uses $1-e^{-u}\leq u$ for $u\geq0$.

Finally, we change variables from the eigenvalues $\V{a}$ to the singular-value exponents $\V{\alpha}$ via \eqref{eq:appen:eigenvalueexponents}. The corresponding absolute Jacobian determinant is
\begin{equation}\label{eq:appen:exponentjacobian}
    \left|\det\frac{\partial\V{a}}{\partial\V{\alpha}}\right|
    =(2\log\snrc)^q\prod_{i=1}^q a_i.
\end{equation}
Using $\mathcal I(\V{\alpha})$ from \eqref{eq:haardensitycost}, we obtain that
\begin{align}
    p_{\RV{\alpha}}(\V{\alpha})
    =&
    C_{\M{\Lambda},\nc,\kappa_0}(2\log\snrc)^q
    \snrc^{-\mathcal I(\V{\alpha})}\prod_{i<j}(1-\snrc^{-2(\alpha_j-\alpha_i)})^2  F(\snrc^{-2\alpha_1},\cdots,\snrc^{-2\alpha_q}).
    \label{eq:appen:exactexponentdensity}
\end{align}
The non-asymptotic upper bound \eqref{eq:boundedpalpha} follows directly from \eqref{eq:appen:exactexponentdensity} and \eqref{eq:appen:unitaryaveragebounds}.

As $\snrc\to\infty$, fix $0<\alpha_1<\cdots<\alpha_q$ and define
\begin{equation}\label{eq:appen:pointwisebeta}
    \beta(\V{\alpha})\triangleq
    \min\left\{\alpha_1,\min_{1\leq i<q}(\alpha_{i+1}-\alpha_i)\right\}>0.
\end{equation}
Utilizing \eqref{eq:appen:unitaryaverageerror}, it follows that
\begin{equation}
    p_{\RV{\alpha}}(\V{\alpha})
    =
    C_{\M{\Lambda},\nc,\kappa_0}(2\log\snrc)^q
    \snrc^{-\mathcal I(\V{\alpha})}
    \left[1+O\!\left(\snrc^{-2\beta(\V{\alpha})}\right)\right].
    \label{eq:appen:pointwisedensity}
\end{equation}
The constant and logarithmic prefactor have zero SNR exponent contribution, thus proving the $\alpha_1>0$ case of \eqref{eq:alphadistributionasymp}.

For the case of $\alpha_1<0$, \eqref{eq:boundedpalpha} gives
\begin{align}
    p_{\RV{\alpha}}(\V{\alpha})
    &\leq C_{\M{\Lambda},\nc,\kappa_0}(2\log\snrc)^q
    \snrc^{-\mathcal I(\V{\alpha})}
    \exp\left(-\frac{\snrc^{-2\alpha_1}}{\lambda_1}\right).
    \label{eq:appen:negativeexponentdensity}
\end{align}
The exponential decay dominates the polynomial and logarithmic prefactors, so $p_{\RV{\alpha}}(\V{\alpha})$ decays super-polynomially in $\snrc$.
This proves the $\alpha_1<0$ case of \eqref{eq:alphadistributionasymp}.
\end{proof}

\subsection{Proof of Theorem \ref{theo:converse}}\label{appen:theo:converse}
\begin{proof}
To prove \eqref{eq:outageanddout}, we begin with the probability upper bound $P_\zz{out}(r\log\snrc)\overset{.}{\leq}\snrc^{-d^\zz{out}_\zz{\kappa_0}(r)}$ by fixing $L>0$ independently of $\snrc$ and defining the compact set
\begin{equation}\label{eq:appen:outagecompact}
    \mathcal K_L\triangleq
    \{\V{\alpha}:0\leq\alpha_1\leq\cdots\leq\alpha_q\leq L\}.
\end{equation}
 Since $\mathcal K_L\subseteq\overline{\mathcal A^+}$ and $\partial\mathcal A^+$ has probability zero,
 $P_\zz{out}(r\log\snrc)$ can be decomposed into the following three terms
\begin{equation}\label{eq:appen:outagethreeparts}
    P_\zz{out}
    =\Prob({\mathcal{A}_{\snrc}^\zz{o}})
    =\Prob(\mathcal{A}_{\snrc}^\zz{o}\cap\mathcal A^+\setminus\mathcal K_L)
    +\Prob(\mathcal{A}_{\snrc}^\zz{o}\cap\mathcal K_L)
    +\Prob(\mathcal{A}_{\snrc}^\zz{o}\setminus\mathcal A^+)
    .
\end{equation}
We bound these three terms respectively. For the first term in \eqref{eq:appen:outagethreeparts}, note that
\begin{equation}
    \Prob(\mathcal{A}_{\snrc}^\zz{o}\cap\mathcal A^+\setminus\mathcal K_L)\leq \Prob(\mathcal A^+\setminus\mathcal K_L)\overset{.}{\leq}\snrc^{-2(|\nc-\kappa_0|+1)L}
\end{equation}
The last inequality follows by integrating \eqref{eq:boundedpalpha} over $\mathcal A^+\setminus\mathcal K_L$.
Thus, choosing a sufficiently large fixed $L$ makes this term decay faster than any prescribed polynomial order.

For the second term in \eqref{eq:appen:outagethreeparts}, note that since $\mathcal{K}_L$ is compact, we may choose a uniform coordinate grid of spacing $L/n$ on $\mathcal K_L$ with finite grid points, and let $\V{\alpha}^{-}\leq\V{\alpha}\leq\V{\alpha}^{+}$ be the coordinatewise lower and upper grid points. Given $\epsilon>0$, Lipschitz continuity of $g$ allows $n$ to be chosen so that $|g(\V{\alpha}^{\pm})-g(\V{\alpha})|<\epsilon/2$ throughout $\mathcal K_L$.
As mutual information $I_{\V{\alpha}}(\RM{W};\RM{C}+\RM{Z}_{\zz c})$ is coordinatewise nonincreasing in $\V{\alpha}$, its finite-SNR values at $\V{\alpha}^{+}$ and $\V{\alpha}^{-}$ give lower and upper bounds, respectively. By \eqref{eq:asympmi} in Corollary \ref{corollary:capacityexpo}, the mutual-information exponent error is less than $\epsilon/2$ at all finitely many grid points for sufficiently large $\snrc$. Hence,
\begin{equation}\label{eq:appen:uniformmi}
    \sup_{\V{\alpha}\in\mathcal K_L}
    \left|
    \frac{I_{\V{\alpha}}(\RM{W};\RM{C}+\RM{Z}_{\zz c})}
    {\log\snrc}
    -g(\V{\alpha})
    \right|\leq\epsilon
\end{equation}
Thus, ${I_{\V{\alpha}}(\RM{W};\RM{C}+\RM{Z}_{\zz c})}/{\log\snrc}\to g(\V{\alpha})$ uniformly on $\mathcal K_L$.
Together with the $p_{\RV{\alpha}}(\V{\alpha})$ upper bound in \eqref{eq:boundedpalpha}, this uniform convergence bounds the second term by an integral over the fixed, slightly enlarged outage region $\{g(\V{\alpha})<T(r+\epsilon')\}\cap\mathcal K_L$. Applying Laplace's principle \cite{Dem:B09} to this integral then yields
\begin{equation}
    \Prob(\mathcal{A}_{\snrc}^\zz{o}\cap\mathcal K_L)\overset{.}{\leq}
    \snrc^{\underset{\V{\alpha}\in\{g(\V{\alpha})<T(r+\epsilon')\} \cap \mathcal{A}^+}{-\inf}\mathcal I(\V{\alpha})}
    {=}\snrc^{-d_{\kappa_0}^\zz{out}(r+\epsilon')}
\end{equation}
for any fixed, arbitrarily small $\epsilon'>0$ and sufficiently large $L$.

For the last term in \eqref{eq:appen:outagethreeparts}, ignoring null boundary sets, fix $\delta>0$ and split the negative region at $\alpha_1=-\delta$, namely splitting ${\mathcal{A}_{\snrc}^\zz{o}}\setminus\mathcal{A}^+ $ as $\{\alpha_1<-\delta\}\cap {\mathcal{A}_{\snrc}^\zz{o}}$ and $\{-\delta\leq\alpha_1\leq0\}\cap {\mathcal{A}_{\snrc}^\zz{o}}$. Integrating \eqref{eq:boundedpalpha} over $\alpha_1<-\delta$ gives a super-polynomial decay speed $\Prob(\{\alpha_1<-\delta\}\cap {\mathcal{A}_{\snrc}^\zz{o}})\leq C_0\exp[-\snrc^{2\delta}/(2\lambda_1)]$ with constant $C_0$.
On $\{-\delta\leq\alpha_1\leq0\}\cap {\mathcal{A}_{\snrc}^\zz{o}}$, set $\V{\beta}=\V{\alpha}+\delta\V{1}\in\overline{\mathcal A^+}$. By the monotonicity of $I_{\V{\alpha}}(\RM{W};\RM{C}+\RM{Z}_{\zz c})$, $\V{\alpha}\in\mathcal{A}_{\snrc}^\zz{o}$ implies $\V{\beta}\in\mathcal{A}_{\snrc}^\zz{o}$, thus
\begin{align}
    &\Prob(\mathcal{A}_{\snrc}^\zz{o}\cap\{-\delta\leq\alpha_1<0\})
    \leq\int_{\mathcal{A}_{\snrc}^\zz{o}\cap\mathcal A^+}
    p_{\RV{\alpha}}(\V{\beta}-\delta\V{1})\zz{d}\V{\beta}\leq C_{\M{\Lambda},\nc,\kappa_0}(2\log\snrc)^q\snrc^{2\nc\kappa_0\delta}
    \int_{\mathcal{A}_{\snrc}^\zz{o}\cap\mathcal A^+}
    \snrc^{-\mathcal I(\V{\beta})}\zz{d}\V{\beta},
    \label{eq:appen:negativeoutageshift}
\end{align}
Applying the preceding compact-region and tail estimates to this integral, with a large enough $L$, we have
\begin{equation}\label{eq:appen:negativeoutageexponent}
    \Prob(\mathcal{A}_{\snrc}^\zz{o}\setminus\mathcal A^+)
    \overset{.}{\leq} \snrc^{-d_{\kappa_0}^\zz{out}(r+\epsilon')+2\nc\kappa_0\delta}
\end{equation}
with arbitrarily small $\epsilon',\delta>0$. Combining the three terms in \eqref{eq:appen:outagethreeparts} establishes the desired probability upper bound $P_\zz{out}(r\log\snrc)\overset{.}{\leq}\snrc^{-d^\zz{out}_\zz{\kappa_0}(r)}$.

For the probability lower bound $P_\zz{out}(r\log\snrc)\overset{.}{\geq}\snrc^{-d^\zz{out}_\zz{\kappa_0}(r)}$, fix an arbitrarily small $\epsilon'>0$.
Writing $\operatorname{int}(\mathcal A)$ for the interior of $\mathcal A$, we choose a closed ball $\mathcal B\subset\operatorname{int}(\mathcal A^+\cap\mathcal A^\zz{o})\cap\mathcal K_L$ of positive radius such that $\sup_{\V{\alpha}\in\mathcal B}\mathcal I(\V{\alpha})<\underset{\V{\alpha}\in\mathcal{A}^{\zz{o}}\cap \mathcal{A}^+}{\inf}\mathcal I(\V{\alpha})+\epsilon'=d_{\kappa_0}^\zz{out}(r)+\epsilon'$, taking $L>0.5$. Since $\alpha_1$ and all $|\alpha_{i+1}-\alpha_i|$ are bounded away from 0 on $\mathcal B$ by a small ball radius, the density exponent converges to $\mathcal I(\V{\alpha})$ uniformly on $\mathcal B$ by \eqref{eq:appen:pointwisedensity}. Also, \eqref{eq:appen:uniformmi} ensures $\mathcal B\subset\mathcal{A}_{\snrc}^\zz{o}$ for sufficiently large $\snrc$. Applying Laplace's principle to the integral over $\mathcal B$ gives
\begin{equation}\label{eq:appen:outagelowerball}
    P_\zz{out}\geq\Prob(\RV{\alpha}\in\mathcal B)
    \overset{.}{\geq}
    \snrc^{-\underset{\V{\alpha}\in\mathcal{A}^{\zz{o}}\cap \mathcal{A}^+}{\inf}\mathcal I(\V{\alpha})-\epsilon'}
    =\snrc^{-d_{\kappa_0}^\zz{out}(r)-\epsilon'}.
\end{equation}
Letting $\epsilon'\downarrow0$ and combining this with the probability upper bound proves \eqref{eq:outageanddout}, the exact outage probability exponent.
The preceding proof also yields \eqref{eq:pouteqeq}, which illustrates why a fixed outage region suffices to characterize the probability exponent.

To find $d^{\zz{out}}_{\kappa_0}(r)$ is to find the solution for the following optimization problem:
\begin{subequations}
\begin{align}
    \mathscr{P}_\zz{a-2}: \ \min\limits_{\V{\alpha}}\ &\mathcal I(\V{\alpha})= 2\left(\sum_{i=1}^{q}(\nc+\kappa_0+1-2i)\alpha_i\right)\label{eq:appen:pa3opt}\\
    \zz{s.t.}\ \ \
    &  \sum_{i=1}^{q}(2T+1-2i)(0.5-\alpha_i)^+\leq Tr\\ \label{eq:appen:pa3cons}
    & 0\leq\alpha_1\leq\alpha_2\leq\cdots\leq\alpha_{q}
\end{align}
\end{subequations}
since replacing any $\alpha_i>0.5$ by $0.5$ leaves the rate unchanged and decreases $\mathcal I(\V{\alpha})$. The infimum can therefore be evaluated on $0\leq\alpha_1\leq\cdots\leq\alpha_q\leq0.5$. Set $x_i=0.5-\alpha_i$, $c_i=\nc+\kappa_0+1-2i$, and $w_i=2T+1-2i$. The problem becomes
\begin{subequations}
\begin{align}
    \mathscr{P}_\zz{a-3}: \ \min\limits_{\V{x}}\ &D(\V{x})=\nc\kappa_0-2\sum_{i=1}^q c_i x_i,
    \label{eq:appen:costx}\\
    \zz{s.t.}\ \ \
    &L(\V{x})=\frac1T\sum_{i=1}^q w_i x_i\leq r,
    \label{eq:appen:ratex}\\
    &0.5\geq x_1\geq\cdots\geq x_q\geq0
\end{align}
\end{subequations}
the vertices of the simplex $0.5\geq x_1\geq\cdots\geq x_q\geq0$ are
\begin{equation}\label{eq:appen:simplexvertices}
    \V{v}^{(k)}
    =(\underbrace{0.5,\cdots,0.5}_{k},0,\cdots,0),
    \quad k=0,\cdots,q.
\end{equation}
Since $L$ and $D$ are affine, their joint image is the convex hull of the points $\{(r_k,d_k)\}_{k=0}^q=\{(L(\V{v}^{(k)}),D(\V{v}^{(k)}))\}_{k=0}^q$ in \eqref{eq:newdmt}.
For $r\geq q(1-q/2T)=r_q=L(\V{v}^{(q)})$, $\V{v}^{(q)}$ is feasible and yields zero diversity. For $r<q(1-q/2T)$, the rate constraint must be active at optimality, since any slack would allow us to decrease $D$ by moving toward $\V{v}^{(q)}$. Hence, the minimum is given by the lower convex envelope of these points.

As $r_k$ is strictly increasing, the consecutive slopes are
\begin{equation}\label{eq:appen:outageslopes}
    s_k=\frac{d_{k+1}-d_k}{r_{k+1}-r_k}
    =-T\frac{\nc+\kappa_0-2k-1}{T-k-0.5},
\end{equation}
for $k=0,\cdots,q-1$, and, for $k=0,\cdots,q-2$,
\begin{equation}\label{eq:appen:slopedifference}
    s_{k+1}-s_k
    =\frac{T(2T-\nc-\kappa_0)}
    {(T-k-0.5)(T-k-1.5)}.
\end{equation}
The denominator is positive, thus when $2T>\nc+\kappa_0$, the slopes are increasing and the lower envelope joins consecutive vertices. When $2T\leq\nc+\kappa_0$, the slopes are nonincreasing, yielding \eqref{eq:newdmtchord}.

Finally, the converse bound for the sensing-constrained \ac{dmt} in \eqref{eq:newdmtupbound} follows from the same argument as in \cite[Lem.~5]{ZheTse:J03}. For completeness, we briefly outline the proof in our setting.
Consider any sensing-constrained scheme with multiplexing gain $r>0$, i.e., $\liminf_{\snrc\to\infty}R(\snrc)/\log\snrc=r$.
For each channel realization $\hcnb$, Fano's inequality and Proposition~\ref{prop:maxmutual} give, for sufficiently large $\snrc$,
\begin{align}
    \Prob(\zz{error}\mid\hcnb)
    \geq 1-\frac{I_{\V{\alpha}}(\RM{W};\RM{C}+\RM{Z}_\zz{c})+1}{TR(\snrc)}.
    \label{eq:appen:fanoconditional}
\end{align}
Fix $0<r'< r$.
Integrating the bound in \eqref{eq:appen:fanoconditional} over the outage event at rate $r'\log\snrc$ yields
\begin{equation}\label{eq:appen:fanooutage}
    P_\zz{e}(\snrc)
    \geq \left(1-\frac{Tr'\log\snrc+1}{TR(\snrc)}\right)^+
    P_\zz{out}(r'\log\snrc).
\end{equation}
The prefactor in \eqref{eq:appen:fanooutage} has a limit inferior of  $1-r'/r>0$. Thus, applying \eqref{eq:outageanddout} and letting $r'\uparrow r$ yields $P_\zz{e}(\snrc)\overset{.}{\geq}\snrc^{-d_{\kappa_0}^{\zz{out}}(r)}$ for $r>0$.
For $r=0$, consider the fading event $\mathcal F=\{\|\hc\M{U}_+\ermtrans\|_\zz{F}^2\leq\snrc^{-1}\}$, for which $\Prob(\mathcal F)\doteq\snrc^{-\nc\kappa_0}$.
On $\mathcal F$, every codeword satisfies $\|\hcnb\M{X}\|_\zz{F}^2\leq T\lambda_1/\snrc$, so the received signal power remains bounded as $\snrc\to\infty$. Thus, the conditional error probability is bounded away from zero, yielding $P_\zz{e}(\snrc)\overset{.}{\geq}\snrc^{-\nc\kappa_0}=\snrc^{-d_{\kappa_0}^{\zz{out}}(0)}$.
Therefore, we have $P_\zz{e}(\snrc)\overset{.}{\geq}\snrc^{-d_{\kappa_0}^{\zz{out}}(r)}$ for $r\geq 0$ and $d^*_{\M{R}_0}(r)\leq d_{\kappa_0}^{\zz{out}}(r)$ follows naturally.
\end{proof}

\section{Proof of Results in Section~\ref{sec:haarach}}
\subsection{Proof of Lemma \ref{lemma:pep}}\label{appen:haarlaplace}
\begin{proof}
Let $d_m\triangleq m(2T-m)$ denote the dimension of $S_{\M{I}_m}^{(m,T)}$, we adopt the following exponential local parameterization on $S_{\M{I}_m}^{(m,T)}$ around $\M{E}_m$
\begin{equation}\label{eq:parameterization}
    {\M{W}_1}(\V{z})=\M{E}_m e^{\M{S}(\V{z})}
\end{equation}
defined on an open set $\V{0}\in\mathcal{U}\subset\Real^{d_m}$, with
\begin{align}\label{eq:parameters}
    \M{S}(\V{z})=
    \begin{bmatrix}\M{A}&\M{B}\\-\M{B}\ermtrans&\M{0}\end{bmatrix}\in\Complex^{T\times T},\,\, \M{A}=-\M{A}\ermtrans\in\Complex^{m\times m}
\end{align}
with real parameters $\{\vartheta_i\}_{i=1}^{m}$, $\{x_{ij},y_{ij}\}_{1\leq i<j\leq m}$, and $\{b_{i\ell},c_{i\ell}\}_{1\leq i\leq m,1\leq\ell\leq T-m}$ entering the blocks as
\begin{equation}
    \begin{split}
    A_{ii}&=\jmath\vartheta_i,\quad
    A_{ij}=(x_{ij}+\jmath y_{ij})/\sqrt2,\quad i<j,\\
    A_{ji}&=-A_{ij}^*,\quad i<j,\quad
    B_{i\ell}=b_{i\ell}+\jmath c_{i\ell},
    \end{split}
    \label{eq:haarrealcoordinates}
\end{equation}
and collecting them in $\V{z}\in\Real^{m(2T-m)}$. Since $\M{S}(\V{z})\ermtrans=-\M{S}(\V{z})$, its exponential $e^{\M{S}(\V{z})}$ is unitary and ${\M{W}_1}(\V{z}){\M{W}_1}(\V{z})\ermtrans=\M{I}_m$ holds exactly.

Utilizing this parameterization, we aim to find the SNR exponent of $\Expect_{\RM{W}_1}\left[e^{-\frac14\|\M{\Xi}_{\snrc,\V{\alpha}}(\RM{W}_1-\M{E}_m)\|_\zz{F}^2}\right]$ on the RHS of \eqref{eq:haarpepaverage}. Since the contribution outside $\M{W}_1(\mathcal{U})$ is super-polynomially small in $\snrc$, the local parameterization gives
\begin{align}
    \Expect_{\RM{W}_1}\left[e^{-\frac14\|\M{\Xi}_{\snrc,\V{\alpha}}(\RM{W}_1-\M{E}_m)\|_\zz{F}^2}\right]&\doteq\int_{\mathcal{U}}e^{-\frac14\|\M{\Xi}_{\snrc,\V{\alpha}}({\M{W}_1}(\V{z})-\M{E}_m)\|_\zz{F}^2}\frac{\sqrt{\det \M{G}(\V{z})}}{\operatorname{Vol}(S_{\M{I}_m}^{(m,T)})}\zz{d}\V{z}\label{eq:appen:priorlaplace}\\
    &\doteq\sqrt{\frac{(8\pi)^{d_m}{\det \M{G(\V{0})}}}{{\det \left. \nabla_{\V{z}}^2 \|\M{\Xi}_{\snrc,\V{\alpha}}({\M{W}_1}(\V{z})-\M{E}_m)\|_\zz{F}^2\right|_{\V{0}}}}}\nonumber
\end{align}
where $[\M{G}(\V{z})]_{ij}\triangleq{\M{W}_1}^*g(\partial_{z_i},\partial_{z_j})$ are the entries of the metric matrix in local coordinates, and ${\M{W}_1}^*g$ denotes the pullback of the Riemannian metric $g$ under ${\M{W}_1}$.
The last asymptotic relation follows from Laplace's method\cite{Won:B01} on Euclidean spaces.

We further notice that the differential of this parameterization ${\M{W}_1}_* (\sum_i z_i\partial_{z_i})$ from $\zz{T}_{\V{0}}\mathcal{U}$ to $\zz{T}_{\M{E}_m}S_{\M{I}_m}^{(m,T)}$ is
\begin{equation}\label{eq:haarchartderivative}
    \left.\frac{\zz{d}}{\zz{d}s}{\M{W}_1}(s\V{z})\right|_{s=0}
    =\M{E}_m\M{S}(\V{z})=\left[\M{A}\ \M{B}\right].
\end{equation}
Therefore, it's easy to verify that $\{\partial_{z_i}\}_{i=1}^{d_m}$ at $\zz{T}_{\V{0}}\mathcal{U}$ is pushed-forward to the orthonormal frame $\{\M{V}_{k,ij}\}$  in \eqref{eq:appen:orthonormalframe}, thus $\M{G}(\V{0})=\M{I}_{d_m}$.
Utilizing \eqref{eq:haarchartderivative}, we have the expansion ${\M{W}_1}(\V{z})=\M{E}_m+[\M{A}\ \M{B}]+O(\|\V{z}\|_2^2)$, thus $\|\M{\Xi}_{\snrc,\V{\alpha}}({\M{W}_1}(\V{z})-\M{E}_m)\|_\zz{F}^2$ has second-order expansion
\begin{align}
    \sum_{i=1}^m \xi_i^2\vartheta_i^2
    +\sum_{i<j}\frac{\xi_i^2+\xi_j^2}{2}(x_{ij}^2+y_{ij}^2)
    +\sum_{i=1}^m \xi_i^2
    \sum_{\ell=1}^{T-m}(b_{i\ell}^2+c_{i\ell}^2).
    \label{eq:haartangentquadratic}
\end{align}
Therefore, we have the following Hessian determinant
\begin{align}
    &\sqrt{\det \left. \nabla_{\V{z}}^2 \|\M{\Xi}_{\snrc,\V{\alpha}}({\M{W}_1}(\V{z})-\M{E}_m)\|_\zz{F}^2\right|_{\V{0}}}=2^{m(2T-m)/2}
    \prod_{i=1}^m \xi_i^{2T-2m+1}
    \prod_{i<j}\frac{\xi_i^2+\xi_j^2}{2}.\label{eq:appen:Hessian}
\end{align}
Recall that $\xi_i=\sqrt{\frac{T}{M}} \snrc^{0.5-\alpha_i}$ with $\xi_i\geq \xi_{i+1}$, substituting \eqref{eq:appen:Hessian} into \eqref{eq:appen:priorlaplace} yields the decay exponent $g(\V{\alpha})$ in \eqref{eq:asympaverpep}, completing the proof.

\end{proof}

\subsection{Proof of Theorem~\ref{theo:haarach}}\label{appen:haarach}
\begin{proof}
For brevity, write $B_{\snrc}=B_{\snrc}(\RV{\alpha})$, so that $P_\zz{e}^{\zz{H}}\leq\Expect[B_{\snrc}]$.
Using $\mathcal K_L$ from \eqref{eq:appen:outagecompact} and ignoring null boundary sets, we decompose
\begin{align}\label{eq:appen:haarthreeparts}
    \Expect[B_{\snrc}]
    =\Expect[B_{\snrc}\mathbf1_{\mathcal A^+\setminus\mathcal K_L}]
    +\Expect[B_{\snrc}\mathbf1_{\mathcal K_L}]
    +\Expect[B_{\snrc}\mathbf1_{\{\rv{\alpha}_1<0\}}].
\end{align}
Since $B_{\snrc}\leq1$, the same tail estimate as in Appendix~\ref{appen:theo:converse} bounds the first term by $\snrc^{-2(|\nc-\kappa_0|+1)L}$ in exponential order.
For the second term, $B_{\snrc}(\V{\alpha})$ is coordinatewise nondecreasing, and its normalized logarithm converges pointwise to the continuous function $-[g(\V{\alpha})-Tr]^+$ by \eqref{eq:haarcapped}.
The finite-grid argument leading to \eqref{eq:appen:uniformmi} therefore gives
\begin{equation}
    \lim_{\snrc\to\infty} \frac{\log B_{\snrc}(\V{\alpha})}{\log \snrc}=-[g(\V{\alpha})-Tr]^+ \text{ uniformly on } \mathcal K_L.
\end{equation}
Together with the density bound \eqref{eq:boundedpalpha}, Laplace's principle\cite{Dem:B09} yields
\begin{equation}
    \Expect[B_{\snrc}\mathbf1_{\mathcal K_L}]
    \overset{.}{\leq}\snrc^{-d_{\kappa_0}^{\zz H}(r)}.
\end{equation}
For the third term, repeating the negative-region split and shift in Appendix~\ref{appen:theo:converse}, using $B_{\snrc}\leq1$ and $B_{\snrc}(\V{\alpha})\leq B_{\snrc}(\V{\alpha}+\delta\V{1})$, gives
\begin{equation}
    \Expect[B_{\snrc}\mathbf1_{\{\rv{\alpha}_1<0\}}]
    \overset{.}{\leq}
    \snrc^{-d_{\kappa_0}^{\zz H}(r)+2\nc\kappa_0\delta}
\end{equation}
for every $\delta>0$.
Taking $L$ sufficiently large and letting $\delta\downarrow0$ establishes the upper bound $\Expect[B_{\snrc}]\overset{.}{\leq}\snrc^{-d_{\kappa_0}^{\zz H}(r)}$.
The same small-ball estimate around the minimizer of $\mathcal I(\V{\alpha})+[g(\V{\alpha})-Tr]^+$ in $\overline{\mathcal A^+}$ yields the matching lower bound, and hence
\begin{equation}\label{eq:haaroutagesplit}
    P_\zz{e}^{\zz{H}}\leq\Expect[B_{\snrc}]
    \doteq\snrc^{-d_{\kappa_0}^{\zz H}(r)}.
\end{equation}

This establishes $d_{\kappa_0}^{\zz H}(r)\leq d^*_{\M{R}_0}(r)$.
To evaluate this bound, we split its defining infimum over the outage and non-outage regions:
\begin{equation}\label{eq:haarcodingbounddef}
    d_{\kappa_0}^{\zz H}(r)
    =\min\left\{d_{\kappa_0}^{\zz{out}}(r),
    \inf_{\mathcal A^+\setminus\mathcal A^\zz{o}}
    \{\mathcal I(\V{\alpha})+g(\V{\alpha})-Tr\}\right\}.
\end{equation}

Consider the non-outage term in \eqref{eq:haarcodingbounddef}. Due to similar reasons in Appendix~\ref{appen:theo:converse}, we may restrict the optimization to $0\leq\alpha_1\leq\cdots\leq\alpha_q\leq0.5$. Adopting the notation in Appendix~\ref{appen:theo:converse}, we obtain
\begin{align}
    \mathscr{P}_\zz{a-4}: \ \min_{\V{x}}\quad &D(\V{x})+TL(\V{x})-Tr,
    \label{eq:appen:haarnonoutagecost}\\
    \zz{s.t.}\ \ \
    &L(\V{x})\geq r,\,
    \label{eq:appen:haarnonoutagerate}
    0.5\geq x_1\geq\cdots\geq x_q\geq0.
\end{align}
where $x_i=0.5-\alpha_i$, and $D(\V{x})$ and $L(\V{x})$ are defined in \eqref{eq:appen:costx} and \eqref{eq:appen:ratex}, respectively. Compared with $\mathscr{P}_\zz{a-3}$ in Appendix~\ref{appen:theo:converse}, the rate constraint is reversed from $L\leq r$ to $L\geq r$, and the objective acquires the additional term $T(L-r)$.

The ordered simplex and its vertices $\V{v}^{(k)}$ in \eqref{eq:appen:simplexvertices} are unchanged. Restricting our attention to these vertices $\V{v}^{(k)}$, we have $L(\V{v}^{(k)})=k(1-\frac{k}{2T})$ and
\begin{equation}\label{eq:appen:vertices}
    D(\V{v}^{(k)})+TL(\V{v}^{(k)})=\frac{k^2}{2}+(T-\nc-\kappa_0)k+\nc\kappa_0.
\end{equation}
When $T\geq\nc+\kappa_0$, \eqref{eq:appen:haarnonoutagecost} is non-decreasing w.r.t. $k$ and the rate constraint \eqref{eq:appen:haarnonoutagerate} is active in $\mathscr{P}_\zz{a-4}$ for similar reasons in parallel with Appendix~\ref{appen:theo:converse}. With $L(\V{x})=r$ and $D(\V{x})+TL(\V{x})-Tr=D(\V{x})$, the solution to $\mathscr{P}_\zz{a-4}$ is thus identical to that of $\mathscr{P}_\zz{a-3}$, namely, $d_{\kappa_0}^\zz{H}(r)=d_{\kappa_0}^\zz{out}(r)$.

If otherwise, with a small blocklength $T<\nc+\kappa_0$, the minimum of \eqref{eq:appen:vertices} and \eqref{eq:appen:haarnonoutagecost} is obtained at $\V{v}^{(k_{\kappa_0,T})}$ with $k_{\kappa_0,T}= \min\{\nc+\kappa_0-T, q\}$. When $r\geq L(\V{v}^{(k_{\kappa_0,T})})=k_{\kappa_0,T}(1-\frac{k_{\kappa_0,T}}{2T})$, the rate constraint \eqref{eq:appen:haarnonoutagerate} is active; otherwise, moving toward $\V{v}^{(k_{\kappa_0,T})}$ decreases $D(\V{x})+TL(\V{x})$ while decreasing $L(\V{x})$, yielding
\begin{equation}
    d_{\kappa_0}^\zz{H}(r)=d_{\kappa_0}^\zz{out}(r),\quad k_{\kappa_0,T}(1-\frac{k_{\kappa_0,T}}{2T})\leq r\leq q(1-\frac{q}{2T}).
\end{equation}
If $r<k_{\kappa_0,T}(1-\frac{k_{\kappa_0,T}}{2T})$, setting $\V{x}=\V{v}^{(k_{\kappa_0,T})}$ minimizes \eqref{eq:appen:haarnonoutagecost} regardless of $r$, thus for $0\leq r< k_{\kappa_0,T}(1-\frac{k_{\kappa_0,T}}{2T})$
\begin{align}
    d_{\kappa_0}^\zz{H}(r)=D(\V{v}^{(k_{\kappa_0,T})})+TL(\V{v}^{(k_{\kappa_0,T})})-Tr,
\end{align}
which is strictly below $d_{\kappa_0}^{\zz{out}}(r)$ throughout this range, and the non-outage term determines the minimum in \eqref{eq:haarcodingbounddef}.
Substituting \eqref{eq:appen:vertices} into this expression and setting $r=0$ yields the stated endpoint $(r_{\kappa_0,0}^{\zz H},d_{\kappa_0,0}^{\zz H})$.

If $T>\max\{\nc,\kappa_0\}$, then $2T\geq\nc+\kappa_0$, so the portion of $d_{\kappa_0}^{\zz H}(r)$ coinciding with the outage bound joins consecutive points in \eqref{eq:newdmt} for $k=k_{\kappa_0,T},\cdots,q$, by Theorem~\ref{theo:converse}.
Otherwise when $T\leq \max\{\nc,\kappa_0\}$, $k_{\kappa_0,T}=q$ and $d_{\kappa_0}^{\zz H}(r)$ reduces to \eqref{eq:haarshortblockline}, completing the proof.

\end{proof}

\subsection{Proof of Theorem~\ref{theorem:haarexpurgatedbound}}\label{appen:haarexpurgatedbound}
\begin{proof}
Denote the compact \ac{svd} of $\RM{X}$, $\RM{X}'$ by $\RM{X}=\sqrt{T}\M{V}_X\ermtrans \M{\Lambda}_{+}^{\frac{1}{2}}\RM{W}_X$, $\RM{X}'=\sqrt{T}\M{V}_X\ermtrans \M{\Lambda}_{+}^{\frac{1}{2}}\RM{W}'_X$ with $\M{V}_X\in S_{\M{I}_{\kappa_0}}^{(\kappa_0,M)}$, and $\RM{W}_X, \RM{W}'_X \sim \mathcal{P}_\zz{H}$ on $S_{\M{I}_{\kappa_0}}^{(\kappa_0, T)}$ independently. Without loss of generality, we choose $\RM{W}'_X=\M{E}_{\kappa_0}$, and use $\Delta\RM{W}_X\triangleq \RM{W}_X-\M{E}_{\kappa_0}$, the determinant on \eqref{eq:pepExpH}'s RHS becomes
\begin{align}
    &\det\left(\M{I}_M+\frac{\snrc T}{4M}
    \M{V}_X\ermtrans \M{\Lambda}_{+}^{\frac{1}{2}}\Delta\RM{W}_X
    \Delta\RM{W}_X\ermtrans\M{\Lambda}_{+}^{\frac{1}{2}}\M{V}_X\right)
    \geq\det\left(\M{I}_{\kappa_0}+ c\snrc\Delta\RM{W}_X
    \Delta\RM{W}_X\ermtrans\right)\label{eq:appen:theo31}
\end{align}
with constant $c\triangleq\frac{T\lambda_{\kappa_0}}{4M}$.
To obtain a tractable upper bound, we represent $\RM{W}_X$ as the first $\kappa_0$ rows of a unitary matrix, i.e., $\RM{W}_X=[\M{I}_{\kappa_0}\ \M{0}]\RM{U}$ with $\RM{U}\sim\mathcal{P}_\zz{H}$ on $U(T)$.
With this representation, $\M{I}_{\kappa_0}+c\snrc\Delta\RM{W}_X\Delta\RM{W}_X\ermtrans$ is the leading $\kappa_0\times\kappa_0$ principal submatrix of the following random matrix:
\begin{equation}
    \RM{B}=\M{I}_T+c\snrc(\RM{U}-\M{I}_T)(\RM{U}-\M{I}_T)\ermtrans\in\PD^{T}.
\end{equation}
Denote $\RM{B}$'s trailing $(T-\kappa_0)\times(T-\kappa_0)$ principal submatrix by $\RM{B}_{22}\in\PD^{T-\kappa_0}$, we have
\begin{align}\label{eq:appen:theo32}
    \det\left(\M{I}_{\kappa_0}+ c\snrc\Delta\RM{W}_X
    \Delta\RM{W}_X\ermtrans\right)\geq&{\det{\RM{B}}}/{\det{\RM{B}_{22}}}
    \geq (1+4c\snrc)^{-(T-\kappa_0)}\det{\RM{B}}.
\end{align}
Substituting \eqref{eq:appen:theo31} and \eqref{eq:appen:theo32} into \eqref{eq:pepExpH} yields
\begin{equation}\label{eq:channelaveragedpep}
    \Prob\left(\RM{X}\to\RM{X}'\right)^{\frac{1}{\rho}}\leq (1+4c\snrc)^{\frac{\nc}{\rho}(T-\kappa_0)}(\det\RM{B})^{-\frac{\nc}{\rho}}
\end{equation}
averaging its RHS over $\RM{U}$ gives us the required term on the RHS of \eqref{eq:expurgatedepbound}. Write $\RM{U}=\RM{Q}\ermtrans\operatorname{diag}(e^{\jmath\rv{\theta}_1},\cdots,e^{\jmath\rv{\theta}_T})\RM{Q}$ with $\RM{Q}\in U(T)$ and $\rv{\theta}_i\in(-\pi,\pi]$. Since $\RM{U}$ is Haar distributed, its eigenangles $\RV{\theta}=(\rv{\theta}_1,\cdots,\rv{\theta}_T)$, ordered by decreasing absolute value $|\rv{\theta}_{i}|\geq|\rv{\theta}_{i+1}|$, have the joint density obtained from the Weyl integration formula \cite[Thm.~3.1]{Mec:B19}:
\begin{align}\label{eq:haarexpeigenangledensity}
    p_{\RV{\theta}}(\V{\theta})
    =\frac{1}{(2\pi)^T}
    \prod_{1\leq i<j\leq T}|e^{\jmath\theta_i}-e^{\jmath\theta_j}|^2.
\end{align}
Set $x_i\triangleq|\theta_i|$, $a_i\triangleq T-i+\frac12$, and $c'\triangleq4c/\pi^2$. We have
\begin{align}
    \Expect(\det\RM{B})^{-\nc/\rho}
    =\Expect_{\RV{\theta}}\prod_{i=1}^{T}
       \left(1+c\snrc|e^{\jmath\rv{\theta}_i}-1|^2\right)^{-\nc/\rho}
    &\leq C\prod_{i=1}^{T}\int_0^\pi
       x^{2a_i-1}(1+c'\snrc x^2)^{-\nc/\rho}\zz{d}x\notag\\
   &\leq  C\prod_{i=1}^{T}\Bigg(
       \underbrace{\int_0^{\frac{1}{\sqrt{\snrc}}}x^{2a_i-1}\zz{d}x}
       _{\doteq\snrc^{-a_i}}
    +
       \underbrace{(c'\snrc)^{-\frac{\nc}{\rho}}\int_{\frac{1}{\sqrt{\snrc}}}^\pi
       x^{2(a_i-\nc/\rho)-1}\zz{d}x}
       _{\overset{.}{\leq}\snrc^{-\min\{\nc/\rho,a_i\}}}\Bigg)\nonumber\\
    & \overset{.}{\leq} \snrc^{-\sum_{i=1}^{T}\min\{\nc/\rho,i-\frac12\}}.
    \label{eq:haarexpbodymoment}
\end{align}
Here, the first inequality uses $|e^{\jmath\theta_i}-e^{\jmath\theta_j}|\leq2x_i$ for $i<j$ and $|e^{\jmath\theta_i}-1|^2\geq4x_i^2/\pi^2$. The constant $C$ is independent of $\snrc$ for fixed $\rho$. Combining this estimate with \eqref{eq:channelaveragedpep} yields
\begin{align}
    \Expect_{\RM{X},\RM{X}'}\left[\Prob\left(\RM{X}\to\RM{X}'\right)^{\frac{1}{\rho}}\right]
    \overset{.}{\leq}\snrc^{-
    \left(\sum_{i=1}^{T}\min\left(\frac{\nc}{\rho},i-\frac{1}{2}\right)-\frac{\nc}{\rho}(T-\kappa_0)\right)}.
    \label{eq:haarfadingmoment}
\end{align}

Combining \eqref{eq:haarfadingmoment} and Lemma~\ref{lemma:Gallager} gives $P_\zz{e}^{\zz{E}}\overset{.}{\leq}\snrc^{-d(\rho,r)}$ with
\begin{align}
    d(\rho,r)\!\triangleq\! \rho\Bigg(&\sum_{i=1}^{T}\min\left\{\frac{\nc}{\rho},\left(i-\tfrac12\right)\right\}\!
    -\!\frac{\nc}{\rho}(T-\kappa_0)\!-\!Tr\Bigg).
\end{align}
The desired bound thus can be yielded by solving
\begin{align}
    \mathscr{P}_\zz{a-5}:\quad \max_{\rho}\quad
    d(\rho,r),
    \label{eq:appen:expoptimization}\quad\quad
    \zz{s.t.}\quad \rho\geq1
\end{align}
with $d_{\kappa_0}^{\zz E}(r)=[\max_{\rho\geq1}d(\rho,r)]^+$. For $\nc/\rho>\kappa_0-\tfrac12$, $[d(\rho,r)]^+$ is nondecreasing in $\rho$, thus we may therefore restrict our attention to
\begin{equation}
    \rho\geq\max\left\{1,\frac{\nc}{\kappa_0-\tfrac12}\right\}.
\end{equation}

The objective is affine in $\rho$ between successive half-integer thresholds of $\nc/\rho$. Moreover, for $\rho\geq2\nc$ it equals $\nc\kappa_0-\rho Tr$, which is non-increasing. It therefore suffices to consider the nodes
$\nc/\rho=j-\tfrac12$, $j=1,\cdots,q$, and the endpoint $\rho=1$ when $\nc<\kappa_0$. Each node gives the line
\begin{equation}\label{eq:appen:explines}
    L_j(r)\triangleq d\left(\frac{2\nc}{2j-1},r\right)
    =\nc\left(\kappa_0-\frac{j(j-1)+2Tr}{2j-1}\right).
\end{equation}
Adjacent lines satisfy
\begin{equation}\label{eq:appen:expintersections}
    L_j(r)-L_{j+1}(r)
    =\frac{2\nc(j^2-2Tr)}{(2j-1)(2j+1)},
    \quad 1\leq j<q.
\end{equation}
Hence they intersect at $(j^2/(2T),\nc(\kappa_0-j))$. The signs in \eqref{eq:appen:expintersections} also show that $L_j$ dominates all the other node lines for
$(j-1)^2/(2T)\leq r\leq j^2/(2T)$: lines to its left increase toward $L_j$, while those to its right decrease away from it. Its values at these two endpoints are $\nc(\kappa_0-j+1)$ and $\nc(\kappa_0-j)$, respectively, yielding the consecutive points in \eqref{eq:haarexpvertices}.

If $\nc\geq\kappa_0$, then $q=\kappa_0$, and the last line reaches zero at $r=\kappa_0^2/(2T)$. If $\nc<\kappa_0$, then $q=\nc$, and the additional endpoint $\rho=1$ gives
\begin{align}
    L_{q+1}(r)&\triangleq d(1,r)=\frac{q(2\kappa_0-q)}{2}-Tr,
    \label{eq:appen:explastline}
\end{align}
dominating over other lines on $\left(q^2/(2T),\frac{q(2\kappa_0-q)}{2T}\right]$. It therefore joins the last point in \eqref{eq:haarexpvertices} to \eqref{eq:haarexpendpoint}. This completes the proof.
\end{proof}

\section{Proof of Results in Section~\ref{sec:sdmt}}

\subsection{Proof of Lemma~\ref{lemma:singularvaluesdmt}}\label{appen:singularvaluesdmt}
\begin{proof}
Fix $s\geq0$ and $\snrc>1$, and let $\M{P}_\perp=\M{I}_M-\M{U}_+\ermtrans\M{U}_+$.
By \eqref{eq:sdefinition}, the eigenvalues of $\M{R}_s$ on $\operatorname{col}(\M{R}_0)$ are
$(1-\snrc^{-s})\lambda_i+\snrc^{-s}$, bounded between $\min(1,\lambda_{\kappa_0})$ and $\max(1,\lambda_1)$.
On $\operatorname{null}(\M{R}_0)$ they equal $\snrc^{-s}$. It follows that
\begin{align}
 c(\M{I}_M+\snrc^s\M{P}_\perp)\preceq&\M{R}_s^{-1}\preceq C(\M{I}_M+\snrc^s\M{P}_\perp),\label{eq:appen:Rsuplow}\\
 \det&\M{R}_s\asymp\snrc^{-s\nu_0},
 \label{eq:appen:sdmtcovbounds}
\end{align}
where $c,C>0$ are independent of $s$ and $\snrc$.
For positive functions, $a(x)\asymp b(x)$ means $cb(x)\le a(x)\le Cb(x)$ on the stated domain, with constants $0<c\le C<\infty$ independent of $x$.
Following the same approach in Appendix~\ref{appen:lemma:singularvalue}, let $\RM{B}=\hc\M{R}_s^{1/2}$ and denote the $p$ positive eigenvalues
of $\RM{B}\ermtrans\RM{B}$ by $a_i=\snrc^{-2\alpha_i}$, ordered as $a_1\geq\cdots\geq a_p>0$.
Set $\M{D}_{\V{a}}=\operatorname{diag}(a_1,\cdots,a_p,\V{0})\in\Real^{M\times M}$.
At each SNR, the same change of measure in \eqref{eq:appen:gaussiandensityratio}--\eqref{eq:appen:radialeigendensity},
with covariance $\M{R}_s$ and dimensions $(M,p)$ in place of $(\kappa_0,q)$, gives
\begin{align}
 p_{\RV{a}}(\V{a})
 &=\frac{(\det\M{R}_s)^{-\nc}}{K_{\nc,M}}
   \prod_{i=1}^{p}a_i^{|\nc-M|}
   \prod_{i<j}(a_i-a_j)^2F_s(\V{a}),
   \label{eq:appen:sdmtradial}\\
 F_s(\V{a})
 &\triangleq\Expect_{\RM{V}}e^{-\operatorname{tr}[
       \M{R}_s^{-1}\RM{V}\M{D}_{\V{a}}\RM{V}\ermtrans]}
   \label{eq:appen:sdmtunitaryaverage}
\end{align}
in parallel with \eqref{eq:appen:radialeigendensity} and \eqref{eq:appen:Qdef},
where $\RM{V}\sim\mathcal P_{\zz H}$ on $U(M)$. Using \eqref{eq:appen:Rsuplow}, $F_s(\V{a})$ can be bounded by
\begin{align}
 e^{-C\sum_{i=1}^p a_i}&\Expect_{\RM{E}}e^{-C\snrc^s\operatorname{tr}[\RM{E}\M{D}_{\V{a}}\RM{E}\ermtrans]}\leq F_s(\V{a}) \leq e^{-c\sum_{i=1}^p a_i}\Expect_{\RM{E}}e^{-c\snrc^s\operatorname{tr}[\RM{E}\M{D}_{\V{a}}\RM{E}\ermtrans]}.
 \label{eq:appen:sdmthaarcomparison}
\end{align}
with $\RM{E}\sim\mathcal P_{\zz H}$ on $S_{\M{I}_{\nu_0}}^{(\nu_0,M)}$.
To further bound $\Expect_{\RM{E}}e^{-C\snrc^s\operatorname{tr}[\RM{E}\M{D}_{\V{a}}\RM{E}\ermtrans]}$ and $\Expect_{\RM{E}}e^{-c\snrc^s\operatorname{tr}[\RM{E}\M{D}_{\V{a}}\RM{E}\ermtrans]}$, we utilize the following auxiliary variables.
Let $\RV{e}_i$ be the $i$-th column of $\RM{E}$ with $i\in\{1,\cdots,M\}$, and put $a_i=0$ for $i>p$, define
\begin{align}
 \rv{\phi}&\triangleq\snrc^s\operatorname{tr}[\RM{E}\M{D}_{\V{a}}\RM{E}\ermtrans]=\snrc^s\sum_{i=1}^{M}a_i\|\RV{e}_i\|^2=\snrc^s\sum_{i=1}^{p}a_i\|\RV{e}_i\|^2,\\
 \rv{\chi}&\triangleq\snrc^s\sum_{i=1}^{\kappa_0}a_i\|\RV{e}_i\|^2=\snrc^s\sum_{i=1}^{q}a_i\|\RV{e}_i\|^2,\\
 \psi&\triangleq\snrc^s\sum_{i=\kappa_0+1}^{M}a_i=\snrc^s\sum_{i=q+1}^{p}a_i.
\end{align}
Since $\|\RV{e}_i\|^2\leq1$, we have $\rv{\chi}\leq\rv{\phi}\leq\rv{\chi}+\psi$.
Moreover, $\RM{E}\RM{E}\ermtrans=\M{I}_{\nu_0}$ gives $\sum_{i=1}^M\|\RV{e}_i\|^2=\nu_0$,
hence $\rv{\phi}\geq\psi$.
Therefore, $(\rv{\chi}+\psi)/2\leq\rv{\phi}\leq\rv{\chi}+\psi$, giving, for any fixed $u>0$,
\begin{equation}
 e^{-u\psi}\Expect e^{-u\rv{\chi}}
 \le\Expect e^{-u\rv{\phi}}=
 \Expect e^{-u\snrc^s\operatorname{tr}[\RM{E}\M{D}_{\V{a}}\RM{E}\ermtrans]}
 \le e^{-\frac{u\psi}{2}}\Expect e^{-\frac{u\rv{\chi}}{2}}.
 \label{eq:appen:sdmtangularsplit}
\end{equation}

Next, we bound $\Expect e^{-u\rv{\chi}}$.
Note that $\rv{\chi}$ depends only on the $\nu_0\times\kappa_0$ submatrix
$\RM{E}_{:,1:\kappa_0}$, consisting of the first $\kappa_0$ columns of
$\RM{E}$. By \cite[Prop. 2.1]{Jia:J09}, since $\kappa_0+\nu_0=M$, this submatrix is uniformly distributed on the operator-norm unit ball
\begin{equation}
 \mathcal B=\{\M{Z}\in\mathbb C^{\nu_0\times\kappa_0}:
 \M{Z}\M{Z}\ermtrans\prec\M{I}_{\nu_0}\}.
\end{equation}
Note that
\begin{equation}
 \{\|\V{e}_i\|<\kappa_0^{-1/2};1\leq i\leq \kappa_0\}
 \subseteq\mathcal B\subseteq
 \{\|\V{e}_i\|<1;1\leq i\leq \kappa_0\}.
\end{equation}
For either fixed radius $r$ and $v\geq0$, polar integration gives
\begin{equation}
 \int_{\|\V{e}\|<r}e^{-v\|\V{e}\|^2}\zz{d}\V{e}
 =\frac{\pi^{\nu_0}}{\Gamma(\nu_0)}
   \int_0^{r^2}e^{-vx}x^{\nu_0-1}\zz{d}x
 \asymp(1+v)^{-\nu_0}.
\end{equation}
Therefore, $\Expect e^{-u\rv{\chi}}$ is bounded by
\begin{equation}\label{eq:appen:nonono}
    \Expect e^{-u\rv{\chi}}
    =\Expect \left(\prod_{i=1}^{q} e^{-u\snrc^s a_i\|\RV{e}_i\|^2}\right)
    \asymp\prod_{i=1}^{q}(1+\snrc^s a_i)^{-\nu_0}
\end{equation}
for each fixed $u>0$.
Substituting \eqref{eq:appen:nonono} and \eqref{eq:appen:sdmtangularsplit} at $u=C$ and $u=c$ into \eqref{eq:appen:sdmthaarcomparison} yields
\begin{align}
C_1 e&^{-C_2 (\sum_{i=1}^p a_i+\psi)}
     \prod_{i=1}^{q}(1+\snrc^s a_i)^{-\nu_0}\leq F_s(\V{a})
 \leq C_3 e^{-C_4 (\sum_{i=1}^p a_i+\psi)}
     \prod_{i=1}^{q}(1+\snrc^s a_i)^{-\nu_0},
 \label{eq:appen:sdmtangularbounds}
\end{align}
where constants $0<C_1,\cdots,C_4$ depend only on $\M{R}_0$ and the dimensions.

Next, we use the change-of-variable $a_i=\snrc^{-2\alpha_i}$ for $1\leq i\leq p$. As in \eqref{eq:appen:exponentjacobian}, the absolute Jacobian determinant is $(2\log\snrc)^p\prod_{i=1}^{p}a_i$.
Factoring $a_i^2$ from each $(a_i-a_j)^2$ for $i<j$ in \eqref{eq:appen:sdmtradial} then gives
\begin{align}
 p_{\RV{\alpha}_{\zz{s}}}(\V{\alpha})
 =&\frac{(\det\M{R}_s)^{-\nc}}{K_{\nc,M}}(2\log\snrc)^p \snrc^{-2\sum_{i=1}^{p}(\nc+M+1-2i)\alpha_i}\prod_{1\leq i<j\leq p}(1-\snrc^{-2(\alpha_j-\alpha_i)})^2 F_s(\V{a}).
   \label{eq:appen:sdmtexactdensity}
\end{align}
To apply our bounds on $F_s(\V{a})$ in \eqref{eq:appen:sdmtangularbounds} for \eqref{eq:appen:sdmtexactdensity}, note that
\begin{equation}
1+\snrc^s a_i\asymp \snrc^{(s-2\alpha_i)^+}.
 \label{eq:appen:sdmtpowerbounds}
\end{equation}
Also, $\sum_{i=1}^{p}a_i+\psi\asymp\sum_{i=1}^{q}\snrc^{-2\alpha_i}+\sum_{i=q+1}^{p}\snrc^{s-2\alpha_i}$.
Using $(\det\M{R}_s)^{-\nc}\asymp\snrc^{s\nc\nu_0}$ from \eqref{eq:appen:sdmtcovbounds} and bounding the product term in \eqref{eq:appen:sdmtexactdensity} by one, the upper estimate in \eqref{eq:appen:sdmtangularbounds} gives \eqref{eq:boundedpalphasdmt} after collecting the powers of $\snrc$ as in \eqref{eq:isdef}.

Finally, fix $\alpha_1<\cdots<\alpha_p$.
If $\alpha_1>0$ and $\alpha_{q+1}>s/2$ when $q<p$, then
$\sum_i a_i\to0$, $\psi\to0$, and the  product term in \eqref{eq:appen:sdmtexactdensity} tends to one.
By \eqref{eq:appen:sdmtangularbounds} and \eqref{eq:appen:sdmtpowerbounds},
\begin{equation}
F_s(\V{a})
\doteq\snrc^{-\nu_0\sum_{i=1}^{q}(s-2\alpha_i)^+}.
\end{equation}
Substituting this limit and \eqref{eq:appen:sdmtcovbounds} into \eqref{eq:appen:sdmtexactdensity} gives the $-\mathcal I_s(\V{\alpha})$ branch of \eqref{eq:alphadistributionasympsdmt}.
If instead $\alpha_1<0$ or $\alpha_{q+1}<s/2$ when $q<p$, the
upper bound contains $e^{-c_0\snrc^\delta}$ for some fixed $\delta>0$,
which dominates every power of $\snrc$ and gives the $-\infty$ branch.

\end{proof}

\subsection{Proof of Proposition~\ref{prop:referencedmt}}\label{appen:finalpropappen}
The bounds follow from the outage and Haar random-coding analysis of the reference scheme in parallel with Section~\ref{sec:converse} and~\ref{sec:haarach}.
Specifically, for codebooks constrained on $S_{T\M{R}_s(\snrc)}^{(M,T)}$, at rate $R=r\log\snrc>0$, the outage probability satisfies
\begin{equation}\label{eq:appen:outageanddout}
    P_\zz{out}(r\log\snrc)
    \doteq\snrc^{-d^\zz{out}_{\kappa_0}(s,r)},
\end{equation}
in parallel with \eqref{eq:outageanddout} in Theorem~\ref{theo:converse}, giving the outage converse bound $d_{\zz{ref}}^*(s,r) \leq d_{\kappa_0}^{\zz{out}}(s,r)$. For Haar random coding with codewords $\RM{X}_s\sim\mathcal P_{\zz H}$ on $S_{T\M{R}_s(\snrc)}^{(M,T)}$, the decoding error probability satisfies
\begin{equation}\label{eq:appen:fffffff}
    P_\zz{e}^{\zz{H}}(\snrc)
    \overset{.}{\leq}\snrc^{-d_{\kappa_0}^{\zz{H}}(s,r)},
\end{equation}
corresponding to \eqref{eq:fffffff} in Theorem~\ref{theo:haarach}, giving the Haar coding bound $d_{\kappa_0}^{\zz{H}}(s,r)\leq d_{\zz{ref}}^*(s,r)$.
Both \eqref{eq:appen:outageanddout} and \eqref{eq:appen:fffffff} follow from the density estimates in Lemma~\ref{lemma:singularvaluesdmt} and the proofs of Theorems~\ref{theo:converse} and~\ref{theo:haarach} in Appendices~\ref{appen:theo:converse} and~\ref{appen:haarach}.
For the outage converse, $d_{\kappa_0}^{\zz{out}}(s,r)$ is obtained from the optimization defining $d_{\kappa_0}^{\zz{out}}(r)$ in \eqref{eq:dooptim} by replacing $\mathcal I$ and $\mathcal A^+$ with $\mathcal I_s$ and $\mathcal A_s^+$, respectively.
Using \eqref{eq:boundedpalphasdmt} in place of \eqref{eq:boundedpalpha}, the same compact-set and finite-grid arguments establish the converse bound.
The Haar achievability bound follows analogously from Appendix~\ref{appen:haarach}, with the same replacements in \eqref{eq:dhoptim}.

We next evaluate the two bounds. For $s\geq1$, the same arguments in Appendices~\ref{appen:theo:converse} and~\ref{appen:haarach} allow us to restrict attention to $0\leq\alpha_i\leq1/2$ for $i\leq q$ and $s/2\leq\alpha_i\leq\max\{s/2,1/2\}$ for $i>q$.
For $s\geq1$, the latter interval reduces to the single point $s/2$, so these coordinates contribute neither to $g$ nor to $\mathcal I_s$, while $(\alpha_i-s/2)^+=0$ for $i\leq q$.
Both optimizations therefore reduce to the original sensing-constrained problems in \eqref{eq:dooptim} and \eqref{eq:dhoptim} over the first $q$ coordinates.
For $s=0$, $\M{R}_s=\M{I}_M$, and both problems turn into their full-rank counterparts.
This establishes \eqref{eq:referencedmtendpoints} for the cases $s=0$ and $s\geq 1$.
For $0<s<1$, let $\bar r_0=p(1-p/(2T))$, $\bar r_1=q(1-q/(2T))$, and $\bar r_s=(1-s)\bar r_0+s\bar r_1$.
For $0\leq r\leq\bar r_s$ and $\ell\in\{\zz{out},\zz H\}$, the lower convex envelope of the two endpoint curves is
\begin{equation}\label{eq:appen:referencehull}
    D^\ell(s,r)\triangleq
    \min_{\substack{(1-s)r_0+sr_1=r\\0\leq r_j\leq\bar r_j,\ j=0,1}}
    \bigl\{(1-s)d_M^\ell(r_0)+s d_{\kappa_0}^\ell(r_1)\bigr\}.
\end{equation}
We then show that $D^\ell(s,r)=d^\ell_{\kappa_0}(s,r)$ for $\ell\in\{\zz{out},\zz H\}$.

As the optimization may be restricted within $\overline{\mathcal A_s^+}\cap[0,1/2]^p$, for any such $\V{\alpha}$, define $\V{\alpha}^{(0)}$ and $\V{\alpha}^{(1)}$ by
\begin{equation}\label{eq:appen:referencesplit}
    \alpha_i^{(0)}=\frac{(\alpha_i-s/2)^+}{1-s},\qquad
    \alpha_i^{(1)}=\frac{\min\{\alpha_i,s/2\}}{s}.
\end{equation}
These vectors belong to $\overline{\mathcal A_0^+}\cap[0,1/2]^p$ and $\overline{\mathcal A_1^+}\cap[0,1/2]^p$, respectively, and satisfy $\V{\alpha}=(1-s)\V{\alpha}^{(0)}+s\V{\alpha}^{(1)}$.
Conversely, combining arbitrary vectors from these endpoint sets with weights $1-s$ and $s$ produces a vector in $\overline{\mathcal A_s^+}\cap[0,1/2]^p$.
For the particular decomposition in \eqref{eq:appen:referencesplit}, the affine form of $g$ and \eqref{eq:isdef} give
\begin{align}
    g(\V{\alpha})&=(1-s)g(\V{\alpha}^{(0)})+s g(\V{\alpha}^{(1)}),\label{eq:appen:referencecostsplit1}\\
    \mathcal I_s(\V{\alpha})&=(1-s)\mathcal I_0(\V{\alpha}^{(0)})+s\mathcal I_1(\V{\alpha}^{(1)}).
    \label{eq:appen:referencecostsplit2}
\end{align}

To prove $D^{\zz{out}}(s,r)=d_{\kappa_0}^{\zz{out}}(s,r)$, first fix any feasible $r_0,r_1$ and choose arbitrary feasible $\V{\alpha}^{(0)}$ and $\V{\alpha}^{(1)}$.
Their combination $\V{\alpha}=(1-s)\V{\alpha}^{(0)}+s\V{\alpha}^{(1)}$ is feasible, and we get $d_{\kappa_0}^{\zz{out}}(s,r)\leq D^{\zz{out}}(s,r)$ by \eqref{eq:appen:referencecostsplit1} and the joint convexity of $\mathcal I_s(\V{\alpha})$.
Conversely, as in Appendix~\ref{appen:theo:converse}, an optimizer $\V{\alpha}$ may be chosen with $g(\V{\alpha})=Tr$.
Apply the decomposition in \eqref{eq:appen:referencesplit} and set $r_j=g(\V{\alpha}^{(j)})/T$, $D^{\zz{out}}(s,r)\leq d_{\kappa_0}^{\zz{out}}(s,r)$ follows.

The proof of $D^{\zz{H}}(s,r)=d_{\kappa_0}^{\zz{H}}(s,r)$ is similar. The piecewise-linear objective $\mathcal I_s(\V{\alpha})+[g(\V{\alpha})-Tr]^+$ is also jointly convex in $(s,\V{\alpha},r)$, so the same argument yields $d_{\kappa_0}^{\zz{H}}(s,r)\leq D^{\zz{H}}(s,r)$.
Conversely, apply \eqref{eq:appen:referencesplit} to an optimizer $\V{\alpha}$ and choose feasible $r_0,r_1$ such that $r_j\gtreqqless g(\V{\alpha}^{(j)})/T$, according as $r\gtreqqless g(\V{\alpha})/T$.
This gives the reverse inequality $D^{\zz{H}}(s,r)\leq d_{\kappa_0}^{\zz{H}}(s,r)$.

Since the curves $(0,r,d_M^{\zz{out}}(r))$ and $(1,r,d_{\kappa_0}^{\zz{out}}(r))$ are themselves lower convex envelopes of finite point sets, $d_{\kappa_0}^{\zz{out}}(s,r)$ is equivalently the lower convex envelope of the following points:
\begin{align}
    &\left\{\left(0,r_{M,k}^{\zz{out}},d_{M,k}^{\zz{out}}\right):
    k\in\{0,\cdots,p\}\right\}
    \cup
    \left\{\left(1,r_{\kappa_0,k}^{\zz{out}},d_{\kappa_0,k}^{\zz{out}}\right):
    k\in\{0,\cdots,q\}\right\},\label{eq:appen:pointsconverse}
\end{align}
Similarly, $d_{\kappa_0}^{\zz{H}}(s,r)$ is the lower convex envelope of
\begin{align}
    &\left\{\left(0,r_{M,k}^{\zz{H}},d_{M,k}^{\zz{H}}\right):
    k\in\{0\}\cup\{k_{M,T},\cdots,p\}\right\}
    \cup
    \left\{\left(1,r_{\kappa_0,k}^{\zz{H}},d_{\kappa_0,k}^{\zz{H}}\right):
    k\in\{0\}\cup\{k_{\kappa_0,T},\cdots,q\}\right\},\label{eq:appen:pointsachie}
\end{align}
where the point coordinates are also given in Theorems~\ref{theo:converse} and~\ref{theo:haarach}.
Finally, if $T\geq\nc+M$, the converse and Haar bounds coincide at both $s=0$ and $s=1$ by Theorem~\ref{theo:haarach}; their lower convex envelopes therefore coincide as well.
Together with \eqref{eq:sdmtbound} and \eqref{eq:referencedmtendpoints}, this completes the proof.

\subsection{Proof of Theorem~\ref{theo:sdmt}}\label{appen:finaltheoappen}

\begin{proof}
Since reference schemes are special cases of sensing-modulated schemes, their achievability bound carries over to the \ac{sdmt}. It therefore suffices to prove $d_{\M{R}_0}^*(s,r)\leq d_{\kappa_0}^{\zz{out}}(s,r)$.
Consider any sensing-modulated scheme $\{(\M{R}(\snrc),\mathcal C_{\M{R}}(\snrc))\}$ achieving \ac{spe} $s>0$.
For any fixed $0<\zeta<s$, \eqref{eq:spedef} gives, for sufficiently large $\snrc$,
\begin{equation}
    \M{R}(\snrc)\preceq\M{R}_0+\snrc^{-(s-\zeta)}\M{I}_M
    \preceq c_1\M{R}_{s-\zeta}(\snrc),
\end{equation}
where $c_1=1+\lambda_1$.
For a channel realization $\hcnb$, with a slight abuse of notation, let $\sigma_1\geq\cdots\geq\sigma_p\geq0$ denote the singular values of $\hcnb\RM{X}/\sqrt{T}$. We have
\begin{equation}
    \rv{\sigma}_i\leq \sqrt{c_1} \rv{\sigma}_{s-\zeta,i},\quad i=1,2,\cdots,p,\quad \text{with probability 1.}
\end{equation}
For brevity, write $\RM{Y}_\zz{c}(\RM{A})\triangleq\sqrt{\snrc/M}\hc\RM{A}+\RM{Z}_\zz{c}$ for the output corresponding to input $\RM{A}$, and recall that $\RM{X}_{s-\zeta}$ is Haar distributed on $S_{T\M{R}_{s-\zeta}(\snrc)}^{(M,T)}$.
By Proposition~\ref{prop:maxmutual}, Haar inputs maximize mutual information for each sample covariance.
Together with \eqref{eq:XequalsC} and the monotonicity of $I_{\V{\sigma}}(\RM{W};\RM{C}+\RM{Z}_\zz{c})$ in each singular value, this yields
\begin{equation}
    I_{\hcnb}(\RM{X};\RM{Y}_\zz{c})
    \leq I_{\hcnb}\!\left(\RM{X}_{s-\zeta};
    \RM{Y}_\zz{c}(\sqrt{c_1}\RM{X}_{s-\zeta})\right).
\end{equation}
Consequently, the outage probability $P_\zz{out}(R)$ at rate $R=r\log\snrc>0$ under $\M{R}(\snrc)$ is bounded below by
\begin{equation}
    P_\zz{out}(R)\geq
    P_{\hc}\!\left\{
    I_{\hc}\!\left(\RM{X}_{s-\zeta};
    \RM{Y}_\zz{c}(\sqrt{c_1}\RM{X}_{s-\zeta})\right)<TR
    \right\}.
\end{equation}
The factor $\sqrt{c_1}$ rescales the effective \ac{snr} from $\snrc$ to $c_1\snrc$.
The arguments in Appendices~\ref{appen:singularvaluesdmt} and~\ref{appen:finalpropappen} therefore yield
\begin{align}
    P_{\hc}\!\left\{
    I_{\hc}\!\left(\RM{X}_{s-\zeta};
    \RM{Y}_\zz{c}(\sqrt{c_1}\RM{X}_{s-\zeta})\right)<TR
    \right\}&\doteq {(c_1 \snrc)}^{-d_{\kappa_0}^{\zz{out}}(s-\zeta,r)}\doteq {\snrc}^{-d_{\kappa_0}^{\zz{out}}(s-\zeta,r)}
\end{align}
Therefore,
\begin{equation}
     d_{\M{R}_0}^*(s,r)\leq d_{\kappa_0}^{\zz{out}}(s-\zeta,r).
\end{equation}
Letting $\zeta\downarrow0$ and using the continuity established by Proposition~\ref{prop:referencedmt} gives the desired converse bound.
For $s=0$, $\M{R}(\snrc)\preceq M\M{I}_M=M\M{R}_{s=0}(\snrc)$
and the preceding arguments apply unchanged. This completes the proof.
\end{proof}

\section*{Note on Concurrent Work}
The sensing-constrained DMT and its converse bound were introduced in the conference version of this paper (arXiv: 2605.01889), first submitted to arXiv on May 3, 2026, and subsequently presented at IEEE GLOBECOM 2026. All results reported in the present paper were obtained by the end of September 2026. Following further refinement of the manuscript, we submitted it to the IEEE Transactions on Information Theory and uploaded it to arXiv on December 17, 2026.

On December 26, 2026, we became aware of the concurrent work of Peng et al. (arXiv:2612.30676), submitted to arXiv on December 18, 2026. Building on the conference version of the present paper, Peng et al. investigate the tradeoff among diversity, multiplexing, and sensing in MIMO ISAC and obtain results that partially overlap with ours.

\bibliographystyle{IEEEtran}

\bibliography{dependency/IEEEabrv,dependency/StringDefinitions,dependency/SGroupDefinition,dependency/SGroup}

\ifCLASSOPTIONcaptionsoff
  \newpage
\fi
 \newpage
\end{document}